\documentclass[12pt]{article}

\usepackage[utf8]{inputenc}
\usepackage{textcomp}
\usepackage{amsmath}
\usepackage[shortlabels]{enumitem}
\usepackage{chetnew}
\usepackage{tikz}
\usepackage{amssymb,amsfonts,mathrsfs,dsfont,yfonts,bbold}
\usetikzlibrary{calc}
\usepackage{xcolor}
\usepackage{braket}
\usepackage[normalem]{ulem}
\usepackage{import}
\usepackage{booktabs}
\usepackage{varioref}
\usepackage{bm}

\usepackage{tikz-cd}
\usetikzlibrary{patterns} % LaTeX and plain TeX when using TikZ
\usetikzlibrary{decorations.pathmorphing}

\usepackage{tabularx}
\newcolumntype{L}{>{\raggedright\arraybackslash}X} % ragged-right stretchable column used in Table~\ref{tab:dictionary}

\newcommand{\xmathpalette}[2]{\mathchoice
{#1\displaystyle\textfont{#2}}%
{#1\textstyle\textfont{#2}}%
{#1\scriptstyle\scriptfont{#2}}%
{#1\scriptscriptstyle\scriptscriptfont{#2}}%
}

\makeatletter
\newcommand{\twistedproduct}{%
\mathbin{\xmathpalette\twisted@product\relax}%
}

\newcommand{\twisted@product}[3]{%
\vbox{%
\ialign{\hfil##\hfil\cr
\scalebox{0.7}{$\m@th#1\sim$}\cr
\noalign{\nointerlineskip\kern-0.3\fontdimen5 #2 2}
$\m@th#1\otimes$\cr
}%
}%
}
\makeatother

\usepackage{amsthm}
\newtheorem{theorem}{Theorem}[section]

\newcommand{\p}{\partial}

\newcommand{\bC}{{\mathbb C}}
\newcommand{\bZ}{{\mathbb Z}}

\newcommand{\be}{\begin{equation}}
\newcommand{\ee}{\end{equation}}

\newcommand{\bea}{\begin{eqnarray}}
\newcommand{\eea}{\end{eqnarray}}

\newcommand{\CL}{\mathcal{L}}
\newcommand{\CA}{\mathcal{A}}
\newcommand{\CH}{\mathcal{H}}

\newcommand{\CD}{\mathcal{D}}

\newcommand{\CQ}{\mathcal{Q}}
\newcommand{\CB}{\mathcal{B}}

\newcommand{\CZ}{\mathcal{Z}}
\newcommand{\CO}{\mathcal{O}}
\newcommand{\CT}{\mathcal{T}}

\newcommand{\CS}{\mathcal{S}}

\usepackage{amsmath}	% required for `\align' (yatex added)
\title{(Non-)Invertible Surfaces Under Gauging \\[2mm] and Across Proliferation Transitions}
\author{Matthew Buican\email{m.buican@qmul.ac.uk} and Okasha Uddin\email{okasha.uddin@qmul.ac.uk}}

\affiliation{Centre for Theoretical Physics and Astronomy\\ Queen Mary University of London, London E1 4NS, UK}

\abstract{We study two closely related problems in $2+1$d QFT: the mapping of (non-)invertible surfaces under 1-form symmetry gauging and the fate of these surfaces across proliferation transitions. Building on known results, we argue that, in certain classes of theories, 1-form symmetry gauging maps a given surface to images labelled by the allowed 1-form symmetry gaugings in the $1+1$d defect theory and their direct sums. We derive these results from the more general perspective of orbifold completion and show that gaugings of our type form a particularly \lq\lq computable" class of orbifold completions. We then study proliferation transitions on the lattice and in the continuum, concentrating on theories describing the Ising$^*$ transition between the toric code and the gauged ferromagnet. Our main focus is on configurations involving the electric condensation surface, $\CS_e$ (whose spatial slice is sometimes referred to as the \lq\lq Cheshire string"). We argue that the images of $\CS_e$ under gauging that are symmetric under the dual $\bZ_2$ 0-form symmetry agree with the corresponding images across the proliferation transition only if the defect couplings preserve a symmetry that organizes the vacua into a single orbit. Since the proliferated phase does not enforce this symmetry, defects generically give rise to different images. We also contrast lattice and continuum UV defects that flow to $\CS_e$ and are condensation surfaces at short distances with those that only flow to condensation surfaces at long distances.}

\begin{document}
\setcounter{tocdepth}{2}
\maketitle
\toc

\section{Introduction}
Given a quantum field theory (QFT), $\CT$, and an observable, $\CO\in\CT$, one of the most fundamental questions we can ask about $\CO$ is: what happens to $\CO$ when we deform $\CT$? A particularly famous version of this problem is to take $\CT={\rm YM}_{3+1d}(\mathcal{G})$ to be $3+1$d Yang-Mills (YM) theory with compact semi-simple gauge group $\mathcal{G}$ and $\CO=T_{\mu\nu}$ its energy-momentum tensor. In this case, $T_{\mu\nu}$ is non-trivial at short distances and, after turning on the gauge coupling, $T_{\mu\nu}$ is believed to flow to zero at long distances (due to the mass gap). Similarly, a Wilson loop in the fundamental representation (e.g., for $\mathcal{G}\cong SU(N)$) probes confinement and is believed to obey an area law at long distances (an area law is also a diagnostic of unbroken 1-form symmetry \cite{Gaiotto:2014kfa}).

In this paper, our goal is more modest. We work in $2+1$d and start by considering $\CT$ to be an untwisted Abelian discrete gauge theory with gauge group $G$, $D(G)$ (for simplicity, we mainly focus on the case $G\cong\bZ_2$). In this case, the theory is topological and a natural thing to \lq\lq do" to the theory is to gauge a non-anomalous symmetry. When the symmetry being gauged is a 1-form symmetry and the operator, $\CO$, is a line operator, there is a well-known physical and mathematical prescription for understanding the result (e.g., see \cite{Bais:2008ni,Kong:2013aya,Kirillov:2001ti,Davydov:2010kfz,Gaiotto:2014kfa}). When the operator $\CO$ is instead a co-dimension one surface, the resulting question has a richer answer. Indeed, in this case, the physics depends on how the surface interacts with the 1-form symmetry \lq\lq mesh" that we sum over in the gauging procedure \cite{Roumpedakis:2022aik,Bhardwaj:2022kot,Koppen:2021kry}. As we discuss below, for the gaugings we consider, this question can be reduced to a question of gauging a 1-form symmetry in the $1+1$d defect theory. We will show below that this procedure gives a particularly \lq\lq computable" version of a much more general procedure called \lq\lq orbifold completion" \cite{Frohlich:2009gb,Carqueville:2012dk,Carqueville:2017aoe,Carqueville:2018sld,Carqueville:2023aak}.

In what follows, we will take as a particularly basic example the case that $\CT=D(\bZ_2)$ with $\CO=\CS_e$ being the electric condensation surface. We will argue that, under gauging the electric 1-form symmetry and reducing to a trivial symmetry protected topological phase (SPT), $\CS_e$ can be mapped to fifteen non-zero \lq\lq images" in the SPT. Each image is fixed by a choice of one of fifteen possible junctions with the $2+1$d 1-form symmetry mesh (see Sec.~\ref{subsec:Z2acrossgauging} for more details, and see Sec.~\ref{subsec:s3-counts} for the coarser classification up to isomorphism). We argue that this problem can be reduced to studying the fifteen non-zero idempotents of the algebra of local operators, $\mathbb{C}[\bZ_2\times\bZ_2]$, of the $1+1$d TQFT living on the defect (physically each idempotent implements a gauging of a $1+1$d 1-form symmetry and projects onto a subset of the defect vacua\footnote{More precisely, eleven idempotents implement gaugings of a $1+1$d 1-form symmetry, and the other four are direct sums of these (alternatively, we can think of all fifteen as \lq\lq generalized" gaugings).}). Of these fifteen images, three are SPT \lq\lq ancestors" of $\CS_e$. The ancestors are the images that are invariant under the dual $\bZ_2^{(0)}$ 0-form symmetry.\footnote{Here the \lq\lq$(0)$" superscript in $\bZ_2$ refers to the fact that it is a 0-form symmetry (i.e., generated by a surface in $2+1$d).} When we gauge $\bZ_2^{(0)}$ in the presence of an ancestor, we produce $D(\bZ_2)$ with an $\CS_e$ surface (for a suitable choice of junction).

In order to justify the above claims, we show that they (and analogous ones for any finite Abelian $G$) follow from the more complicated and more general procedure of orbifold completion. Along the way, we discuss a canonical procedure for producing an image of a surface (for $\CS_e$, this image is also one of the SPT ancestors) and show how it arises automatically when surfaces do not allow bulk 1-form symmetry mesh lines to end on them. To make the above procedure more physical, we also find all three ancestors starting from $\CS_e$ in the toric code lattice model.

Our construction of UV defects on the lattice that flow to $\CS_e$ at long distances in the toric code phase and produce the different SPT ancestors under 1-form symmetry gauging also motivates us to consider the closely related phenomenon of proliferation \cite{Cheng:2026qax,Cheng:2026dxn} (see also \cite{Cordova:2025eim,Schafer-Nameki:2026hgx,Cheng:2026hgu,Gai:2026vgz}). To distinguish them from the SPT ancestors above, we refer to defects that flow to $\CS_e$ in the $D(\bZ_2)$ phase as \lq\lq UV ancestors" of $\CS_e$. In our case, the proliferation transition is driven by a hopping term in the toric code that, when sufficiently large, induces a transition in which $e$ worldlines proliferate. This transition is well known to be in the Ising$^*$ (gauged Ising) universality class \cite{Wegner:1971,Fradkin:1978th,Trebst:2006ci,Ji:2019jhk} (see \cite{Eck:2026chq} for a recent discussion of the critical excitations at this transition). Boundaries of the toric code across this transition were studied in \cite{Long:2023rst,Verresen:2022mcr} (the latter paper also studies defects across which $e$ cannot hop).

\begin{table}[htbp]
\centering\small
\renewcommand{\arraystretch}{1.25}
\begin{tabularx}{\textwidth}{>{\raggedright\arraybackslash}p{2.3cm}LL>{\centering\arraybackslash}p{1.7cm}>{\raggedright\arraybackslash}p{3.1cm}}
\toprule
IR idempotent (Sec.~\ref{subsec:Z2acrossgauging}) & Lattice realization (Secs.~\ref{Lattice1}--\ref{sec:proliferation}) & Continuum condition at $\Sigma$ (Sec.~\ref{sec:transitionfieldtheory}) & Gauging GSD & Proliferated GSD\\
\midrule
$\Delta_+$: $e_{00}+e_{11}$ & rungs, $\lambda>0$ & lock faces via the Wilson line, $\bar\phi_\ell e^{i\pi\int a}\phi_r$ with $\kappa w_S>0$ & 2 & 2 if $h'=0$, $\kappa w_S>0$; generically 1\\
$\Delta_-$: $e_{01}+e_{10}$ & rungs, $\lambda<0$ & lock with the opposite sign ($\kappa w_S<0$) & 2 & 2 if $h'=0$, $\kappa w_S<0$; generically 1\\
$\hat\Gamma$: $\sum_{p,q}e_{pq}$ & no rung qubits (case {\bf(B)}) & decoupled faces ($\phi_{\ell,r}|_\Sigma=0$, or Neumann) & 4 & 4 if $h'=0$, $\kappa=0$; generically 1\\
single $e_{pq}$ & boundary fields $h'$, equal on both faces: $h'>0$ gives $e_{00}$ (true for default deformation, $h'=h$), $h'<0$ gives $e_{11}$ & pin both faces, $\theta_\ell=\frac\pi2+\pi p$ and $\theta_r=\frac\pi2+\pi q$ & --- (breaks $\bZ_2^{(0)}$) & 1 (generic)\\
\midrule
(two copies) & $\lambda=0$ with rungs: $2\CS_e$ & --- & 4 & 4 if $h'=0$, $\kappa\ne0$; generically 2\\
\bottomrule
\end{tabularx}
\caption{A summary of results for $\CS_e$, its SPT ancestors ($\hat\Gamma$ and $\Delta_\pm$), and its proliferated images. Here $\lambda$ is the rung coupling in \eqref{VHV}, $h'$ and $\kappa$ are the defect couplings of \eqref{HTChdefk} and \eqref{eq:QSSigma}, and $w_S=\pm1$ is the value of the Wilson line across the defect. GSDs are computed on $T^2$ with the defect wrapping a cycle. In the first three rows, gauging and proliferation agree at the tuned couplings listed first in the final column and disagree generically. See Tables~\ref{outcomes}, \ref{tab:hprime}, and \ref{tab:QBC} for details, and Table~\ref{tab:Sejunctions} for the remaining images.}
\label{Dictionary}
\end{table}

While, at the level of lines / anyons, the two low energy theories on either side of the transition are related to each other by gauging the electric 1-form symmetry of $D(\bZ_2)$, we argue that they differ as theories of surfaces. At the level of invertible 0-form symmetry, this statement is known (e.g., see the related discussion in \cite{Cheng:2026qax,Cheng:2026dxn}): the 1-form symmetry gauged $D(\bZ_2)$ theory has a dual $\bZ_2^{(0)}$ symmetry, while the proliferated phase is a gauged ferromagnet and has no such symmetry. Our main contribution is a detailed analysis showing that, away from first-order transitions on the defect, an SPT ancestor of the non-invertible $\CS_e$ surface matches (i.e., has the same vacua as) the proliferated image of a UV ancestor of $\CS_e$ if and only if the defect couplings preserve a symmetry under which the vacua of the SPT ancestor form a single orbit selected by the couplings (we explain how to choose the defect couplings accordingly). Since the corresponding symmetries are not bulk symmetries of the theory describing the transition, we generically expect SPT ancestors to differ from proliferated images (a generic proliferated image has a single vacuum). Along the way, we also discuss the special case of a UV ancestor that is a condensation surface of the exact $\bZ_2^{(1)}$ symmetry throughout the transition (in the lattice model we consider, this statement holds on a subspace of the flux-free sector that contains the ground states). In this case, the required symmetry is preserved automatically, and the proliferated image matches an SPT ancestor obtained from junctions that allow the mesh to cross the surface (although generic deformations of the defect spoil this agreement). We summarize our results in Table~\ref{Dictionary}.

Finally, to better understand our lattice construction, we study a continuum model of the transition building on \cite{Cheng:2026qax,Cheng:2026dxn}. In particular, we analyze continuum UV ancestors of $\CS_e$. We show that our results agree with those on the lattice and find constructions of both UV condensation surfaces and UV surfaces that are not condensation surfaces (in fact, they are non-topological). We also show that, deep in the Higgs phase, the continuum fields localize onto $\bZ_2$ variables that play the role of our lattice degrees of freedom.

The plan of this paper is as follows. In the next section, we review basics of $2+1$d TQFT and the $D(\bZ_2)$ theory in particular. We show how to gauge the 1-form symmetry in the presence of $\CS_e$ and obtain fifteen images. Then, in Sec.~\ref{sec:OrbIdempotent}, we explain how our construction follows from the more general prescription of orbifold completion. The reader not interested in these mathematical details can skip most of this material (particularly the proof of the theorem in Sec.~\ref{subsec:s3-wall}). In Sec.~\ref{Lattice1}, we give a prescription in the toric code lattice model for obtaining all three SPT ancestors of $\CS_e$. Armed with these constructions, we study the lattice version of the Ising$^*$ transition in Sec.~\ref{sec:proliferation}. Then, in Sec.~\ref{sec:transitionfieldtheory}, we make contact with the continuum. Finally, we conclude with a discussion of the main results and various open problems they suggest. In a pair of appendices, we explain how to gauge the 0-form symmetry of the paramagnet in the presence of the different SPT ancestors to obtain the toric code with an $\CS_e$ surface (Appendix~\ref{sec:gauge0form}), and we exhibit a gapped defect equivalence between our toric code Hamiltonians for $\CS_e$ and a simpler one discussed in \cite{ZhangPace:2025bidw} (Appendix~\ref{sec:GappedEquiv}).

\section{$\mathbb{Z}_2$ gauge theory, condensation surfaces, and gauging}
In this section, we begin by reviewing some of the main theories we study in the rest of the paper: $2+1$d $\bZ_2$ gauge theory, $D^\omega(\mathbb{Z}_2)$, and the associated $2+1$d $\bZ_2$ symmetry protected topological phase (SPT), $\mathfrak{spt}_{\mathbb{Z}_2}^\omega$. Here $[\omega]\in H^3(B\mathbb{Z}_2,U(1))\cong\mathbb{Z}_2$ labels the two SPTs and corresponds to the Dijkgraaf-Witten twist of the gauge theory \cite{Dijkgraaf:1989pz} (see below). In fact, we mostly study the untwisted theory, $D^0(\mathbb{Z}_2)\cong D(\bZ_2)$, and the corresponding trivial SPT (i.e., $[\omega]=0$). $D(\mathbb{Z}_2)$ is sometimes called the \lq\lq toric code" (or, more accurately, the \lq\lq toric code TQFT"), but we avoid this terminology in order to distinguish it from a particular UV lattice model, Kitaev's toric code \cite{Kitaev:1997wr} (encountered in Sec. \ref{Lattice1}) that flows to $D(\bZ_2)$ at long distances.

We then introduce the main objects of our study: the surface defects of  $D(\bZ_2)$ and, in particular, the $e$ condensation defect, $\CS_e$ (whose spatial slice is sometimes referred to as the \lq\lq Cheshire" string \cite{Roumpedakis:2022aik,Tantivasadakarn:2023cheshire} in analogy with \cite{Else:2017yqj}). Our main problem of interest in this section is to find the image of $\CS_e$ in $\mathfrak{spt}_{\mathbb{Z}_2}^{0}$ under 1-form symmetry gauging. As we discuss, this is a one-to-many map because this gauging depends on a choice of junctions of the 1-form symmetry lines with the defect \cite{Bhardwaj:2022kot}. We make this map explicit in the case of $\CS_e$ and argue that images are characterized by the non-zero idempotents of the group algebra $\mathbb{C}[\bZ_2\times\bZ_2]$ (in essence the algebra of endpoints of $e$ on the two faces of the defect). Eleven of the images involve gauging a subgroup of the $\bZ_2\times\bZ_2$ defect 1-form symmetry (with a choice of discrete torsion) \cite{Sharpe:2019ddn,Lin:2022xod}, and the other four are direct sums of these.

\subsec{The $\bZ_2$ SPT and the $\bZ_2$ gauge theory}\label{sec:Z2theories}
A topological quantum field theory (TQFT), $\CZ$, in three spacetime dimensions assigns state spaces to closed 2-manifolds and Euclidean evolution operators to 3-manifolds (bordisms) connecting them. When there is no ambiguity, we write $\CH(\Sigma)$ instead of $\CZ(\Sigma)$ to emphasize that a Hilbert space is assigned to the 2-manifold $\Sigma$. A partition function corresponds to a closed 3-manifold, $M$, for which $\CZ(M) \in \mathbb{C}$ is just a number. Inner products, compositions, and traces are obtained by evaluating $\CZ$ on glued 3-manifolds. In particular, $\CZ(\Sigma\times S^1)=\dim\CH(\Sigma)$ is obtained by gluing the ends of $\Sigma\times I$, where $I$ is an interval.

The two simplest TQFTs featuring a $\bZ_2^{(0)}$ symmetry are the $\bZ_2$ symmetry protected topological phases (SPTs), $\mathfrak{spt}^\omega_{\mathbb{Z}_2}$, we introduced above. As bare theories without defects, they are trivial: $\mathfrak{spt}^\omega_{\bZ_2}(\Sigma)=\mathbb{C}$ for all closed surfaces $\Sigma$, and $\mathfrak{spt}^\omega_{\bZ_2}(M)=1$ for all bordisms, $M:\Sigma\to\Sigma'$. These theories are non-trivial when topological defect surfaces are inserted. In particular, they have a $\bZ_2^{(0)}$ global symmetry that acts trivially on the 1-dimensional untwisted Hilbert spaces. A network of $\bZ_2^{(0)}$ symmetry surfaces is Poincar\'e dual to a 1-cocycle $A \in Z^1(M;\bZ_2)$, and the theory responds to this background field with a phase \cite{Dijkgraaf:1989pz,Chen:2011pg}
\begin{align}\label{eq:sptphase}
    \mathfrak{spt}^\omega_{\bZ_2}(M;A)  = (-1)^{\omega\int_M A\cup A\cup A}~.
\end{align}
These theories describe the IR of trivially gapped QFTs with a non-anomalous $\bZ_2^{(0)}$ symmetry. They also act as discrete torsions for gauging a $\bZ_2^{(0)}$ symmetry in $2+1$d.

The $\bZ_2$ gauge theory, $D^\omega(\bZ_2)$, is obtained by gauging the 0-form symmetry of $\mathfrak{spt}^\omega_{\bZ_2}$. In other words, we promote $A$ to a dynamical $\bZ_2$ gauge field, $a \in Z^1(M;\bZ_2)$, and sum over it. The gauge bundle is flat, there are no propagating degrees of freedom, and we have a TQFT. In this context, states are superpositions of bundles on $\Sigma$, with orthonormal basis
\begin{align}\label{eq:gaugebasis}
    \CH(\Sigma)=\text{span}\big\{\ket{A}\,:\,A\in H^1(\Sigma;\bZ_2)\big\}~.
\end{align}
As for the background gauge field in \eqref{eq:sptphase}, a capital letter denotes a value of the gauge field that is held fixed. When we compute amplitudes, we sum over the bundles (modulo gauge transformations, $a\to a+\delta\lambda$) that interpolate between these states weighted by \eqref{eq:sptphase} with $A\to a$.\footnote{On a manifold, $M$, with boundary, $a$ is fixed on $\partial M$ and gauge transformations vanish there. Therefore, the sum runs over a torsor over $H^1(M,\partial M;\bZ_2)$ or is empty if the boundary value does not extend to $M$.}

This theory has a state-operator correspondence in which a basis of states on the genus-$g$ Hilbert space is generated by the path integral on the handlebody $Y_g$ with electric and magnetic operators inserted along its cycles. Electric operators are bundle holonomies, $\eta_e(\gamma)=(-1)^{\oint_\gamma a}$, while magnetic operators $\eta_m(\gamma)$ correspond to drilling out tori from spacetime and enforcing $\oint a=1$ around their meridian. For $\omega=0$ they generate the anyons 
\begin{equation}\label{anyons}
\{1,e,m,f\}~, \ \ \ \theta_1=\theta_e=\theta_m=1~,\ \ \ \theta_f=-1~,
\end{equation}
where $e$ and $m$ are bosons, and $f:=em$ is a fermion (in \eqref{anyons}, $\theta=\exp(2\pi i h)$ is the topological spin). These are the simple objects of the resulting unitary modular tensor category (UMTC) that describes the fusion and braiding of the line operators. Anyon fusion is described by $\bZ_2\times\bZ_2$ group multiplication
\begin{align}\label{eq:TCfusion}
    e^im^j\times e^{i'}m^{j'} = e^{\,i+i'}\,m^{\,j+j'}~,
\end{align}
with exponents mod 2. That is, $e\times e=m\times m=f\times f=1$, $e\times m=f$, $e\times f=m$, and $m\times f=e$. Their braiding is encoded in the modular $S$-matrix,
\begin{align}\label{eq:TCSmatrix}
    S_{e^im^j,\,e^{i'}m^{j'}}={1\over2}{{\theta_{e^{i+i'}m^{j+j'}}}\over\theta_{e^im^j}\theta_{e^{i'}m^{j'}}}=\frac12\,(-1)^{ij'+i'j}~,
    \qquad
    S=\frac12\begin{pmatrix}
        1&1&1&1\\
        1&1&-1&-1\\
        1&-1&1&-1\\
        1&-1&-1&1
    \end{pmatrix}~,
\end{align}
in the basis $(1,e,m,f)$. In particular, $e$ and $m$ have mutual braiding $-1$, while each of $e$ and $m$ braids trivially with itself.

We denote the states generated by the anyons as
\begin{align}\label{eq:anyonbasis}
    \ket{\alpha_e,\alpha_m}:=2^{\frac{1-g}{2}}\,\ket{Y_g;\eta_e(\alpha_e)\,\eta_m(\alpha_m)}~,
\end{align}
where $\ket{Y_g;\cdots}\in\CH(\Sigma_g)$ is the state prepared by the path integral on $Y_g$ with the indicated insertions, $\alpha_{e,m} \in \Lambda_\textbf{A}(\Sigma_g)$, in the polarization $H_1(\Sigma_g;\bZ_2) = \Lambda_\textbf{A}\oplus \Lambda_\textbf{B}$, where $\Lambda_\textbf{B}$ are the cycles that become contractible in $Y_g$. The prefactor makes these states orthonormal. On the torus we write $\ket{e^im^j}$, for $\alpha_{e}=i\,\ell$ and $\alpha_{m}=j\,\ell$ with $\ell$ the generator of $\Lambda_\textbf{A}(T^2)$. The anyon basis is related to the gauge-field basis by
\begin{align}\label{eq:anyongauge}
    \ket{\alpha_{e},\alpha_{m}} = 2^{-\frac g2}\sum_{\substack{A\in H^1(\Sigma_g;\bZ_2)\\ A(\beta)=\alpha_{m}\cdot\beta\ \text{for all}\ \beta\in\Lambda_\textbf{B}}} (-1)^{A(\alpha_{e})}\,\ket{A},
\end{align}
where \lq\lq$\cdot$" denotes the intersection pairing.

\subsection{Boundaries and surfaces}\label{subsec:Z2surfaces}
We now turn to the boundaries and surfaces in $D(\bZ_2)$. The non-invertible surfaces (including $\CS_e$) are built from the two topological boundary conditions in this theory \cite{Bravyi:1998sy,Kapustin:2010hk,Kitaev:2011dxc,Fuchs:2012dt}. One boundary is the electric one, $\p_e$, where the gauge field obeys the Dirichlet condition ($a$ vanishes at the boundary), so $e$ lines can end on it. On the magnetic boundary, $\p_m$, the gauge field obeys the Neumann condition (its boundary value is summed over), so $m$ lines can end on it. On $\Sigma_g$, the corresponding boundary states are
\begin{align}\label{eq:bdystates}
    \ket{\p_e}=2^{\frac g2}\ket{A=0}=\sum_{\alpha_e} \ket{\alpha_e,0}~,
    \qquad
    \ket{\p_m}=2^{-\frac g2}\sum_{A}\ket{A}= \sum_{\alpha_m}\ket{0,\alpha_m}~.
\end{align}
The two second equalities follow from \eqref{eq:anyongauge}: the boundary states are generated by summing over electric and magnetic lines respectively on all the {\bf A}-cycles of the handlebody. These equations can also be understood as arising from the fact that each boundary is produced by gauging the 1-form symmetry (see Sec.~\ref{subsec:Z2gauging}) generated by a Lagrangian subgroup (a maximal set of bosons with trivial mutual braiding), $\CL_e:=\{1,e\}$ for $\p_e$ and $\CL_m:=\{1,m\}$ for $\p_m$. On the torus, $\ket{\p_e}=\ket{1}+\ket{e}$ and $\ket{\p_m}= \ket{1}+\ket{m}$. For general $g$, $\braket{\p_e|\p_e}=\braket{\p_m|\p_m}=2^g$ and $\braket{\p_e|\p_m}=1$.\footnote{Topological boundaries must also be invariant under the mapping class group of $\Sigma$, the diffeomorphisms modulo those connected to the identity. The simplest non-trivial case is $\Sigma=T^2$ which has $\text{MCG}(T^2)=\text{SL}(2,\bZ)$. We encountered the $S$ generator of ${\rm SL}(2,\bZ)$ in \eqref{eq:TCSmatrix}. It exchanges the longitudinal and meridian lines. The $T$ generator is the Dehn twist along the meridian and is the diagonal matrix of topological spins \eqref{anyons}. One can check that $\ket{\p_e}$ and $\ket{\p_m}$ are the two simple singlets under the action of these matrices.} The lines living on $\partial_e$ form the category ${\rm Vec}_{\mathbb{Z}_2}$ (the category of finite dimensional $\mathbb{Z}_2$-graded vector spaces) arising from bringing the $m$ lines to the boundary (where we can think of them as twisted sector lines of the $\CL_e$ 1-form symmetry gauging since they braid non-trivially with $e$). On the other hand, the lines living on $\partial_m$ form the category of $\mathbb{Z}_2$ characters, ${\rm Rep}(\mathbb{Z}_2)$, and correspond to bringing the $e$ lines to the boundary.

Let us now turn to the topological surfaces. We can immediately build four \lq\lq factorized" surfaces from the above boundaries by placing two manifolds with one of the two $\partial_{e,m}$ boundaries and $D(\bZ_2)$ living on them back to back.\footnote{This maneuver yields non-invertible surfaces because $e$ and $m$ condense at $\partial_e$ and $\partial_m$ respectively and so $\CL_{e,m}\to1$ at these boundaries (e.g., see the discussion in \cite{Buican:2023bzl}).\label{NonInv1}} Combining with the electric-magnetic (EM) duality surface that exchanges $e\leftrightarrow m$ and the trivial surface, we have the six simple \lq\lq condensation" surfaces\footnote{Topological surface operators commute with the mapping class group of $\Sigma$. Moreover, by folding across $\Sigma$, they become gapped boundaries of the theory $\CZ \boxtimes \overline{\CZ}$. Their normalization is constrained by the fact that the defect Hilbert space must have integer dimension, which on the torus is the trace of the operator
\begin{align}\label{eq:integrality}
    \text{tr}_{\CH(T^2)}(\CS) \in \mathbb{N}~.
\end{align}
This condition doesn't fix the Euler counterterm, $\lambda^{\chi(\Sigma)}$. We fix this ambiguity by requiring each simple surface to have unit trace on $S^2$. All surfaces are non-negative integer sums of a set of simple ones. Working on manifolds of higher genus is essential: on $T^2$ alone, the commutant of $\{S,T\}$ is five-dimensional, and the six simple surfaces that follow satisfy $\CS_1-\CS_f=\CS_e+\CS_m-\CS_{em}-\CS_{me}$, a relation which fails on $\Sigma_2$.}
\begin{align}\label{eq:sixsurfaces}
\begin{aligned}
    &\CS_1= \sum_{\alpha_e,\alpha_m} \ket{\alpha_e,\alpha_m}\bra{\alpha_e,\alpha_m}~,
    \qquad
    \CS_f= \sum_{\alpha_e,\alpha_m} \ket{\alpha_e,\alpha_m}\bra{\alpha_m,\alpha_e}~,
    \\
    &\CS_e= \ket{\p_e}\bra{\p_e}~,
    \qquad
    \CS_m= \ket{\p_m}\bra{\p_m}~,
    \qquad
    \CS_{em}= \ket{\p_e}\bra{\p_m}~,
    \qquad
    \CS_{me}= \ket{\p_m}\bra{\p_e}~.
\end{aligned}
\end{align}
Their traces on $\Sigma_g$ are $4^g,2^g,2^g,2^g,1,1$. In the gauge-field basis,
\begin{align}\label{eq:sixsurfacesgauge}
\begin{aligned}
    \bra{A}\CS_e\ket{A'}&=2^g\,\delta_{A,0}\,\delta_{A',0}~,
    &
    \bra{A}\CS_m\ket{A'}&=2^{-g}~,
    &
    \bra{A}\CS_{em}\ket{A'}&=\delta_{A,0}~,
    \\
    \bra{A}\CS_{me}\ket{A'}&=\delta_{A',0}~,
    &
    \bra{A}\CS_f\ket{A'}&=2^{-g}(-1)^{\int_\Sigma A\cup A'}~.
\end{aligned}
\end{align}
Thus $\CS_e$ imposes Dirichlet conditions on the gauge field on both of its faces, $\CS_m$ imposes Neumann conditions on both, and $\CS_{em}$ and $\CS_{me}$ impose one of each. The invertible surface $\CS_f$ is the EM duality surface. Apart from $\CS_1$, each is the higher gauging of a 1-form symmetry on $\Sigma$ \cite{Roumpedakis:2022aik}: $\CS_e$, $\CS_m$ and $\CS_f$ of the $\bZ_2$ generated by $e$, $m$ and $f$, and $\CS_{em}$ and $\CS_{me}$ of the $\bZ_2\times\bZ_2$ generated by $e$ and $m$, with the two choices of discrete torsion.

The fusion rules are read off from matrix multiplication. For example, we have \cite{Roumpedakis:2022aik}
\begin{align}\label{eq:fusionZ2}
\begin{aligned}
    \CS_e\times\CS_e&=\CZ_{\mathbb{C}[\bZ_2]}\,\CS_e~, &
    \CS_m\times\CS_m&=\CZ_{\mathbb{C}[\bZ_2]}\,\CS_m~, &
    \CS_e\times\CS_m&=\CS_{em}~,\\
    \CS_{em}\times\CS_{me}&=\CZ_{\mathbb{C}[\bZ_2]}\,\CS_e~, &
    \CS_{me}\times\CS_{em}&=\CZ_{\mathbb{C}[\bZ_2]}\,\CS_m~, &
    \CS_m\times\CS_e&=\CS_{me}~,\\
    \CS_{em}\times\CS_{em}&=\CS_{em}~, &
    \CS_{me}\times\CS_{me}&=\CS_{me}~, &
    \CS_f\times\CS_f&=\CS_1~,\\
    \CS_f\times\CS_e&=\CS_m\times\CS_f=\CS_{me}~, &
    \CS_e\times\CS_f&=\CS_f\times\CS_m=\CS_{em}~. &&
\end{aligned}
\end{align}
The fusion coefficients are partition functions of $1+1$d TQFTs on $\Sigma$ rather than numbers.\footnote{These fusion rules give us another way to understand non-invertibility of the above surfaces. Indeed, $\CZ_{\mathbb{C}[\bZ_2]}$ is the $1+1$d $\bZ_2$ gauge theory (with commutative Frobenius algebra $\mathbb{C}[\bZ_2]$) partition function on $\Sigma$. This partition function is easy to calculate by breaking $\Sigma$ up into cylinders, caps, and pairs-of-pants, giving
\begin{align}\label{eq:CZ2}
    \CZ_{\mathbb{C}[\bZ_2]}(\Sigma)=2^{\text{genus}(\Sigma)}.
\end{align}
This is the normalization with the counit of $\mathbb{C}[\bZ_2]$ satisfying $\epsilon(\phi_x)=\delta_{x,0}$ for $x\in\bZ_2$. The 2d $\bZ_2$ gauge theory in the normalization $\frac{1}{|H^0(\Sigma;\bZ_2)|}\sum_{H^1(\Sigma;\bZ_2)}1$ gives $2^{2g-1}$ instead. The two differ by an Euler counterterm, $2^{g-1}=(\sqrt2)^{-\chi(\Sigma)}$. Only the $T^2$ values (i.e., ground-state degeneracies) are independent of this choice. On a toroidal lattice, we will see that this fusion rule is the statement that two adjacent $\CS_e$ walls have twice the ground-state degeneracy of one (see Sec.~\ref{sec:TCSe}).\label{NonInv2}}

\subsection{Gauging}\label{subsec:Z2gauging}
As we have discussed above, gauging the $\bZ_2^{(0)}$ symmetry of $\mathfrak{spt}^\omega_{\bZ_2}$ produces $D^\omega(\bZ_2)$. The resulting partition function is
\begin{align}\label{eq:DZ2closed}
    D^\omega(\bZ_2)(M)=\frac{1}{|H^0(M;\bZ_2)|}\sum_{a\in H^1(M;\bZ_2)} \mathfrak{spt}^\omega_{\bZ_2}(M;a)~.
\end{align}
The gauged Hilbert space has components arising from the twisted and untwisted sectors of the SPT projected onto gauge singlets. At the level of anyons in the $\omega=0$ case, $e$ arises from the untwisted sector while $m$ and $f$ arise from the twisted sector (for $\omega=1$ the anyons arising from the twisted sector are instead $s$ and $\bar s$, while $s\bar s$ arises from the untwisted sector).

Gauging a 1-form symmetry proceeds in a similar fashion except that the symmetry operators are lines instead of surfaces. In $D^\omega(\bZ_2)$, the generators are the electric lines $\eta_e(\gamma)$ for $\omega=0$ and $\eta_{s\bar s}(\gamma)$ for $\omega=1$. They generate a dual $\bZ_2^{(1)}$ symmetry with background 2-form gauge field $B$. Promoting $B$ to a dynamical 2-form $b$, we \lq\lq undo" the 0-form gauging that took us from the SPT to $D^\omega(\bZ_2)$
\begin{align}\label{eq:1formgaugepartitionfunction}
\mathfrak{spt}^\omega_{\bZ_2}(M;\hat A) = \frac{|H^0(M;\bZ_2)|}{|H^1(M;\bZ_2)|}\sum_{b\in H^2(M;\bZ_2)} D^\omega(\bZ_2)(M;b)\,(-1)^{\int_M \hat A\cup b}~.
\end{align}
In the above equation, the electric line is inserted along the 1-cycle, $\text{PD}(b)\in H_1(M;\bZ_2)$, Poincar\'e dual to $b$, and $\hat A$ is a background gauge field for the dual $\mathbb{Z}_2^{(0)}$. The above equation makes clear that we can think of the 1-form symmetry gauging as inserting a mesh of $\CL_e$ (or $\CL_{s\bar s}:=\{1,s\bar s\}$) on the spacetime. Note that a 1-form symmetry can only be gauged if it is anomaly-free (i.e., its lines must be bosons with trivial mutual braiding \cite{Gaiotto:2014kfa}). Anomaly freedom clearly holds for the lines $\{1,e\}$ and $\{1,s\bar s\}$.

The symmetry dual to the gauged $\bZ_2^{(1)}$ is the $\bZ_2^{(0)}$ of $\mathfrak{spt}^\omega_{\bZ_2}$ with background field $\hat A$. Its generator on a closed surface, $\Sigma$, is $(-1)^{\oint_\Sigma b}$. The lines that braid non-trivially with $e$, namely $m$ and $f$, do not survive as genuine lines: they are identified (since $f=em$, and $e$ is trivialized) and become boundaries of the SPT's $\bZ_2^{(0)}$ symmetry surface (similar comments hold for $s$ and $\bar s$ in the case that we condense $s\bar s$ for $\omega=1$). When we write $\mathfrak{spt}^\omega_{\bZ_2}$ for the result of gauging, we always mean the trivial TQFT together with this $\bZ_2^{(0)}$.

Gauging more general 1-form symmetries, including non-invertible ones, and the generalized orbifolds that unify these constructions, are reviewed in Sec.~\ref{subsec:abeliansetup}.

\subsection{Surfaces across gauging}\label{subsec:Z2acrossgauging}
As described in the introduction, the particular proliferation transitions we study in this paper manifest as gauging at the level of IR TQFT line operators. However, as we have noted (see the original discussion in \cite{Cheng:2026qax,Cheng:2026dxn}), the invertible 0-form symmetries of the resulting proliferated and 1-form symmetry gauged phases differ.\footnote{More precisely, in the language of \cite{Cheng:2026qax}, the dual $\bZ_2^{(0)}$ is generated by the $\pi$ rotation of the scalar, and only a $\bZ_\ell$ quotient acts faithfully. In our case, $\ell=1$ (see Secs.~4.3, 4.5.1, and 7.1.3 of \cite{Cheng:2026qax}). On genuine operators, this symmetry therefore acts trivially on both sides of the transition. The distinction lies in the lines on which the corresponding symmetry surface can end: after gauging, the image of the magnetic line is a topological twisted-sector line, while in the Higgs phase the magnetic line is confined (see Sec.~6.2.3 of \cite{Cheng:2026dxn} and Sec.~\ref{sec:transitionfieldtheory}). As we argue below, this difference is sharpest in the presence of surface defects (see Sec.~\ref{subsec:Qsurfaces}).} Indeed, they coincide in the IR only after stacking a decoupled $\mathbb{Z}_2^{(0)}$ SPT on the Higgs side of the transition.\footnote{Away from the deep IR, the 1-form symmetries also differ since the gauging on the $D(\bZ_2)$ side identifies the electric line with the trivial line, while the $\mathbb{Z}_2^{(1)}$ on the Higgs side acts on massive confining strings (in the deep IR it acts trivially, and $H^3(B^2\bZ_2,U(1))=0$ implies there can only be a trivial response to the background 2-form gauge fields for this 1-form symmetry).}

In this section, we consider gauging in the presence of general symmetry surfaces of $D(\bZ_2)$, focusing on $\CS_e$. As we will see, the image of the surface is sensitive to the details of gauging.

We call the surface that $\CS$ in $D(\bZ_2)$ is transported to in $\mathfrak{spt}^0_{\bZ_2}$ its \lq\lq image" under gauging.\footnote{More precisely, $\CS\in{\rm Mod}(D(\bZ_2))$, where ${\rm Mod}(D(\bZ_2))$ is the 2-category of module categories over $D(\bZ_2)$ (see the recent discussion in \cite{KNBalasubramanian:2025vum}).} 
Working in the opposite direction and gauging the $\bZ_2^{(0)}$ of $\mathfrak{spt}^0_{\bZ_2}$ maps a $\bZ_2^{(0)}$-symmetric image back to $\CS$, for a suitable choice of junction (see the general discussion in \cite{Bhardwaj:2022kot,Bhardwaj:2022maz,Bhardwaj:2022lsg}). The images that break $\bZ_2^{(0)}$ explicitly are analogous to the summands into which a line that is fixed under fusion with the condensing anyon splits. In particular, the dual $\bZ_2^{(0)}$ permutes these images and so only the full $\bZ_2^{(0)}$ orbit can be gauged back to yield $\CS_e$ (or multiple copies thereof). We call the surfaces of $\mathfrak{spt}^0_{\bZ_2}$ that are mapped to $\CS$ in this way its \lq\lq ancestors" (these ancestors are different from the UV ancestors of $\CS_e$ we will encounter later that flow to $\CS_e$ at long distances). As we show below, $\CS_e$ has fifteen images but only three ancestors.

In what follows, we are primarily interested in understanding how the non-invertible $\CS_e= \ket{\p_e}\bra{\p_e}$ surface transforms under 1-form symmetry gauging. As we have discussed above, we can also understand $\CS_e$ as the higher gauging of the electric Wilson lines that generate a $\bZ_2^{(1)}$ symmetry of the theory \cite{Roumpedakis:2022aik}. On any closed surface, $\Sigma$, the surface operator can then be expressed as
\begin{align}\label{eq:Sehighergauging}
    \CS_e(\Sigma) = \frac{1}{\sqrt{|H_1(\Sigma;\bZ_2)|}} \sum_{\gamma \in H_1(\Sigma;\bZ_2)} \eta_e(\gamma)=\ket{\p_e}\bra{\p_e}~.
\end{align}
$\CS_m$ and $\CS_f$ take the same form, with $\eta_m(\gamma)$ and $\eta_e(\gamma)\eta_m(\gamma)$ instead of $\eta_e(\gamma)$. The normalization $|H_1(\Sigma;\bZ_2)|^{-1/2}=2^{-g}$ is the one for which $\CS_e=\ket{\p_e}\bra{\p_e}$, with unit trace on $S^2$.\footnote{This is the normalization of \cite{Roumpedakis:2022aik}, where the authors note it is fixed up to an Euler counterterm $2^{g-1}=(\sqrt2)^{-\chi(\Sigma)}$.}

To compute the image of this surface under gauging of electric 1-form symmetry, we take the Fourier transform
\begin{equation}\label{eq:gaugeb}
    \mathfrak{spt}_{\bZ_2}^0(M;\hat{A},\CS_e^\text{orb}) = \frac{|H^0(M;\bZ_2)|}{|H^1(M;\bZ_2)|}\sum_{b \in H^2(M;\bZ_2)} D(\bZ_2)(M;b,\CS_e) \exp{i\pi \left(\int_{M}\hat{A}\cup b\right)}~.
\end{equation}
Note that $\eta_e$ commutes with $\CS_e$ (this surface involves higher gauging the same lines). Therefore, bulk gauging lines can be moved through $\Sigma$, and invariance under $b\to b+\delta\lambda$ is retained. Computing the sum, we obtain
\begin{align}\label{eq:Seimage}
\begin{split}
    \mathfrak{spt}_{\bZ_2}^0(M;\hat{A},\CS_e^\text{orb})&=\frac{|H^0|}{|H^1|}\sum_{\xi\in H_1(M;\bZ_2)} \frac{1}{\sqrt{|H_1(\Sigma;\bZ_2)|}} \sum_{\gamma \in H_1(\Sigma;\bZ_2)}  D(\bZ_2)(M;i_*\gamma+\xi)\,e^{i\pi \oint_\xi \hat{A}}
    \\
    &\stackrel{\xi\mapsto \xi - i_*\gamma}{=} \frac{1}{\sqrt{|H_1(\Sigma;\bZ_2)|}}\sum_{\gamma} \bigg( \frac{|H^0|}{|H^1|}\sum_{\xi}D(\bZ_2)(M;\xi)\, e^{i\pi\oint_\xi \hat{A}} \bigg) e^{-i\pi \oint_{i_*\gamma} \hat{A}}
    \\
    &=\mathfrak{spt}_{\bZ_2}^0(M;\hat{A})\cdot  \frac{1}{\sqrt{|H_1(\Sigma;\bZ_2)|}}\sum_{\gamma}e^{-i\pi \oint_\gamma i^*\hat{A}}
    \\
    &= \mathfrak{spt}_{\bZ_2}^0(M;\hat{A})\cdot\CZ_{\mathbb{C}[\bZ_2]}(\Sigma;i^*\hat{A})~,
\end{split}
\end{align}
where we used Poincar\'e duality to turn the 2-cocycle, $b$, into a $1$-cycle, $\xi$. Here $i_*:H_1(\Sigma;\bZ_2)\to H_1(M;\bZ_2)$ is the pushforward of the inclusion $i:\Sigma \hookrightarrow M$. The resulting partition function is the evaluation of $1+1$d $\bZ_2$ gauge theory on the defect, $\Sigma$, coupled to the restriction of $\hat{A}$.

This result is consistent with our expectations from locality. Indeed, the bulk is the trivial SPT, so any defect in the gauged theory must be a decoupled TQFT. Interestingly, this TQFT is charged under the $\bZ_2^{(0)}$ global symmetry that otherwise acts trivially. Indeed, the TQFT has two vacua exchanged by this symmetry (and so the symmetry is spontaneously broken on the defect). The decoupled TQFT can be evaluated by cutting and gluing $\Sigma$ with defect lines corresponding to the background field
\begin{align}\label{eq:CZ2ahat}
    \CZ_{\mathbb{C}[\bZ_2]}(\Sigma;i^*\hat{A}) = 2^{\text{genus}(\Sigma)} \delta(i^*\hat{A})~.
\end{align}
Note that the delta function follows from Gauss' law, since the cycles supporting the line operators can be viewed as timelike in certain cuts of the surface. Working in the opposite direction and gauging the $\bZ_2^{(0)}$ gives back $D(\bZ_2)$ with an $\CS_e$ surface \cite{Bhardwaj:2022lsg,Schafer-Nameki:2023jdn}.

Physically, this computation reveals that when one prepares a sample of material in the $\bZ_2$ gauge theory phase on, say, the torus with a defect wrapping a cycle $\gamma \in H_1(T^2;\bZ_2)$, gauging the electric 1-form symmetry gives IR degrees of freedom localized in $1+1$d. The IR state space is simply $\CH_{\mathbb{C}[\bZ_2]}(\gamma)$, which has two states. We therefore predict that, after exact gauging in the manner described above (we will shortly generalize it), an otherwise trivially gapped phase develops a localized ground state degeneracy. On the lattice, this phenomenon can be understood via the paramagnet with ferromagnetic defect columns described in Sec.~\ref{sec:condense}. These columns give rise to two ground states that are exchanged by the global symmetry, $U=\prod_r X_r$. Gauging such a symmetry-broken column gives the $e$ Cheshire string \cite{Zhao:2024fusion} (see also \cite{Tantivasadakarn:2023cheshire}).\footnote{See \cite{Barkeshli_2023} for the analogous construction in $(3+1)$d.}

\begin{figure}[tp]
\centering
\makebox[\textwidth][c]{\hspace{-4cm}\input{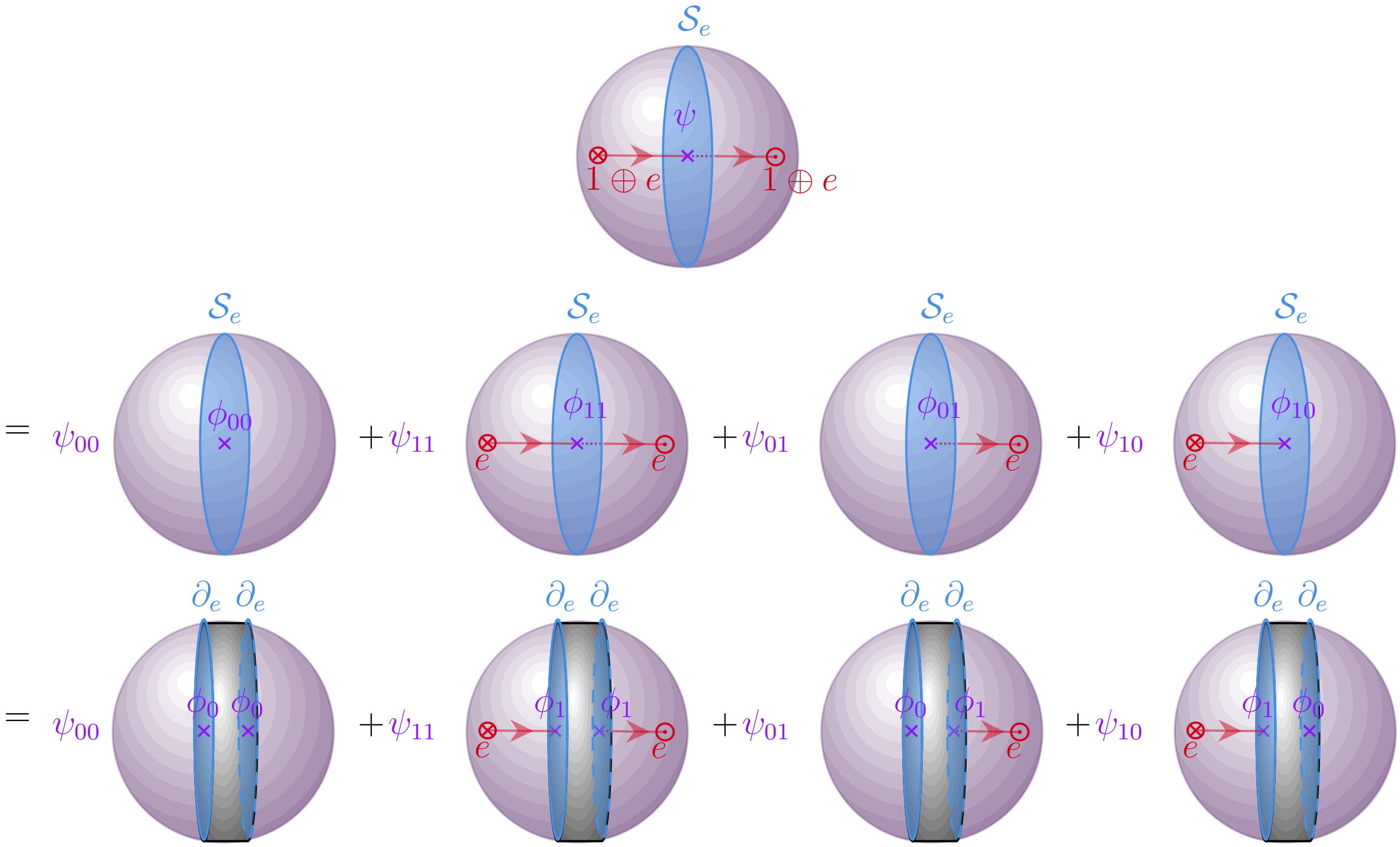}}
    \caption{The junction, $\psi$, at which a $1\oplus e$ mesh line implementing the 1-form gauging meets the surface $\CS_e$. Decomposing the mesh line into its simple components expands $\ket{\psi}$ into basis vectors $\ket{\phi_{\alpha\beta}}$ corresponding to topological point operators, $\phi_{\alpha\beta}$, at which these components end on or pass through $\CS_e$ (before gauging, these are non-genuine local operators). Given the factorization $\CS_e=\ket{\p_e}\bra{\p_e}$, the surface consists of two $e$-condensing faces separated by a slab of trivial phase (indicated by the grey regions in the third row). The basis vectors therefore factorize as $\ket{\phi_{\alpha\beta}}=\ket{\phi_\alpha}\otimes\ket{\phi_\beta}$, with one factor on each face (the state space of a disjoint union of manifolds is the tensor product of the state spaces).}
    \label{fig:junctions_of_Se}
\end{figure}

Note that the above gauging implicitly involved a particular choice, since we summed over closed $b$ in \eqref{eq:gaugeb}. Such gauge field configurations are dual to mesh lines that cannot end on the defect. Instead, these bulk mesh lines pass through $\CS_e$ unchanged. However, we have seen that $\CS_e=\ket{\p_e}\bra{\p_e}$ is built from two $e$-condensing faces and so the bulk mesh lines can end on the left face or the right face at topological operators $\phi_{10}$ and $\phi_{01}$ respectively. In this language, the topological operators where the lines pass through $\CS_e$ are $\phi_{11}$, and the identity operator on the surface is $\phi_{00}$. It is also physically clear that $\phi_{11}=\phi_{10}\phi_{01}$, since bringing together bulk mesh lines ending on the left and right faces generates a bulk mesh line that passes through. Similarly, joining two lines that end on the left (right) face gives $\phi_{10}^2=\phi_{00}$ ($\phi_{01}^2=\phi_{00}$) since the joined line can be pulled off $\CS_e$. As a consequence, $\phi_{11}^2=\phi_{00}$ (this relation can also be seen by taking two lines that pass through $\CS_e$ and fusing them together). The upshot is that we have described operators multiplying as $\phi_{\alpha\beta}\phi_{\alpha'\beta'}=\phi_{\alpha+\alpha',\beta+\beta'}$ and spanning the group algebra, $\mathbb{C}[\bZ_2\times\bZ_2]$.

We call a consistent linear combination of the $\phi_{\alpha\beta}$ a \lq\lq junction" and encode it in the vector $\psi:=\sum_{\alpha,\beta}\psi_{\alpha\beta}\,\phi_{\alpha\beta}$ (see Fig.~\ref{fig:junctions_of_Se}). The junction is part of the gauging prescription (in the language of \cite{Bhardwaj:2022kot}, the junction fixes $\CS_e$'s coupling to the 2-form gauge field). Two nearby mesh lines can be fused into one, so the result is independent of the mesh only if $\psi\,\psi=\psi$ (i.e., the junctions are idempotents). There are four primitive idempotents of $\mathbb{C}[\bZ_2\times\bZ_2]$
\begin{align}\label{eq:eab}
    e_{pq}=\frac14\sum_{\alpha,\beta\in\bZ_2}(-1)^{\alpha p+\beta q}\,\phi_{\alpha\beta}~,\qquad e_{pq}\,e_{p'q'}=\delta_{pp'}\delta_{qq'}\, e_{pq}~,\qquad \sum_{p,q}e_{pq}=\phi_{00}=1~.
\end{align}
We can use these to build general solutions via $\psi=\sum_{(p,q)\in\Delta}e_{pq}$ for a non-empty set $\Delta$ of pairs. This maneuver gives $2^4-1=15$ junctions. In the case of closed $b$ in \eqref{eq:Seimage}, the junction is $\Delta_+=\frac12(\phi_{00}+\phi_{11})=e_{00}+e_{11}$. This choice describes mesh lines crossing $\CS_e$ but never ending on it.

The main point is that each choice of $\psi$ gives an image of $\CS_e$ in $\mathfrak{spt}_{\bZ_2}^0$. In Sec.~\ref{sec:OrbIdempotent} we formalize this argument for condensation surfaces in untwisted Abelian discrete gauge theories using the machinery of orbifold completions. An upshot of that section is a proof that the images of $\CS_e$ are indeed labelled by these fifteen idempotents. Physically, the  bulk $\bZ_2^{(1)}$ symmetry on the two sides of the surface induces a $\bZ_2\times\bZ_2$ 1-form symmetry on the defect generated by $\phi_{\alpha\beta}$. Eleven of the junctions gauge a 1-form symmetry subgroup, $H\le\bZ_2\times\bZ_2$, with a choice of discrete torsion (or, equivalently, a choice of discrete theta angle). More explicitly, $\psi=\frac{1}{|H|}\sum_{h\in H}\chi(h)\,\phi_h$, where we choose a character $\chi\in\widehat H\cong H^2(B^2H,U(1))$. This gauging selects a subset of the vacua as in \cite{Sharpe:2019ddn,Lin:2022xod}. The other four junctions are direct sums of these.

For example, $\Delta_+$ gauges the $\bZ_2$ generated by $\phi_{11}$, and $\Delta_-=\frac12(\phi_{00}-\phi_{11})=e_{01}+e_{10}$ gauges the same $\bZ_2$ with $\chi(\phi_{11})=-1$. The junction $\Delta_-$ allows mesh lines to cross but inserts a sign at each crossing, giving an overall sign $(-1)^{\oint_\Sigma b}$. Since $\oint_\Sigma b=\int_M\sigma\cup b$ with $\sigma=\text{PD}(\Sigma)\in H^1(M;\bZ_2)$, this insertion shifts $\hat A\to\hat A+\sigma$ in \eqref{eq:Seimage}, and we find
\begin{align}\label{eq:SeimageDminus}
    \mathfrak{spt}^0_{\bZ_2}(M;\hat A,\CS_e^{\text{orb},-}) = \mathfrak{spt}^0_{\bZ_2}(M;\hat A+\sigma)\cdot\CZ_{\mathbb{C}[\bZ_2]}(\Sigma;i^*\hat A)~.
\end{align}
Here we have used the fact that $i^*\sigma=0$, since the normal bundle of $\Sigma$ is trivial. Note that the operator $(-1)^{\oint_\Sigma b}$ is the generator of the dual $\bZ_2^{(0)}$ on $\Sigma$. Therefore, the $\Delta_-$ image is the $\Delta_+$ image fused with the $\bZ_2^{(0)}$ symmetry surface, and both have two states on $T^2$.

Next, consider the junction, $\hat\Gamma=\phi_{00}=\sum_{p,q}e_{pq}$, describing a situation in which the mesh lines do not cross $\CS_e$, and the two faces decouple. Each face is an $e$-condensing boundary of $D(\bZ_2)$ on which $e$ lines can end at $\phi_{10}$ (from the left) or $\phi_{01}$ (from the right). After gauging, $e$ lines become invisible, and these endpoints become genuine local operators. These operators are topological and square to one, so each face has two states labeled by the $\pm1$ eigenvalues of $\phi_{10}$ and $\phi_{01}$ respectively. We write these eigenvalues as 
\begin{equation}\label{eq:faceSpin}
\phi_{10}=(-1)^p~, \ \ \ \phi_{01}=(-1)^q~, 
\end{equation}
and we call $p\in\bZ_2$ and $q\in\bZ_2$ the \lq\lq face spins" of the left and right faces respectively. The $\bZ_2^{(0)}$ flips these states, because the edge of the corresponding symmetry surface is the image of an $m$ line (since $m$ braids non-trivially with $e$, it arises as a twisted sector under $\bZ_2^{(0)}$ gauging). Each face is therefore a boundary of $\mathfrak{spt}^0_{\bZ_2}$ on which the $\bZ_2^{(0)}$ is spontaneously broken (see also \cite{Lichtman:2020nuw,Verresen:2022mcr}). Summing over both face spins, the image corresponding to $\hat\Gamma$ has $\bra{\p_e}\CS_e\ket{\p_e}_{T^2}=\braket{\p_e|\p_e}_{T^2}^2=4$ states on $T^2$. The local operators act on these states as $\phi_{\alpha\beta}\ket{p,q}=(-1)^{\alpha p+\beta q}\ket{p,q}$, and $e_{pq}$ projects onto $\ket{p,q}$. Expanding each $e_{pq}$ as in \eqref{eq:eab}, we see that $\hat\Gamma=\sum_{p,q}e_{pq}$ is a sum over mesh configurations in which lines end on the faces, with a sign $(-1)^p$ at each endpoint on the left face and $(-1)^q$ at each endpoint on the right, summed over the face spins.

If we instead fix a face spin in \eqref{eq:faceSpin}, we break the $\bZ_2^{(0)}$ explicitly on the defect. For example, setting the left face spin equal to $p$ gives the junction $\rho'_p=e_{p0}+e_{p1}=\frac12(\phi_{00}+(-1)^p\phi_{10})$. In other words, mesh lines can end on the left face, now with the fixed sign $(-1)^p$ at each endpoint. Similarly, we can fix the right face spin to equal $q$ and obtain the junction $\rho_q=e_{0q}+e_{1q}=\frac12(\phi_{00}+(-1)^q\phi_{01})$. In the same spirit, we can fix the left face spin equal to $p$ and the right face spin equal to $q$ to obtain $\rho_{pq}=e_{pq}$. Note that these constraints are conditions on the face spin rather than being constraints on the 2-form gauge field, $b$.\footnote{In particular, these constraints differ from holding $b$ fixed on the faces (this maneuver results in $\hat\Gamma$ instead).}

Thus far we have described eleven junctions: $\hat\Gamma$, $\Delta_+$, $\Delta_-$, the four junctions that fix one face spin (i.e., $\rho_0$, $\rho_1$, $\rho'_0$, and $\rho'_1$), and the four $\rho_{pq}$. Each $\psi=\sum_{(p,q)\in\Delta}e_{pq}$ projects onto $\ket{p,q}$ with $(p,q)\in\Delta$, so its $\mathfrak{spt}^0_{\bZ_2}$ image has $|\Delta|$ states on $T^2$ (see the summary in Table \ref{tab:Sejunctions}). Therefore, $\hat\Gamma$ has four states, $\Delta_{\pm}$, $\rho'_p$, and $\rho_q$ have two, and $\rho_{pq}$ have one each.\footnote{For $\omega=0$, the $\Delta_\pm$ images furnish the same partition function, since $\mathfrak{spt}^0_{\bZ_2}(M;\hat A+\sigma)=\mathfrak{spt}^0_{\bZ_2}(M;\hat A)=1$ in \eqref{eq:SeimageDminus}. Indeed, these images differ only in whether the face spins are locked to have equal or opposite values. Moreover, flipping one face spin exchanges them (see below).} The remaining four (non-zero) idempotents are $T_{pq}=\hat\Gamma-e_{pq}$ (e.g., $T_{11}=e_{00}+e_{01}+e_{10}$). They can be understood as direct sums of previous ones. Unlike the subgroup junctions with multiple vacua, no face flip preserves $T_{pq}$ (see below).

\begin{table}[h]
\centering
\small
\begin{tabular}{llccl}
\hline
Junction & Mesh at $\Sigma$ & Face spins & States on $T^2$ & $\bZ_2^{(0)}$ on the defect \\
\hline
$\hat\Gamma=\sum_{p,q}e_{pq}$ & ends on each face & summed & 4 & spontaneously broken \\
$\Delta_+=e_{00}+e_{11}$ & crosses & $p=q$ & 2 & spontaneously broken \\
$\Delta_-=e_{01}+e_{10}$ & crosses with a sign & $p\neq q$ & 2 & spontaneously broken \\
$\rho'_p$, $\rho_q$ & ends on one face & one fixed & 2 & explicitly broken \\
$\rho_{pq}$ & ends on each face & both fixed & 1 & explicitly broken \\
$T_{pq}$ & \multicolumn{2}{l}{direct sum of the above} & 3 & explicitly broken \\
\hline
\end{tabular}
\caption{The fifteen images of $\CS_e$ under 1-form symmetry gauging, labelled by the junction (note that each choice of $p$ and $q$ in the final three rows furnishes a choice of junction). Each junction projects onto the states $\ket{p,q}$ corresponding to the $e_{pq}$'s involved. In this sense $\hat\Gamma$, which corresponds to sandwiching $\CS_e$ with $e$-condensing boundaries and squashing, contains all the information of the mapping since it has all four vacua. However, the SPT images of $\CS_e$ can contain proper subsets of these vacua. The column \lq\lq Face spins'' describes whether these spins are summed over, fixed to be equal or opposite, fixed on the left or right face, or entirely fixed. The first eleven junctions gauge a subgroup of the defect 1-form symmetry, and the last four are direct sums of these. Distinct junctions can give the same partition function (e.g., as in the case $\Delta_\pm$ for $\omega=0$). Note that $\CS_e$ has three ancestors: $\hat\Gamma$ and $\Delta_\pm$. These are the $\mathbb{Z}_2^{(0)}$ symmetric images that give back $\CS_e$ under 0-form gauging.}
\label{tab:Sejunctions}
\end{table}

To understand the symmetry acting on the junctions corresponding to subgroups, note that the two face spins can be flipped separately. Indeed, a magnetic line of $D(\bZ_2)$ running parallel to $\Sigma$ on the left braids with every mesh line that reaches $\CS_e$ from the left, whether it ends on the left face or crosses (all other mesh lines braid trivially with it). This $m$ line therefore acts as $\phi_{\alpha\beta}\to(-1)^\alpha\phi_{\alpha\beta}$ (i.e., flipping $p$ and leaving $q$ unchanged). By similar logic, a magnetic line on the right flips $q$ and leaves $p$ untouched. After gauging, each of these lines becomes a boundary of the $\bZ_2^{(0)}$ symmetry surface restricted to a neighborhood of that face. Together they generate a $\bZ_2\times\bZ_2$ that acts as $e_{pq}\to e_{p+\tau,q+\tau'}$, with $\tau,\tau'\in\bZ_2$. The diagonal subgroup is the dual $\bZ_2^{(0)}$ (this is the only subgroup that extends to a symmetry of the bulk). In the case of the subgroup junctions with multiple vacua, the corresponding vacua are exchanged by face flips that preserve the junction (the same is not true for $T_{pq}$).

As we will see in Sec.~\ref{sec:condense} when we study the lattice version of our above statements, the lattice junction is determined both by the wall and by the gauging prescription near it. The gauge qubits added on the sites carry $b$, with $X_r=(-1)^{b_r}$, and become the spins of the paramagnet. On a face site, $Z_r$ is the endpoint operator $\phi_{10}$ or $\phi_{01}$. In particular, it ends an $e$ line, and its eigenvalue is the face spin. Adding gauge qubits on the face sites makes the face spins dynamical and produces a spin sum. On the other hand, fixing a face spin amounts to dropping qubits on that face and replacing $Z_r$ in the 1-form gauge field Gauss laws by the fixed sign $(-1)^p$. For a link ending on that face, the corresponding Gauss-law projector then lets an $e$ line end with weight $(-1)^p$ (thereby implementing junction $\rho'_p$).

\section{Idempotents from orbifold completion}\label{sec:OrbIdempotent}
In the previous section, we argued that the images of $\CS_e$ under $\bZ_2^{(1)}\cong\langle e\rangle$ gauging correspond to the fifteen non-zero idempotents of $\bC[\bZ_2\times\bZ_2]$ (and that, ultimately, there are only three ancestors). We arrived at this result by studying how the $\CB=1\oplus e$ mesh can end on (or cross) $\CS_e$ in a consistent manner. In this section we step back and understand how this procedure arises from a more general procedure that describes the images of defects under generalized gauging called \lq\lq orbifold completion" \cite{Frohlich:2009gb,Carqueville:2012dk,Carqueville:2017aoe,Carqueville:2017ono,Carqueville:2023aak}. In what follows, we mainly make use of the discussion in \cite{Carqueville:2023aak}.

In the rest of this section, we prove the following claim, from which our $\CS_e$ discussion in Sec. \ref{subsec:Z2acrossgauging} follows:

\bigskip
\noindent
{\bf Claim:} {\it Let $\CT=D(G)$ be the untwisted gauge theory of a finite Abelian group, $G$, and let $\CB$ be its electric Lagrangian algebra (gauging $\CB$ maps $\CT$ to the trivial phase, $\CT_\CB$). Then, up to an Euler counterterm, simple surface defects, $\CS$, of $\CT$ transform, via non-zero junctions, $\psi$, into surfaces, $\CS_{{\rm orb},\psi}$, given by
\begin{align}\label{eq:s3-keyclaim}
    \CS_{{\rm orb},\psi}(\Sigma)=\frac{\CZ_\CS}{\Psi^{(1)}}(\Sigma)~,\qquad \CZ_\CS(\Sigma):=\bra{\p_\CB}\CS\ket{\p_\CB}_\Sigma~.
\end{align}}

\noindent
Here $\CZ_\CS$ is the $1+1$d TQFT arising from the SymTFT \lq\lq sandwich," $\Sigma$ is the surface on which the boundary states live (e.g., see \eqref{eq:bdystates}), and the quotient by $\Psi^{(1)}$ represents a 1-form symmetry gauging via inserting an idempotent, $\Phi(\psi)$, of $\CZ_\CS$ descending from $\CB$ ($\psi$ is the junction of Sec.~\ref{subsec:Z2acrossgauging}, which $\Phi$ maps to a local operator in $\CZ_\CS$, as described below). Note that both sides of \eqref{eq:s3-keyclaim} are numbers.\footnote{This statement is consistent with the fact that the resulting SPT has a one-dimensional untwisted Hilbert space on $\Sigma$, and $\CS_{{\rm orb},\psi}$ is the corresponding matrix element.}
We discuss the extension of \eqref{eq:s3-keyclaim} to twisted sectors below.

Physically, the idea is roughly that gauging $\CT\to\CT_{\CB}$ results in a trivial long-distance bulk. However, along a defect, a non-trivial $1+1$d TQFT will form. This logic implies that the defect Hilbert space can have multiple ground states, but that they are only different \lq\lq along" the defect's support. We will see particularly concrete examples of these phenomena on the lattice in Sec.~\ref{sec:condense}.

The reduction of the problem from $2+1$d to $1+1$d has three steps:
\begin{enumerate}
\item We can always find a consistent image by considering a coupling of $\CS$ to $\CB$ in such a way that the transverse $\CB$ lines stop on $\CS_\CB$ sheets parallel to $\CS$ and never reach $\CS$ itself (this situation is the generalization of our $\hat\Gamma$ junction in Sec. \ref{subsec:Z2acrossgauging}).\footnote{For $\CS_e$, this description is equivalent to the one in Table~\ref{tab:Sejunctions}, in which the mesh lines end on each face and the face spins are summed over. Indeed, $\hat\Gamma=\sum_{p,q}e_{pq}=\phi_{00}$, so the endings cancel in the sum.} Such a coupling amounts to considering the \lq\lq stacked wall," $W_\CS=\CS_\CB\square\CS\square\CS_\CB$ (see Theorem~\ref{thm:s3-main}(i) below). For other choices of junctions in which non-trivial lines in $\CB$ reach $\CS$ and either cross it or end on it, the resulting image is a summand of $W_\CS$ (see Theorem~\ref{thm:s3-main}(ii,iii) below).\footnote{For the case of $\CS_e$, see related comments in the caption of Table~\ref{tab:Sejunctions}.}
\item For a Lagrangian algebra, the sheets can be thickened into gapped boundaries. Hence $W_\CS$ is the trivial surface of the gauged theory dressed by the $1+1$d TQFT given by the SymTFT sandwich, $\bra{\p_\CB}\CS\ket{\p_\CB}$ \cite{Gaiotto:2020iye,Apruzzi:2021nmk,Freed:2022qnc,Kaidi:2022cpf}. The 1-form symmetry of this TQFT is $\Gamma_\CS$ (see \eqref{eq:s3-Gamma}), with corresponding topological local operators that form the group algebra $\mathbb{C}[\Gamma_\CS]$.
\item Summands of $W_\CS$ correspond to non-zero idempotents of $\mathbb{C}[\Gamma_\CS]$. These idempotents can be computed via finite Fourier transform.
\end{enumerate}
For $\CS_e$, this procedure gives $\mathbb{C}[\bZ_2\times\bZ_2]$ and proves the count of fifteen we argued for in the previous section (the fifteen junctions are the non-zero idempotents in the third item above). Note that, as in Sec.~\ref{subsec:Z2acrossgauging}, everything in this section concerns gauging. We will return later to a discussion of dynamical \lq\lq proliferation" transitions that are closely related to this gauging on the lattice and in the continuum.

\subsec{1-form symmetry gauging, surfaces, and orbifold completion}\label{subsec:abeliansetup}
Let $\CT$ be a $2+1$d non-spin TQFT with simple topological lines $a\in\widehat G$ that generate an anomaly-free electric Abelian 1-form symmetry, $\widehat G^{(1)}$ (here and in what follows, we denote lines corresponding to elements of $\widehat G$ by those elements). Gauging this 1-form symmetry  (thereby generalizing the particular case of \eqref{eq:1formgaugepartitionfunction}) yields
\begin{align}\label{eq:s3-1formgauging}
    \frac{\CT}{\widehat G^{(1)}}(M;\hat A) = \frac{|H^0(M;\widehat G)|}{|H^1(M;\widehat G)|}\sum_{b\in H^2(M;\widehat G)} \CT(M;b)\,\exp\Big(2\pi i\int_M\langle\hat A\cup b\rangle\Big)~,
\end{align}
where $\CT(M;\dots)$ denotes the partition function of $\CT$ with the indicated insertions, the symmetry lines are inserted along the 1-cycle Poincar\'e dual to $b$, $\hat A\in H^1(M;G)$ is a background gauge field for the dual $G^{(0)}$ symmetry, and $\langle\cdot,\cdot\rangle:G\times\widehat G\to\mathbb{R}/\mathbb{Z}$ is the pairing defined by $a(g):=e^{2\pi i\langle g,a\rangle}$.

The gauging of a 1-form symmetry, also sometimes referred to as \lq\lq anyon condensation" \cite{Bais:2008ni,Kong:2013aya}, can be further generalized to non-invertible 1-form symmetries \cite{Kong:2013aya,Roumpedakis:2022aik}. The starting point is a line operator, $\CB$, with junctions $\mu \in \hom(\CB \otimes \CB, \CB)$ and $u \in \hom(1,\CB)$ forming a connected, commutative, separable algebra.\footnote{Separability gives rise to a splitting junction, $\Delta \in \hom(\CB, \CB \otimes \CB)$. Connectedness gives $\varepsilon \in \hom(\CB, 1)$. These quantities are fixed by $\mu$ and $u$ once we normalize $\mu \circ \Delta = \mathrm{id}_\CB$. Assuming unitarity, $(\mu, u, \Delta, \varepsilon)$ then constitute a commutative $\Delta$-separable symmetric Frobenius algebra \cite{Kong:2013aya}.} Under these conditions, a mesh of $\CB$ filling spacetime is invariant under retriangulation \cite{Carqueville:2018sld}. This mesh then gives rise to a new TQFT, $\CT_\CB$, whose lines are the local $\CB$-modules \cite{Davydov:2010kfz,Kong:2013aya}.

All the gaugings we have discussed so far are examples of an even more general procedure known as \lq\lq generalized orbifolding" \cite{Carqueville:2017aoe,Carqueville:2018sld}. In this construction, one identifies a set of topological defects with the property that, if they are placed along a fine spacetime mesh (roughly the Poincar\'e dual of a triangulation), correlation functions are invariant under a change of triangulation. Such a set forms an orbifold datum, $\mathbb{A}$ \cite[Def.~4.2]{Carqueville:2017aoe}. $\mathbb{A}$ consists of a surface, $A$, that lives on the 2-cells dual to edges, a line where three such surfaces meet, and various special points. In the case of gauging $\CB$, one can choose $A=\CS_\CB$  \cite{Carqueville:2018sld} (see also the closely related discussion in \cite{KNBalasubramanian:2025vum}), the surface built from higher gauging $\CB$ \cite{Roumpedakis:2022aik}. Resolving $\CS_\CB$ into lines gives back the mesh. For $D(\bZ_2)$ and $\CB=1\oplus e$, the sheet is $\CS_e$.

Let us now recall the basics of the Abelian (untwisted) discrete gauge theories we study in this section. To that end, let $D(G)$ be the untwisted gauge theory of a finite Abelian group $G$, with anyons $x=(x_e,x_m)\in\CA\cong\widehat G\times G$. Here $\widehat G$ are the characters of $G$ and represent the electric charges. We fix the braiding to be the bicharacter $\beta(x,y):=x_e(y_m)$, so that $\beta(x,x)$ is the topological spin $\theta_x$, $\beta(x,y)\,\beta(y,x)$ is the mutual braiding, and $\beta(x,b)=1$ whenever $b$ is purely electric.

As discussed above, we are interested in gauging the electric Lagrangian subgroup, $\mathcal{B}:=\widehat G\times\{0\}$. Doing so produces $\mathfrak{spt}^0_G$, the trivial theory with the dual $G^{(0)}$ symmetry, whose twist lines are the $D(G)$ magnetic lines. We are interested in performing this procedure in geometries with a Dirichlet boundary for the $G$ gauge field, $\p_\CB=\p_e$. By definition, these are boundaries on which the $\CB$ lines can end.  As an algebra, $\CB\cong\mathbb{C}[\widehat G]$ has basis $\{a\}_{a\in\widehat G}$, product $\mu_\CB$ given by the group law, and, taking adjoints with respect to $\langle a|a'\rangle=|G|\,\delta_{a,a'}$, we have
\begin{equation}\label{eq:s3-Calg}
\mu_\CB^\dagger(a)=\frac{1}{|G|}\sum_{a'\in\widehat G}a'\otimes a'^{-1}a~,\qquad
\varepsilon_{\CB}(a)=|G|\,\delta_{a,1}~,\qquad
\mu_{\CB}\circ\mu_{\CB}^\dagger=\mathds{1}_{\CB}~.
\end{equation}
The pictorial interpretation of the last equation is that a bubble of the mesh can be removed.

We now turn to surfaces in these TQFTs. In an Abelian TQFT, a simple surface is determined, up to an Euler counterterm, by its action on genuine lines (i.e., by the junctions of genuine lines with the surface).\footnote{Note that a general surface is a direct sum of simple ones. In the trivial TQFT, there are no non-trivial lines, and a surface is characterized by a $1+1$d TQFT.}  Concretely, the junctions at which an anyon $x$ on one side of $\CS$ meets an anyon $y$ on the other span the Hilbert space on $S^2$, with $\CS$ crossing the sphere along its equator and with punctures $x$ and $\bar y$ on the two hemispheres. The dimension of this Hilbert space is the partition function of this configuration on $S^2\times S^1$, and is equal to the matrix element, $\bra{x}\CS\ket{y}_{T^2}$, of $\CS$ wrapped on $T^2$. For a simple surface in an Abelian theory, these dimensions are $0$ or $1$, and their support, $\CL_{\CS}$, is a Lagrangian subgroup of $\CA\times\bar{\CA}$ that determines $\CS$ \cite{Kapustin:2010hk,Fuchs:2012dt}. The data relevant for gauging is
\begin{align}\label{eq:s3-Gamma}
\Gamma_\CS:=\CL_\CS\cap(\CB\times\CB)=\big\{(g_1,g_2)\in\CB\times\CB~:~\bra{g_1}\CS\ket{g_2}_{T^2}\neq0\big\}~.
\end{align}
Indeed, this is the set of pairs of mesh lines that can meet topologically across the surface, and it forms a group under fusion. For $D(\bZ_2)$ (see \eqref{eq:sixsurfaces}), we find
\begin{align}\label{eq:s3-GammaZ2}
\begin{aligned}
&\Gamma_{\CS_e}=\bZ_2\times\bZ_2~,\qquad \Gamma_{\CS_1}=\{(b,b)\}~,\qquad \Gamma_{\CS_m}=\Gamma_{\CS_f}=0~,\\
&\Gamma_{\CS_{em}}=\{(b,0)\}~,\qquad \Gamma_{\CS_{me}}=\{(0,b)\}~.
\end{aligned}
\end{align}
For $\CS_e$, the junction corresponding to $(\alpha,\beta)$ is the operator $\phi_{\alpha\beta}$ of Sec.~\ref{subsec:Z2acrossgauging}.

To understand how to rigorously track the surfaces under 1-form symmetry gauging, we review the concept of orbifold completion, mostly following the presentation in \cite{Carqueville:2023aak} (see also \cite{Carqueville:2017aoe,Carqueville:2018sld}). Mathematically, the orbifold completion, $\CT_{\rm orb}$, of the 3-category of defects of a TQFT, $\CT$, is also a 3-category of defects. In broad strokes, $\CT_{\rm orb}$ is constructed as follows:
\begin{enumerate}
\item An object of $\CT_{\rm orb}$ is an orbifold datum, $\mathbb{A}$ (physically a generalized gauging of $\CT$), with gauged theory $\CT_\mathbb{A}$. The 1-morphisms fix how surface operators in $\CT$ are transported under gauging. In particular, they consist of a tuple of defects, $(M,\triangleright_M, \triangleleft_M,\cdots)$,\footnote{The dots stand for the 3-isomorphisms $\alpha^l_M$, $\alpha^m_M$, $\alpha^r_M$, $u^l_M$, and $u^r_M$ of \cite[Def.~3.2]{Carqueville:2023aak}, which characterize compatibility of $\triangleleft_M$ and $\triangleright_M$ with the junctions of the sheets. For an $M$ that is a $\CB$-wall (see the definition below), these 3-isomorphisms are trivial (indeed, once the sheets are resolved into $\CB$ lines, they become the bimodule axioms of footnote~\ref{BBbimod}).} where $M$ is a topological surface of $\CT$, while $\triangleleft_M\in\hom(A\square M,M)$ and $\triangleright_M\in\hom(M\square A, M)$ are topological lines where an $A$ sheet of the orbifold datum (see above) ends on $M$.\footnote{Here \lq\lq$\square$" denotes the fusion of parallel surfaces in $\CT$.} This data is tightly constrained by the fact that correlators do not depend on the choice of mesh. In particular, not every surface admits such lines, and a surface $\CS$ of $\CT$ is transported by first dressing it with a sheet of $A$ on each side (see \eqref{eq:s3-W}).
\item The 2- and 3-morphisms, $\ell\in\hom(M,M')$ and $\phi\in\hom(\ell,\ell')$ respectively, fix how line and local operators in $\CT$ are transported under gauging.
\end{enumerate}
Evaluation of the gauged theory on a defect bordism is then defined in terms of $\CT$ with a mesh of $\mathbb{A}$-defects, together with 1-, 2-, and 3-morphisms of the orbifold completion along the surfaces, lines, and points of the defect \cite[Thm.~6.4]{Carqueville:2023aak}. Schematically, we have
\begin{align}\label{eq:s3-orbdef}
\CT_{\mathbb{A}}(X;\CS_\text{orb}) = \CT(X;\CS, \mathbb{A}\text{-mesh})~,
\end{align}
where $X$ is a 3-manifold, $\CS_{\rm orb}$ is an image of the surface $\CS$ of $\CT$, and the junctions at which the mesh meets $\CS$ are part of the data of $\CS_{\rm orb}$. In general, computing $\CT_{\rm orb}$ can be difficult. However, for the orbifold completion that arises from gauging a Lagrangian algebra, the problem reduces to one in $1+1$d TQFT (Sec.~\ref{subsec:s3-main}). The reduction uses the identity 1-morphism, $1_\mathbb{A}$ (i.e., the trivial surface of the gauged theory). This is the sheet $\CS_\CB$ regarded as a bimodule over itself \cite[(3.24)]{Carqueville:2023aak}.\footnote{By independence of the choice of mesh, an extra sheet is invisible.}

In Reshetikhin-Turaev theories such as $D(G)$, the 1-morphisms of $\CT_{\rm orb}$ between commutative algebras (like our $\CB$) can be made explicit \cite{Koppen:2021kry,Carqueville:2023aak}. We encapsulate the relevant structure in the following definition of a \lq\lq $\CB$-wall":\footnote{The term \lq\lq $\CB$-wall" is our nomenclature. In the language of \cite[Def.~2.10]{Koppen:2021kry} and \cite[Sec.~5.2]{Carqueville:2023aak}, this object is referred to as a $\Delta$-separable symmetric Frobenius algebra over $(\CB,\CB)$. For our purposes, it describes the special case of \lq\lq domain walls" in \cite{Koppen:2021kry} when the topological phases on either side are the same. When we write \lq\lq wall" without the \lq\lq$\CB$-" prefix, we have in mind the informal sense of a surface separating two regions.}

\bigskip
\noindent
{\bf Definition:} A $\CB$-wall is a $\Delta$-separable symmetric Frobenius algebra, $M$, in the category of lines of $D(G)$ (which we think of physically as a surface), together with a $\CB$-$\CB$-bimodule structure, ${\triangleleft_M}:\CB\otimes M\to M$ and ${\triangleright_M}:M\otimes\CB\to M$,\footnote{By definition, these operations satisfy ${\triangleleft_M}(a\otimes{\triangleleft_M}(a'\otimes x))={\triangleleft_M}(aa'\otimes x)$ and ${\triangleleft_M}(1\otimes x)=x$. Similar constraints hold for ${\triangleright_M}$, and the two actions commute. Physically, two mesh lines that end next to each other on $M$ may first fuse in the mesh, and the trivial line ends trivially. Given \eqref{eq:s3-wall}, these conditions say that $a\mapsto{\triangleleft_M}(a\otimes1)$ and $a\mapsto{\triangleright_M}(1\otimes a)$ are algebra maps $\CB\to M$, and the two actions then automatically commute.\label{BBbimod}} satisfying, for all simple $a\in\CB$ and homogeneous $x\in M$ (by this latter condition, we mean $x\in{\rm Hom}(c,M)$ for some $c\in\CA$; we abuse notation and write $\beta(a,x):=\beta(a,c)$),
\begin{align}\label{eq:s3-wall}
\begin{aligned}
{\triangleleft_M}(a\otimes x)&={\triangleleft_M}(a\otimes1)\,x~,\qquad {\triangleleft_M}(a\otimes1)\,x=\beta(a,x)\,x\,{\triangleleft_M}(a\otimes1)~,\\
{\triangleright_M}(x\otimes a)&=x\,{\triangleright_M}(1\otimes a)={\triangleright_M}(1\otimes a)\,x~.
\end{aligned}
\end{align}
Physically, we can think of ${\triangleleft_M}(a\otimes1)$ (${\triangleright_M}(1\otimes a)$) as the point operator at which a mesh line $a$ ends on $M$ from the left (right). A sheet ends on $M$ along a line of such endpoints (this is the action ${\triangleleft_M}$ (${\triangleright_M}$) in \cite[Def.~3.2]{Carqueville:2023aak}).\footnote{We follow the conventions of \cite[Def.~3.2]{Carqueville:2023aak}. In \cite[Sec.~5.2]{Carqueville:2023aak}, the roles of $A$ and $B$ are swapped (see footnote~10 there), and so $\triangleright$ denotes the action from the left.} $\CB$-walls are 1-morphisms, $\mathbb{A}\to\mathbb{A}$, of $\CT_{\rm orb}$ \cite[Prop.~5.20, Thm.~5.21]{Carqueville:2023aak}. Indeed, \eqref{eq:s3-wall} is equivalent to \cite[(5.20)]{Carqueville:2023aak} for $A=B=\CB$.\footnote{Setting one input of \cite[(5.20)]{Carqueville:2023aak} to the unit of $M$ shows that each action is multiplication by its endpoint and that the endpoint can be moved past any homogeneous $x\in M$. A mesh line arriving from the left crosses over the anyon line ending at $x$, which gives the braiding $\beta(a,x)$, and one arriving from the right crosses under it (see \cite[Rmk.~2.11(ii)]{Koppen:2021kry} for this choice of crossings), which, in our convention for the braiding, gives $\beta(x,a)=1$. Conversely, associativity of $M$ recovers \cite[(5.20)]{Carqueville:2023aak} for general inputs. The conditions \cite[(5.21)]{Carqueville:2023aak} on the coproduct then follow from the Frobenius property \cite[Rmk.~2.11(i)]{Koppen:2021kry}.}

We can rephrase parts of our discussion in Sec.~\ref{subsec:Z2acrossgauging} in this language. To that end, consider $M=\CS_e=1\oplus e$ in $D(\bZ_2)$. The endpoint, ${\triangleleft_M}(e\otimes1)$, has label $e$, and therefore equals $\lambda e$ for some $\lambda\in\bC$. Since $a\mapsto{\triangleleft_M}(a\otimes1)$ is an algebra map (see footnote~\ref{BBbimod}), its square is ${\triangleleft_M}(e^2\otimes1)={\triangleleft_M}(1\otimes1)=1$, using $e^2=1$ in $\CB$. Since $e^2=1$ in $\CS_e$ as well, ${\triangleleft_M}(e\otimes1)\cdot{\triangleleft_M}(e\otimes1)=\lambda^2=1$. Hence ${\triangleleft_M}(e\otimes1)=\pm e$ and similarly ${\triangleright_M}(1\otimes e)=\pm e$. Both signs are allowed (since $\beta(e,x)=1$ for all $x\in\CS_e$), and the sign on each face is the face spin of \eqref{eq:faceSpin}. On the other hand, $\CS_1=1$ and $\CS_m=1\oplus m$ contain no $e$ line, so the same endpoint would vanish, contradicting the fact that its square is $1$. Hence $\CS_1$ and $\CS_m$ admit no such actions of $\CB$ (the mesh cannot end on them at point operators), and these surfaces are therefore not $\CB$-walls. Physically, a sheet of the mesh can still stop on such a surface (but then it leaves a line there, namely its own free edge on $\CS_1$, and the image of the $e$ line on $\CS_m$). For a fine mesh, these lines cover the surface and form a mesh of $\CB$ on it (i.e., a condensation sheet $\CS_\CB$ on each side). This gives rise to the stacked wall of Sec.~\ref{subsec:s3-wall}.

\subsection{Reducing to a $1+1$d TQFT}\label{subsec:s3-main}
Let us now explain how gauging the electric Lagrangian algebra, $\CB$, of $\CT= D(G)$, allows us to reduce the problem to one in $1+1$d TQFT. This is a generalization of the discussion in Sec. \ref{subsec:Z2acrossgauging} to arbitrary $D(G)$ and arbitrary surfaces. We will also give a more complete discussion of twisted sectors. In the next subsection, we justify our discussion here via orbifold completion.

We can think of the Lagrangian algebra anyon physically as arising from shrinking a tube of the condensed phase with boundary $\p_\CB$ inside $D(G)$ as in \cite{ai2016topological,Kaidi:2021gbs} (see \cite{Buican:2025zpm} for a generalization). When we transform a surface, $\CS$, of $\CT$ wrapping $\Sigma$ across the gauging map, we obtain $\CS_{{\rm orb},\psi}$ in the trivial TQFT, $\CT_\CB$ (this quantity is obtained by inserting a $\CB$-mesh in spacetime parallel and perpendicular to the surface). In addition, one can consider matrix elements of $\CS_{{\rm orb},\psi}$ in the twisted sectors of the dual symmetry of $\CT_\CB$. When expressed in terms of $\CT$, these sectors are created by the lines that braid non-trivially with $\CB$ (i.e., the magnetic lines). For each background of the dual symmetry (i.e., each twisted sector), the gauged bulk theory is invertible (it has a one-dimensional state space and no non-trivial genuine lines). The bulk therefore has no degrees of freedom for the surface defect to interact with, its partition function factorizes from the bulk partition function, and the defect is a $1+1$d TQFT supported on $\Sigma$. The only remaining dependence on the bulk that the defect can detect is through the non-dynamical background gauge field.\footnote{This dependence arises because the restrictions of the background gauge field to the two sides of $\Sigma$ act as background fields for the 0-form symmetry of the $1+1$d TQFT.} The matrix element, between twisted sectors labelled by $\tau$ and $\tau'$ (a choice of twist line on each non-contractible cycle of the handlebody), of the orbifolded surface over $\Sigma_g$ is
\begin{equation}\label{eq:s3-handlebody}
    \bra{\tau}\CS_{{\rm orb},\psi}\ket{\tau'}_{\Sigma_g} = \CT\big(\#^g(S^2\times S^1);\,\tau,\tau',\,\CS(\Sigma_g),\,\CB\text{-mesh}\big)~.
\end{equation}
In arriving at this equation, we use gluing to evaluate the inner product as a path integral on the double of the genus-$g$ handlebody. The expression in \eqref{eq:s3-handlebody} is already a manifestation of orbifold completion. Indeed, by \eqref{eq:s3-orbdef}, the inner product is first a path integral of $\CT_\CB$, which we then express in terms of $\CT$ with the orbifold datum associated with $\CB$ placed on spacetime.

\begin{figure}[t]
\centering
\makebox[\textwidth][c]{\hspace{-3.5cm}\input{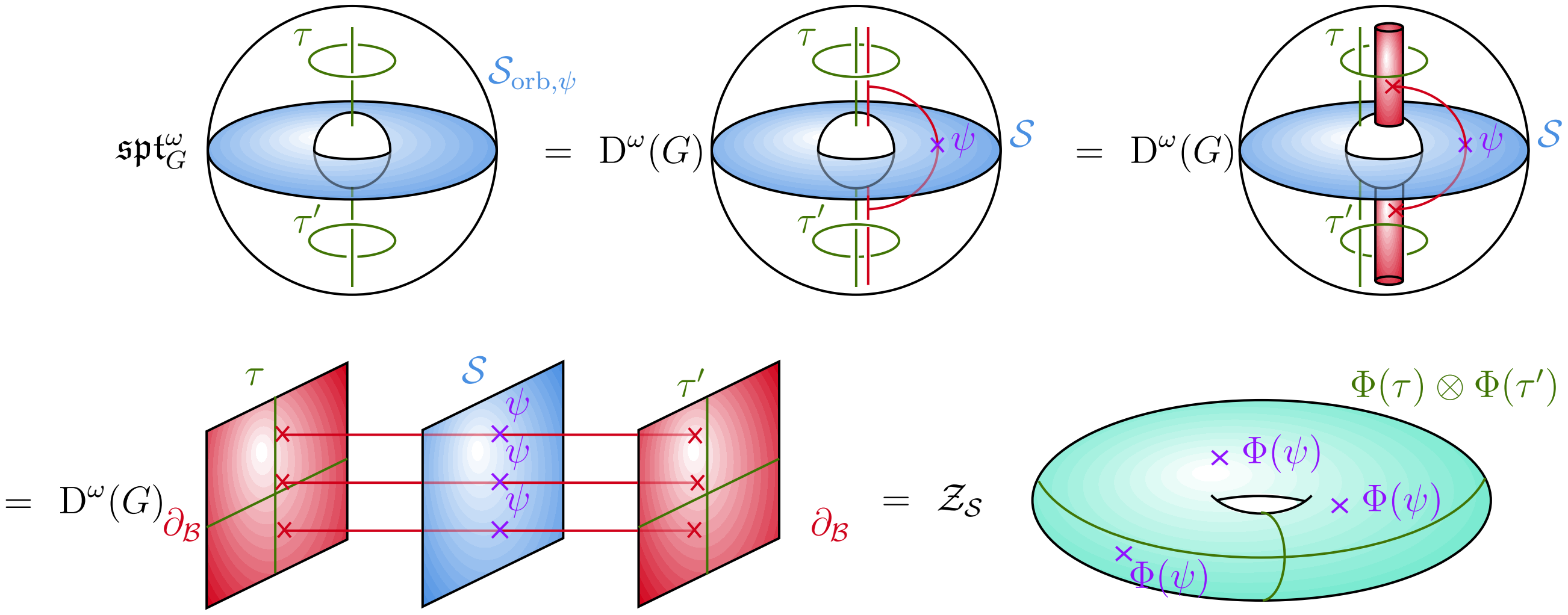}}
\caption{The matrix elements of the transformed surface. Here we consider $\CS_{{\rm orb},\psi}$ over $T^2$. Matrix elements in the twisted sectors of the dual symmetry are given by $S^2\times S^1$ path integrals of the SPT. Relating these to gauge theory partition functions with a mesh, we are able to convert this into a SymTFT sandwich on $T^2 \times I$ with defects inserted, by expanding the algebra anyon $\CB$ along the $S^1$ cycle into the gapped boundary $\p_\CB$. The insertion of $\psi$ junctions wherever the mesh crosses $\CS$ will manifest as gauging a 1-form symmetry in $1+1$d. In the language of orbifold completion, the two boundaries of the opened tube are the sheets of the stacked wall $W_\CS$ of \eqref{eq:s3-W}. In the text we focus on the case $\omega=0$.}
\label{fig:innerproduct}
\end{figure}

Now, given the fact that $\CB$ is a Lagrangian algebra, one can expand the lines parallel to $\Sigma_g$ into gapped boundaries, and the entire defect bordism is equivalent to a SymTFT sandwich on $\Sigma_g \times [0,1]$, with $\CS$ wrapping $\Sigma_g$ in the middle and the remaining mesh stretched across
\begin{equation}\label{eq:s3-sandwich}
\bra{\tau}\CS_{{\rm orb},\psi}\ket{\tau'}_{\Sigma_g} = \lambda^{\chi(\Sigma_g)}\,\bra{\p_\CB}\, \eta_m(\tau)^\dagger\, \CS \, \eta_m(\tau') \,\ket{\p_\CB}_{\Sigma_g;\,\text{mesh}}~.
\end{equation}
To understand this procedure in more detail, note that the fine mesh turns $\CT$ into the gauged theory away from a thin slab around the surface $\Sigma_g$ wrapped by $\CS$, and the edge of the slab is the half-gauging interface \cite{Roumpedakis:2022aik}. This interface is a topological boundary of $\CT$ if and only if the gauged theory is invertible (i.e., if and only if $\CB$ is Lagrangian). In that case the boundary is $\p_\CB$ (up to an Euler counterterm, $\lambda^{\chi(\Sigma_g)}$). This is the tube of Fig.~\ref{fig:innerproduct} opening into the boundary. Only mesh lines transverse to $\Sigma_g$ enter the slab, where they cross $\CS$ via the $\psi$ junction. The utility of recognizing a SymTFT sandwich is that we may then perform a dimensional reduction and obtain a $1+1$d TQFT partition function
\begin{equation}\label{eq:s3-matrixelement}
\bra{\tau}\CS_{{\rm orb},\psi}\ket{\tau'}_{\Sigma_g}=\lambda^{\chi(\Sigma_g)}\,\CZ_\CS\big(\Sigma_g;\,\Phi(\tau,\tau'),\,\Phi(\psi)\big)~.
\end{equation}
Here $\Phi(\tau,\tau')$ are 0-form symmetry lines in $1+1$d that come from the lines in $\CT$ arising from the twisted sector, and $\Phi(\psi)$ is a topological point operator in $1+1$d that comes from a $\CB$ line in $\CT$ crossing $\CS$ with junction $\psi$. This operator is inserted everywhere on $\Sigma_g$ and is suggestive of gauging a 1-form symmetry. Note that $\psi$ is not fixed by the orbifold datum. Instead, it is additional data that, together with $\CS$, specifies the 1-morphism of the orbifold completion (by which we mean the surface, $\CS_{{\rm orb},\psi}$, of the gauged theory).

Let us now further elaborate on how to gauge a 1-form symmetry in $1+1$d. The remainder of the argument is a straightforward generalization of Sec.~\ref{subsec:Z2acrossgauging} from $\mathbb{C}[\bZ_2\times\bZ_2]$ to $\mathbb{C}[\Gamma_\CS]$. Indeed, the $\phi_{\alpha\beta}$ operators become $\phi_g$ with $g\in\Gamma_\CS$ (see \eqref{eq:s3-Gamma}), while the primitive idempotents, $e_{pq}$, of \eqref{eq:eab} become $e_\rho$ with $\rho\in\widehat\Gamma_\CS$, and the fifteen junctions become the $2^{|\Gamma_\CS|}-1$ non-empty subsets of $\widehat\Gamma_\CS$. Two statements for $\CS_e$ need to be properly generalized. First, we should describe which idempotents gauge a subgroup with discrete torsion (see \eqref{eq:s3-coset} below). Second, we must argue that the endpoint operators multiply as in the untwisted group algebra (see the below discussion of the reduced theory).

To set up the rest of our discussion, let us take $\mathbb{C}[\Gamma_\CS]$ to be the commutative Frobenius algebra associated with the group $\Gamma_\CS$ having basis $\phi_g$, product $\phi_g\phi_h=\phi_{g+h}$, and trace $\epsilon(\phi_g)=\delta_{g,0}$ (see the discussion around \eqref{eq:CZ2}). As we have mentioned above, the $\phi_g$ are the topological point operators of the $1+1$d TQFT with this algebra (we argue below that this TQFT is $\CZ_\CS$). These operators therefore generate its $\Gamma_\CS$ 1-form symmetry.

In such a TQFT, a 1-form symmetry gauging, $\Psi^{(1)}$, is specified by an idempotent topological point operator, $\psi$ (i.e., $\psi\,\psi=\psi$ under fusion), built from the generators of the 1-form symmetry. For $\CZ_\CS$, the gauged partition function, $(\CZ_\CS/\Psi^{(1)})(\Sigma)$, is the partition function on $\Sigma$ with $\psi$ inserted at every vertex of a dual triangulation of $\Sigma$. Since $\psi$ is topological and is an idempotent, it suffices to insert it once on each connected component of $\Sigma$.

To find the idempotents, let us expand $\psi=\sum_{g\in\Gamma_\CS}\psi[g]\,\phi_g$. The condition $\psi\,\psi=\psi$ amounts to the fact that an idempotent equals its own convolution over $\Gamma_\CS$. The Fourier transform, $\mathcal{F}(\psi)[\rho]:=\sum_{g}\psi[g]\,\overline{\rho(g)}$ with $\rho\in\widehat\Gamma_\CS$, turns convolution into multiplication, so $\mathcal{F}(\psi)[\rho]\in\{0,1\}$ for every $\rho$. Inverting the Fourier transform gives
\begin{align}\label{eq:s3-psisolution}
    \psi = \sum_{\rho \in \Delta} e_\rho~,\qquad e_\rho:=\frac{1}{|\Gamma_\CS|}\sum_{g\in\Gamma_\CS}\rho(g)\,\phi_g~,\qquad e_\rho\,e_{\rho'}=\delta_{\rho,\rho'}\,e_\rho~,
\end{align}
where $\Delta\subseteq\widehat\Gamma_\CS$ is any subset (not necessarily a subgroup), and so there are indeed $2^{|\Gamma_\CS|}-1$ non-zero idempotents. The $e_\rho$ are the primitive idempotents (i.e., the vacua of $\CZ_\CS$ \cite{Moore:2006dw}), and they reduce to \eqref{eq:eab} for $\Gamma_\CS=\bZ_2\times\bZ_2$. Inserting $\psi$ projects onto the vacua in $\Delta$. Since $\epsilon(e_\rho)=1/|\Gamma_\CS|$, each vacuum contributes $|\Gamma_\CS|^{g-1}$ on $\Sigma_g$, and
\begin{align}\label{eq:s3-2dZ}
    \CZ_\CS(\Sigma_g;\psi)=|\Delta|\,|\Gamma_\CS|^{g-1}~.
\end{align}
In particular, the gauged theory has $|\Delta|$ states on $S^1$, and \eqref{eq:s3-2dZ} reduces to \eqref{eq:CZ2} for $\Gamma_\CS=\bZ_2$ and $\Delta=\widehat\Gamma_\CS$.

Now, as in Sec. \ref{subsec:Z2acrossgauging}, gauging a subgroup, $H\le\Gamma_\CS$, with discrete torsion is the special case
\begin{equation}\label{eq:s3-coset}
\psi=\frac{1}{|H|}\sum_{h\in H}\chi(h)\,\phi_h=\sum_{\rho\,:\,\rho|_H=\chi}e_\rho~.
\end{equation}
Clearly, the characters satisfying $\rho|_H=\chi\in\widehat H$ (here $\chi$ is the discrete torsion) form a coset of $H^\perp:=\{\rho\in\widehat\Gamma_\CS:\rho|_H=1\}$, and every coset of every subgroup of $\widehat\Gamma_\CS$ arises in this way. Therefore, an idempotent gauges a subgroup with discrete torsion if and only if $\Delta$ is a coset of a subgroup of $\widehat\Gamma_\CS$, and the remaining idempotents are direct sums of these. Recall that, for $\Gamma_\CS=\bZ_2\times\bZ_2$, there are $1+6+4=11$ such cosets (they arise from gauged subgroups, $H\le\Gamma_\CS$,  of order one, two, and four respectively), which together constitute the eleven subgroup junctions in Table~\ref{tab:Sejunctions}.

Let us now show that the Frobenius algebra of $\CZ_\CS$ (i.e., of the SymTFT sandwich in \eqref{eq:s3-sandwich}) is $\mathbb{C}[\Gamma_\CS]$. To that end, note that the local operators of the reduced theory descend from lines of $\CT$ stretched across the interval. Such a configuration consists of a $g_1\in\CB$ line running from the left boundary to $\CS$, and a $g_2\in\CB$ line running from $\CS$ to the right boundary, together with three junctions (one on each $\p_\CB$ boundary and one on $\CS$). The junction spaces on the boundaries are one-dimensional, and the junction space on $\CS$ has dimension $\bra{g_1}\CS\ket{g_2}_{T^2}\in\{0,1\}$. Hence, by \eqref{eq:s3-Gamma}, there is a basis of junctions, $\alpha[g]$, with $g=(g_1,g_2)\in\Gamma_\CS$. Fusion of bulk lines then descends to
\begin{equation}\label{eq:s3-alphafusion}
\alpha[g]\,\alpha[h]=\mathcal{P}(g,h)\,\alpha[g+h]~,
\end{equation}
for some $\mathcal{P}(g,h)\in\mathbb{C}^\times$.\footnote{We will show that this product does not vanish in Theorem~\ref{thm:s3-main}(ii).} Associativity of fusion implies that $\mathcal{P}$ is a 2-cocycle. Moreover, a change of basis, $\alpha[g]\to\lambda[g]\,\alpha[g]$, shifts $\mathcal{P}$ by a coboundary.\footnote{The cocycle, $\mathcal{P}$, is the analog of the symmetry action on fusion vertices, $U_k(a,b;c)$, of \cite{Barkeshli:2014cna}. In that context, $U_k(a,b;c)$ is the transformation that arises when a fusion vertex of the lines $a$ and $b$ is passed through an invertible symmetry sheet labelled by $k$. Here, the mesh lines play the role of $a$ and $b$, the surface, $\CS$, plays the role of the symmetry sheet, and $\mathcal{P}(g,h)$ compares crossing $\CS$ and then fusing with fusing and then crossing. The change of basis, $\alpha[g]\to\lambda[g]\,\alpha[g]$, is the generalization of the gauge transformation of \cite{Barkeshli:2014cna}. For an invertible $\CS$ that maps $\CB$ to itself, $\mathcal{P}$ is the restriction of $U$ to the lines of $\CB$ (up to such a gauge transformation). Note that, in \cite{Barkeshli:2014cna}, the symmetry sheet is extrinsic, and $U$ is part of the data specifying it. On the other hand, here $\CS$ is built from lines of $\CT$ (see Sec.~\ref{subsec:s3-wall}), so $\mathcal{P}$ is fixed by the fusion and braiding of $\CT$, and we will imminently argue that it can be trivialised.} In addition, the fusion of local operators in a $1+1$d TQFT is commutative, so we conclude that $\mathcal{P}$ is symmetric. Now, a symmetric 2-cocycle on a finite Abelian group is a coboundary, and so we can choose a basis in which $\mathcal{P}=1$.\footnote{This choice of basis is unique up to multiplication by a character of $\Gamma_\CS$.} Next, let $\Phi$ denote the map from the junction spaces to the local operators of the reduced theory. In this basis, $\Phi(\alpha[g])=\phi_g$, and the algebra of local operators is the untwisted group algebra, $\mathbb{C}[\Gamma_\CS]$. This is the general form of the relations $\phi_{10}^2=\phi_{01}^2=\phi_{00}$ and $\phi_{10}\phi_{01}=\phi_{11}$ that we found for $\CS_e$. The trace is the one-point function on $S^2$ (i.e., the partition function of the sandwich on $S^2\times I$ with a single stretched line), which gives $\epsilon(\phi_g)=\delta_{g,0}$.

Next, note that a general junction is a vector, $\psi=\sum_{g\in\Gamma_\CS}\psi[g]\,\alpha[g]$, and each mesh line crossing $\CS$ inserts $\Phi(\psi)=\sum_{g}\psi[g]\,\phi_g$. As in Sec.~\ref{subsec:Z2acrossgauging}, two neighboring mesh lines can be fused into one, so the result is independent of the mesh only if $\Phi(\psi)\,\Phi(\psi)=\Phi(\psi)$. By \eqref{eq:s3-psisolution}, the images of $\CS$ are therefore labelled by the non-empty subsets $\Delta\subseteq\widehat\Gamma_\CS$, and \eqref{eq:s3-matrixelement} is a 1-form gauging in the sense described above. Note that this result is the claim \eqref{eq:s3-keyclaim}.\footnote{As a check and a connection with our earlier discussion, note that, for $\CS_e$, we recover the fifteen images of Table~\ref{tab:Sejunctions}. Note also that \eqref{eq:s3-GammaZ2} shows $\CS_1$, $\CS_{em}$, and $\CS_{me}$ have three images each, while $\CS_m$ and $\CS_f$ both have unique images.}

Finally, let us return to the twisted sectors and describe them in more detail. Moving $\phi_{(g_1,g_2)}$ across $\Phi(\tau,\tau')$ braids $g_1$ with the twist line on the left of $\CS$ and $g_2$ with the twist line on the right. Therefore, $\Phi(\tau,\tau')$ multiplies $\phi_{(g_1,g_2)}$ by $\rho_{\tau,\tau'}(g_1,g_2):=g_1(\tau)\,\overline{g_2(\tau')}$, where $\rho_{\tau,\tau'}\in\widehat\Gamma_\CS$ (the conjugation arises from the adjoint in \eqref{eq:s3-sandwich}), and it maps $e_\rho\to e_{\rho\,\rho_{\tau,\tau'}}$. Making contact with our earlier $\CS_e$ discussion, we note these are the face flips of Sec.~\ref{subsec:Z2acrossgauging}. Since $e_\rho\,e_{\rho'}=0$ for $\rho\ne\rho'$, a line wrapping a cycle contributes only if it maps each vacuum to itself. Therefore, using \eqref{eq:s3-2dZ}, we find
\begin{align}\label{eq:s3-twistedresult}
\bra{\tau}\CS_{{\rm orb},\psi}\ket{\tau'}_{\Sigma_g}=\lambda^{\chi(\Sigma_g)}\,|\Delta|\,|\Gamma_\CS|^{g-1}\,\prod_{i=1}^g\delta_{\rho_{\tau_i,\tau'_i},1}~,
\end{align}
where $\tau_i$ and $\tau'_i$ are the twists along the $i$-th cycle of the handlebody. For $\CS_e$, this quantity vanishes unless $\tau=\tau'=0$ and gives $|\Delta|$ states on $T^2$ for every junction. This result is in agreement with Table~\ref{tab:Sejunctions}. For $\Delta_+$, it reproduces \eqref{eq:CZ2ahat} up to an Euler counterterm.

\subsection{The main theorem}\label{subsec:s3-wall}
We now use the orbifold completion construction to make the derivation of Sec.~\ref{subsec:s3-main} precise. To that end, in the orbifold defect TQFT,  every sheet of the $\CB$ mesh that meets a defect surface ends on a line along the surface. This line is labeled by one of the $\triangleleft$ or $\triangleright$ actions of the corresponding 1-morphism of $\CT_{\rm orb}$  \cite{Carqueville:2023aak}. Importantly, as we argued below \eqref{eq:s3-wall} for $\CS_1$ and $\CS_m$ in $D(\bZ_2)$, an arbitrary surface, $\CS$, of $\CT$ need not admit such actions. 

The canonical way to supply these actions is by placing an $\CS_\CB$ sheet parallel to $\Sigma$ on each side of $\CS$ (with nothing else in between). The transverse sheets then end on the parallel $\CS_\CB$ sheets, which absorb them through the orbifold datum multiplication. The mesh therefore sees the stacked wall
\begin{align}\label{eq:s3-W}
W_\CS:=\CS_\CB\,\square\,\CS\,\square\,\CS_\CB~.
\end{align}
For a Lagrangian algebra, the sheet factorizes as $\CS_\CB=\ket{\p_\CB}\bra{\p_\CB}$, since the higher gauging of the electric lines projects onto trivial holonomy (as in \eqref{eq:Sehighergauging} for $D(\bZ_2)$ and \cite{Roumpedakis:2022aik}). Therefore, on closed $\Sigma$, we have
\begin{align}\label{eq:s3-factor}
W_\CS(\Sigma)=\ket{\p_\CB}\bra{\p_\CB}\CS\ket{\p_\CB}\bra{\p_\CB}=\CZ_\CS(\Sigma)\cdot\CS_\CB(\Sigma)~.
\end{align}
In other words, $W_\CS$ is the trivial surface, $1_\mathbb{A}=\CS_\CB$, of the gauged theory dressed by the $1+1$d TQFT, $\CZ_\CS$, of \eqref{eq:s3-keyclaim}. Note that no $\CB$ line crosses $\CS$ in $W_\CS$. This is the image with $\Delta=\widehat\Gamma_\CS$ in \eqref{eq:s3-psisolution} (for $\CS_e$ in $D(\bZ_2)$, it is the junction $\hat\Gamma$ of Table~\ref{tab:Sejunctions}).  All other images of $\CS$ are obtained by inserting $\CB$ lines that are emitted from one $\CS_\CB$ sheet, cross $\CS$, and then are absorbed on the other. Therefore, the only freedom remaining is the point operator at which such a line crosses $\CS$ (see also the recent discussion in \cite{wang2026compatible}). Next, we will describe these point operators in more detail.

As in the definition of a $\CB$-wall, we represent a more general surface, $\CS$, by a $\Delta$-separable symmetric Frobenius algebra in the category of lines of $D(G)$ (we also call this algebra $\CS$). A mesh line just to the left (right) of $\CS$ is the $\CS$-$\CS$-bimodule $\CB\otimes\CS$ ($\CS\otimes\CB$) with the actions
\begin{align}\label{eq:s3-bimod}
\begin{aligned}
y\cdot(a\otimes x)&=\beta(a,y)^{-1}\,a\otimes yx~,& (a\otimes x)\cdot y&=a\otimes xy~,\\
y\cdot(x\otimes a)&=yx\otimes a~,& (x\otimes a)\cdot y&=\beta(y,a)^{-1}\,xy\otimes a=xy\otimes a~,
\end{aligned}
\end{align}
for simple $a\in\CB$ and homogeneous $x,y\in\CS$. As in the discussion around \eqref{eq:s3-wall}, a line on the left crosses over the lines of $\CS$, and a line on the right crosses under them. We define the \lq\lq crossing space" of $\CS$, $V_\CS$, to be the space of topological point operators at which a mesh line arriving from the left of $\CS$ leaves to the right (after action by $\CS$). In other words,
\begin{align}\label{eq:s3-V}
\begin{aligned}
V_\CS&:={\rm Hom}_{\CS\text{-}\CS}\big(\CB\otimes\CS,\ \CS\otimes\CB\big)=\bigoplus_{(g_1,g_2)\in\Gamma_\CS}V_\CS^{(g_1,g_2)}~,\\
V_\CS^{(g_1,g_2)}&:={\rm Hom}_{\CS\text{-}\CS}\big(g_1\otimes\CS,\ \CS\otimes g_2\big)~.
\end{aligned}
\end{align}
The sector $V_\CS^{(g_1,g_2)}$ is the space of junctions at which the line $g_1$ turns into $g_2$ across $\CS$ (it is spanned by the junction $\alpha[g]$ of Sec.~\ref{subsec:s3-main}, with $g:=(g_1,g_2)$). The dimension of this sector is $\bra{g_1}\CS\ket{g_2}_{T^2}$ (e.g., see \cite{Kapustin:2010hk,Fuchs:2012dt}). In particular, it is non-zero if and only if $(g_1,g_2)\in\Gamma_\CS$.

Now, the \lq\lq crossing product" fuses two neighboring crossings by splitting the incoming line, crossing with $\psi'$ on the inner strand and $\psi$ on the outer strand, and merging
\begin{align}\label{eq:s3-star}
\psi\ast\psi':=(1\otimes\mu_\CB)\,(\psi\otimes1)\,(1\otimes\psi')\,(\mu^\dagger_\CB\otimes1)~.
\end{align}
This is precisely the fusion in \eqref{eq:s3-alphafusion}. The stacked wall, $W_\CS=\CB\otimes\CS\otimes\CB$, has the product and actions
\begin{align}\label{eq:s3-Wprod}
\begin{aligned}
(a\otimes x\otimes c)(a'\otimes x'\otimes c')&=\beta(a',x)^{-1}\,aa'\otimes xx'\otimes cc'~,\\
{\triangleleft_{W_\CS}}\big(a\otimes(a'\otimes x\otimes c)\big)&=aa'\otimes x\otimes c~,\\
{\triangleright_{W_\CS}}\big((a\otimes x\otimes c)\otimes c'\big)&=a\otimes x\otimes cc'~.
\end{aligned}
\end{align}
We define the \lq\lq sandwich map" to be the process in which a mesh line is emitted from the left sheet, crosses $\CS$, and is absorbed by the right sheet
\begin{equation}\label{eq:s3-Phi}
\Phi(\psi):=(1\otimes1\otimes\mu_\CB)\,(1\otimes\psi\otimes1)\,(\mu^\dagger_\CB\otimes1\otimes1)\ \in\ {\rm End}(W_\CS)~.
\end{equation}
This is the precise form of the $\Phi$ map appearing in Sec.~\ref{subsec:s3-main}. Finally, let $1_{W_\CS}$ be the trivial line on $W_\CS$ (i.e., $W_\CS$ regarded as a bimodule over itself). Its endomorphisms, ${\rm End}(1_{W_\CS})\subset{\rm End}(W_\CS)$, are the maps that commute with left and right multiplication by $W_\CS$, and hence with the endings of the mesh in \eqref{eq:s3-Wprod}. These maps can therefore be moved freely on $W_\CS$, and so ${\rm End}(1_{W_\CS})$ is the algebra of topological point operators on $W_\CS$. Each element is right multiplication, $R_z$, by a central element, $z$, of $W_\CS$. An image of $\CS$ under gauging $\CB$ is a summand, $\CS_{{\rm orb},\psi}:=zW_\CS=\{zw:w\in W_\CS\}$, where $R_z\neq0$ is an idempotent of ${\rm End}(1_{W_\CS})$, and $\psi$ is the corresponding junction with $\Phi(\psi)=R_z$ (that it exists and is unique follows from Theorem~\ref{thm:s3-main}(ii) below). However, we stress that distinct images can be isomorphic as surfaces of the gauged theory (see Sec.~\ref{subsec:s3-counts}).

We are now ready to prove the central theorem of this section:
\bigskip
\begin{theorem}\label{thm:s3-main}
Let $G$ be a finite Abelian group, let $\CB=\mathbb{C}[\widehat G]$ be the electric Lagrangian algebra of $D(G)$, and let $\CS$ be a simple surface of $D(G)$. Then the following statements hold:
\begin{enumerate}[(i)]
\item {\bf (Existence of a canonical image)} $W_\CS$ is a $\CB$-wall, and is therefore a surface of $\mathfrak{spt}^0_G$ (i.e., it is a 1-morphism, $\mathbb{A}\to\mathbb{A}$, of $\CT_{\rm orb}$). On a closed surface, $\Sigma$, it satisfies \eqref{eq:s3-factor}.
\item {\bf (All images)} The sandwich map \eqref{eq:s3-Phi} is an isomorphism of algebras
\begin{align}\label{eq:s3-iso}
\Phi:\ (V_\CS,\ast)\ \xrightarrow{\ \cong\ }\ {\rm End}(1_{W_\CS})=\{R_z~:~z\in Z(W_\CS)_0\}~,
\end{align}
where $Z(W_\CS)_0$ is the degree-zero part of the center of $W_\CS$ (the central elements with trivial anyon charge). Both algebras are isomorphic to $\mathbb{C}[\Gamma_\CS]$ (the algebra of local operators of $\CZ_\CS$), and the sector $V^{(g_1,g_2)}_\CS$ maps to $\mathbb{C}\,\phi_{(g_1,g_2)}$. As a result, the non-zero solutions of $\psi\ast\psi=\psi$, the non-zero idempotents, $z$, of $\mathbb{C}[\Gamma_\CS]$, the non-empty subsets $\Delta\subseteq\widehat\Gamma_\CS$, and the images, $zW_\CS$, are in bijection. In particular, there are $2^{|\Gamma_\CS|}-1$ images. Finally, the image labelled by $\Delta$ has $|\Delta|$ vacua, and it is indecomposable if and only if $|\Delta|=1$.
\item {\bf (No loss from stacking)} Let $M$ be any $\CB$-wall, with crossing $\psi_M:={\triangleright_M^\dagger}\circ{\triangleleft_M}$ (end from the left, then re-emit to the right, see \eqref{eq:s3-emission}). Then $\Phi(\psi_M)=R_z$ for a central idempotent, $z$, and $M\cong zW_M$. In particular, $\psi_M\ast\psi_M=\psi_M$.
\end{enumerate}
\end{theorem}

\noindent Before proceeding to prove this theorem, let us make a few explanatory comments:
\begin{enumerate}
\item Parts (i) and (ii) prove the claim \eqref{eq:s3-keyclaim} for $D(G)$ and its electric Lagrangian algebra. Indeed, by (i), $W_\CS$ satisfies \eqref{eq:s3-factor}, and, by (ii), every image of $\CS$ is obtained from $W_\CS$ by an idempotent of $\mathbb{C}[\Gamma_\CS]$. 
\item Moreover, the counit, $\varepsilon_\CB\otimes\varepsilon_\CS\otimes\varepsilon_\CB$, of $W_\CS$ vanishes on $a\otimes x\otimes c$ unless $a=c=1$, so on $Z(W_\CS)_0$ it is a multiple of the trace $\epsilon(\phi_g)=\delta_{g,0}$ of Sec.~\ref{subsec:s3-main}. The two Frobenius algebras therefore agree up to the normalization of the trace (i.e., up to an Euler counterterm). On closed $\Sigma$, the image, $zW_\CS$, then evaluates to $(\CZ_\CS/\Psi^{(1)})(\Sigma)$, where $\Psi^{(1)}$ is the 1-form symmetry gauging specified by $z$ (again, up to an Euler counterterm).
\item Part (iii) shows that nothing is lost by stacking. Indeed, if the mesh can end directly on a surface, $M$ (i.e., if $M$ is a $\CB$-wall), then $M$ is isomorphic to a summand, $zW_M$, of $W_M$. This summand is selected by the crossing, $\psi_M$, in which a mesh line ends on $M$ from the left and is re-emitted to the right. For example, $\CS_e$ with endpoint signs $(-1)^p$ and $(-1)^q$ on its two faces is the image $\rho_{pq}$ of Table~\ref{tab:Sejunctions}.
\end{enumerate}

\begin{proof}
We will make use of the braiding, $\beta$ (defined above \eqref{eq:s3-Calg}), the structure maps for $\CB$ in \eqref{eq:s3-Calg}, and the bimodules discussed around \eqref{eq:s3-bimod}. These bimodules are the restrictions of the regular bimodules of the stacked algebras $\CB\otimes\CS$ and $\CS\otimes\CB$ (with products as in \eqref{eq:s3-Wprod}). We prove each statement of the theorem in turn:

\smallskip
\noindent
{\it (i)} We begin by noting that \eqref{eq:s3-Wprod} implies ${\triangleleft_{W_\CS}}$ and ${\triangleright_{W_\CS}}$ are left multiplication by $a\otimes1\otimes1$ and right multiplication by $1\otimes1\otimes c$ respectively. Hence, ${\triangleleft_{W_\CS}}$ and ${\triangleright_{W_\CS}}$ form a bimodule structure in which each action is multiplication by its endpoint. It remains to check \eqref{eq:s3-wall}. To verify the second line of \eqref{eq:s3-wall}, note that the right endpoint, ${\triangleright_{W_\CS}}(1\otimes c)=1\otimes1\otimes c$, commutes with every element of $W_\CS$. Indeed, no braiding phase in \eqref{eq:s3-Wprod} involves the third tensor factor, because $\beta(\,\cdot\,,c)=1$ for electric $c$. To check the first line, note that ${\triangleleft_{W_\CS}}(a\otimes1)\,(a'\otimes x\otimes c)=aa'\otimes x\otimes c$, while $(a'\otimes x\otimes c)\,{\triangleleft_{W_\CS}}(a\otimes1)=\beta(a,x)^{-1}\,a'a\otimes x\otimes c$ (this is the commutation relation in the first line of \eqref{eq:s3-wall}). The braided tensor product of $\Delta$-separable symmetric Frobenius algebras is again a $\Delta$-separable symmetric Frobenius algebra (this time with counit $\varepsilon_\CB\otimes\varepsilon_\CS\otimes\varepsilon_\CB$). Indeed, the braiding phases in the product and the coproduct cancel pairwise, and the pairing is symmetric because $\beta$ is a bicharacter (which crucially implies that $\beta(a^{-1},x)=\beta(a,x^{-1})$). Hence, as promised, $W_\CS$ is indeed a $\CB$-wall. Finally, as we have already seen, equation \eqref{eq:s3-factor} follows from the fact that $\CS_\CB=\ket{\p_\CB}\bra{\p_\CB}$.

\smallskip
\noindent
{\it(ii)} The proof has six steps. The first four together imply that $\Phi$ is an isomorphism of algebras onto ${\rm End}(1_{W_\CS})$, the fifth identifies this algebra with $\mathbb{C}[\Gamma_\CS]$, and the final step classifies the images.

First, we show that $\Phi$ maps $V_\CS$ into ${\rm End}(1_{W_\CS})$ (i.e., we show that, for every $\psi\in V_\CS$, $\Phi(\psi)$ is right multiplication by a central degree zero element of $W_\CS$). To understand this claim, note that, since $\psi\in V_\CS$ preserves the anyon charge and is a map of right $\CS$-modules, it has the form
\begin{align}\label{eq:s3-psicomp}
\psi(g_1\otimes x)=\sum_{g_2\in\CB}s_{g_1,g_2}\,x\otimes g_2~,
\end{align}
where $s_{g_1,g_2}\in\CS$ has charge $g_1\,g_2^{-1}$ and is the component of $\psi$ in the sector $(g_1,g_2)$. By \eqref{eq:s3-bimod}, $\psi$ is a map of left $\CS$-modules if and only if
\begin{align}\label{eq:s3-scond}
s_{g_1,g_2}\,y=\beta(g_1,y)\,y\,s_{g_1,g_2}\qquad\text{for all homogeneous }y\in\CS~.
\end{align}
Inserting \eqref{eq:s3-psicomp} and \eqref{eq:s3-Calg} into \eqref{eq:s3-Phi}, and then using \eqref{eq:s3-scond} and \eqref{eq:s3-Wprod}, we find
\begin{align}\label{eq:s3-zpsi}
\begin{aligned}
\Phi(\psi)(a\otimes x\otimes c)&=\frac{1}{|G|}\sum_{g_1,g_2\in\CB}ag_1^{-1}\otimes s_{g_1,g_2}\,x\otimes g_2c=(a\otimes x\otimes c)\,z_\psi~,\\
z_\psi&:=\frac{1}{|G|}\sum_{g_1,g_2\in\CB}g_1^{-1}\otimes s_{g_1,g_2}\otimes g_2~.
\end{aligned}
\end{align}
Hence $\Phi(\psi)=R_{z_\psi}$. The element $z_\psi$ has degree zero. Moreover, it is central. To understand this latter point, note that, by \eqref{eq:s3-Wprod}, $z_\psi\,(a\otimes x\otimes c)$ is also given by the middle expression in \eqref{eq:s3-zpsi} (because $s_{g_1,g_2}$ is electric and so $\beta(a,s_{g_1,g_2})=1$). This step does not suppose that $\CS$ is simple. Conversely, a bimodule endomorphism, $f$, of an algebra satisfies $f(x)=xf(1)=f(1)x$, so every bimodule endomorphism of $W_\CS$ is $R_z$ with $z=f(1)$ central of degree zero.

Next, we show that $\Phi$ is a unital algebra map. To that end, note that in $\Phi(\psi)\Phi(\psi')$, the middle factors, $(1\otimes1\otimes\mu_\CB)$ and $(\mu^\dagger_\CB\otimes1\otimes1)$, act on different tensor factors and can be moved past $\psi$ and $\psi'$. Associativity of $\mu_\CB$ and coassociativity of $\mu_\CB^\dagger$ then assemble the middle into $1\otimes(\psi\ast\psi')\otimes1$, so that $\Phi(\psi)\Phi(\psi')=\Phi(\psi\ast\psi')$. Moreover, the unit of $(V_\CS,\ast)$ is $U_\CS:=(1\otimes u_\CB)(\varepsilon_\CB\otimes1)$, where $u_\CB$ is the unit of $\CB$ (i.e., the incoming line ends on the left of $\CS$, and an unrelated line starts on the right), and $\Phi(U_\CS)={\rm id}$. Both statements follow from the counit and unit axioms.

Third, we show that $\Phi$ is injective. To that end, note that $\psi$ can be recovered from $\Phi(\psi)$, since $(\varepsilon_\CB\otimes1\otimes1)\,\Phi(\psi)\,(1\otimes1\otimes u_\CB)=\psi$ by the counit and unit axioms. Pictorially, we start the strand of the right sheet from the vacuum and end the strand of the left sheet on the vacuum, thereby undoing the splitting and merging in \eqref{eq:s3-Phi} and leaving only the crossing. Hence $\Phi(\psi)=\Phi(\psi')$ implies $\psi=\psi'$.

Next, we need to show that $\Phi$ is surjective. We start by noting that, given $z\in Z(W_\CS)_0$, we can define $\psi_z(a\otimes x):=(\varepsilon_\CB\otimes1\otimes1)\big((a\otimes x\otimes1)\,z\big)$. Centrality of $z$ makes $\psi_z$ a bimodule map. Then, using $\sum a_{(1)}\varepsilon_\CB(a_{(2)}b)=ab$, where $\mu^\dagger_\CB(a)=\sum a_{(1)}\otimes a_{(2)}$ (this identity follows from the Frobenius relation and the counit axiom), and centrality again, we see that $\Phi(\psi_z)(a\otimes x\otimes c)=(a\otimes x\otimes c)\,z$. In other words, $\Phi(\psi_z)=R_z$. By our first step, every element of ${\rm End}(1_{W_\CS})$ is of this form, and so $\Phi$ is indeed surjective.

Fifth, we show that $Z(W_\CS)_0\cong\mathbb{C}[\Gamma_\CS]$. To that end, using \eqref{eq:s3-zpsi}, we see that $\Phi$ maps $V^{(g_1,g_2)}_\CS$ onto the elements of $Z(W_\CS)_0$ of the form $g_1^{-1}\otimes s\otimes g_2$. We will refer to elements of this form as the sector $g=(g_1,g_2)$ of $Z(W_\CS)_0$. By \eqref{eq:s3-Wprod}, the product of an element of the sector $g$ and an element of the sector $h=(h_1,h_2)$ lies in the sector $(g_1h_1,g_2h_2)$, which we write as $g+h$. Since $\CS$ is simple, $V^{(g_1,g_2)}_\CS$, and hence the sector $g$ of $Z(W_\CS)_0$, has dimension $\bra{g_1}\CS\ket{g_2}_{T^2}\in\{0,1\}$, and we can choose $z_g$ spanning the sector $g\in\Gamma_\CS$. We now show that each $z_g$ is invertible. If $n$ is the order of $g$, then $z_g^n$ lies in the sector of the identity. This sector is one-dimensional and contains the unit, so $z_g^n=c\,1$ for some $c\in\bC$. Moreover, $c\neq0$. Indeed, the algebra $W_\CS$ is separable (because its coproduct gives a separability idempotent), so its center is semisimple and contains no non-zero nilpotents, whereas $c=0$ would make $z_g$ nilpotent. Therefore, $z_g$ is invertible (with inverse $c^{-1}z_g^{n-1}$), and $z_gz_h$ is a non-zero element of the sector $g+h$. As a result, we have derived the statement that $\mathcal{P}(g,h)\neq0$ in \eqref{eq:s3-alphafusion}. Since the $z_g$ are central, they commute, and the argument below \eqref{eq:s3-alphafusion} applies. Therefore, after rescaling the $z_g$, the basis $\phi_g:=z_g$ obeys $\phi_g\phi_h=\phi_{g+h}$.

Finally, we classify the images. We begin by noting that the previous steps show that $\Phi$ identifies the idempotents of $(V_\CS,\ast)$ with the idempotents of $Z(W_\CS)_0\cong\mathbb{C}[\Gamma_\CS]$. By \eqref{eq:s3-psisolution}, these latter idempotents are the $z_\Delta:=\sum_{\rho\in\Delta}e_\rho$ with $\Delta\subseteq\widehat\Gamma_\CS$, of which $2^{|\Gamma_\CS|}-1$ are non-zero. It remains to show that, for each non-zero $z=z_\Delta$, the summand, $zW_\CS$, is a surface of the gauged theory, and to count its vacua. Since $z$ is central, the coproduct, $\mu^\dagger_{W_\CS}$, of $W_\CS$ satisfies $\mu^\dagger_{W_\CS}(zW_\CS)\subseteq zW_\CS\otimes zW_\CS$, and the decomposition $W_\CS=zW_\CS\oplus(1-z)W_\CS$ is orthogonal with respect to the Frobenius pairing. Therefore, $zW_\CS$ inherits the Frobenius structure of $W_\CS$ (with unit $z$), and, with the actions of $W_\CS$ restricted to it, $zW_\CS$ is a $\CB$-wall. Its topological point operators are ${\rm End}(1_{zW_\CS})=z\,Z(W_\CS)_0\cong\mathbb{C}^{|\Delta|}$, spanned by the $e_\rho$ with $\rho\in\Delta$. Hence the image labelled by $\Delta$ has $|\Delta|$ vacua, and it is indecomposable if and only if $|\Delta|=1$.

\smallskip
\noindent
{\it(iii)} Let $\gamma_\CB:=\mu^\dagger_\CB(1)=\frac{1}{|G|}\sum_aa\otimes a^{-1}$ be the copairing that pops a pair of mesh lines out of the vacuum. The emissions, ${\triangleright_M^\dagger}=({\triangleright_M}\otimes1)(1\otimes\gamma_\CB)$ and its mirror image ${\triangleleft_M^\dagger}$, are
\begin{align}\label{eq:s3-emission}
{\triangleright_M^\dagger}(x)=\frac{1}{|G|}\sum_a {\triangleright_M}(x\otimes a)\otimes a^{-1}~,\qquad {\triangleleft_M^\dagger}(x)=\frac{1}{|G|}\sum_a a\otimes{\triangleleft_M}(a^{-1}\otimes x)~.
\end{align}
These are the orientation reversals of the endings \cite[(4.5)]{Carqueville:2023aak}. Now, define $\pi:={\triangleright_M}\circ({\triangleleft_M}\otimes1)$ and $\sigma:=({\triangleleft_M^\dagger}\otimes1)\circ{\triangleright_M^\dagger}$, so that $\pi$ fuses the two sheets onto $M$, and $\sigma$ pulls them apart again. By \eqref{eq:s3-wall} and the bimodule axioms, $\pi$ is an algebra map. Next, $\pi\sigma={\rm id}_M$, because, by the bimodule axioms, each term of $\pi\sigma(x)$ equals ${\triangleleft_M}\big(a'a'^{-1}\otimes{\triangleright_M}(x\otimes aa^{-1})\big)=x$, and there are $|G|^2$ terms weighted by $|G|^{-2}$ (a mesh line emitted and immediately reabsorbed forms a bubble).

Next, note that $\psi_M\in V_M$. Indeed, by \eqref{eq:s3-wall} and \eqref{eq:s3-emission}, $\psi_M$ has the form \eqref{eq:s3-psicomp} with $s_{g_1,g_2}=\frac{1}{|G|}\,{\triangleleft_M}(g_1\otimes1)\,{\triangleright_M}(1\otimes g_2^{-1})$, and, by \eqref{eq:s3-wall}, these components satisfy \eqref{eq:s3-scond}. Inserting \eqref{eq:s3-emission} into \eqref{eq:s3-Phi} and relabelling the sum gives $\Phi(\psi_M)=\sigma\pi$. This map is idempotent, and, by the first step of the proof of (ii) (which applies to any $\CB$-wall, with $M$ in place of $\CS$), it equals $R_z$ with $z=\sigma(1)$ central.

Our next goal is to show that $M\cong zW_M$ as $\CB$-walls. To establish this fact, we must check that $\sigma:M\to zW_M$ is an isomorphism of Frobenius algebras compatible with the actions of $\CB$ on both sides. To that end, note that $\sigma$ is bijective, since $\pi\sigma={\rm id}$ and $\sigma\pi=R_z$. Moreover, it is an algebra map, because $\sigma(xy)=\sigma\pi(\sigma(x)\sigma(y))=z\,\sigma(x)\sigma(y)=\sigma(x)\sigma(y)$. Next, $\sigma$ intertwines the actions (i.e., $\sigma\big({\triangleleft_M}(a\otimes x)\big)={\triangleleft_{zW_M}}\big(a\otimes\sigma(x)\big)$, and similarly for $\triangleright$). Indeed, each action is multiplication by its endpoint (see \eqref{eq:s3-wall}), $\sigma$ is an algebra map, and $\sigma$ maps endpoints to endpoints: $\sigma\big({\triangleleft_M}(a\otimes1)\big)=\sigma\pi(a\otimes1\otimes1)=z\,(a\otimes1\otimes1)$, which is the left endpoint of $zW_M$ (and similarly on the right). In addition, $\sigma$ preserves the counit, because $(1\otimes\varepsilon_\CB){\triangleright_M^\dagger}={\rm id}_M=(\varepsilon_\CB\otimes1){\triangleleft_M^\dagger}$. Since the coproduct of a Frobenius algebra is determined by its product and counit, $\sigma$ is an isomorphism of Frobenius algebras, and so $M\cong zW_M$ as $\CB$-walls.

Finally, $\Phi(\psi_M\ast\psi_M)=(\sigma\pi)^2=\sigma\pi=\Phi(\psi_M)$, and $\Phi$ is injective (the second and third steps of the proof of (ii) apply to any $\CB$-wall as well). As a result, $\psi_M\ast\psi_M=\psi_M$.
\end{proof}

\subsection{$\CS_e$ images revisited}\label{subsec:s3-counts}
Let us now return to $\CS_e$ in $D(\bZ_2)$ in light of our discussion leading up to and including Theorem~\ref{thm:s3-main}. To that end, we note that, as objects in $D(\bZ_2)$, $\CS_e=\CB=1\oplus e$. Therefore, the stacked wall is $W_{\CS_e}=\CB^{\otimes3}$. All of its lines are electric, and so, by \eqref{eq:s3-Wprod}, it is commutative. Clearly, every element of degree zero is central. The basis of Theorem~\ref{thm:s3-main}(ii) is then
\begin{align}\label{eq:s3-phiZ2}
\phi_{\alpha\beta}=e^\alpha\otimes e^{\alpha+\beta}\otimes e^\beta~,\qquad \phi_{\alpha\beta}\,\phi_{\alpha'\beta'}=\phi_{\alpha+\alpha',\beta+\beta'}~.
\end{align}
These are the operators of Sec.~\ref{subsec:Z2acrossgauging}. For example, in $\phi_{10}=e\otimes e\otimes1$, we see that an $e$ line emitted from the left sheet ends on $\CS_e$, while, in $\phi_{11}=e\otimes1\otimes e$, we see it passes through $\CS_e$ and is absorbed by the right sheet. This basis is fixed up to the automorphisms $e\to-e$ of $\CB$ and of $\CS_e$, each of which sends $\phi_{\alpha\beta}\to(-1)^{\alpha+\beta}\phi_{\alpha\beta}$. As a result, the sign of $\phi_{11}$ is canonical, and $\Delta_+$ and $\Delta_-$ are distinct images.

Next, recall from the discussion below \eqref{eq:s3-wall} that the $\CB$-wall structures on the $\CS_e$ surface itself are the four choices ${\triangleleft_{\CS_e}}(e\otimes1)=(-1)^p e$ and ${\triangleright_{\CS_e}}(1\otimes e)=(-1)^q e$. We call the resulting $\CB$-walls $M_{pq}$. Their crossings satisfy
\begin{align}\label{eq:s3-Mpq}
\Phi(\psi_{M_{pq}})=R_{e_{pq}}~,\qquad e_{pq}=\frac14\sum_{\alpha,\beta}(-1)^{\alpha p+\beta q}\phi_{\alpha\beta}~,
\end{align}
where the $e_{pq}$ are the primitive idempotents of \eqref{eq:eab}, and $p$ and $q$ are the face spins of \eqref{eq:faceSpin}. Therefore, by Theorem~\ref{thm:s3-main}, $W_{\CS_e}\cong\bigoplus_{p,q}M_{pq}$, and the fifteen images of $\CS_e$ are the sub-sums $\bigoplus_{(p,q)\in\Delta}M_{pq}$. We review the resulting dictionary between the three descriptions of these images in Table~\ref{tab:s3-dictionary}.

\begin{table}[htbp]
\centering\small
\renewcommand{\arraystretch}{1.25}
\begin{tabularx}{\textwidth}{>{\raggedright\arraybackslash}p{3.7cm}>{\raggedright\arraybackslash}X>{\raggedright\arraybackslash}p{3.9cm}}
\toprule
Sec.~\ref{subsec:Z2acrossgauging} & Orbifold completion \cite{Carqueville:2023aak} & $1+1$d sandwich TQFT\\
\midrule
$\CS_e$ inside the mesh & stacked wall, $W_{\CS_e}=\CS_e\,\square\,\CS_e\,\square\,\CS_e$ & $\CZ_{\CS_e}$, with algebra $\mathbb{C}[\bZ_2\times\bZ_2]$\\
$\phi_{\alpha\beta}$ & basis of ${\rm End}(1_{W_{\CS_e}})$ & local operators\\
junction, $\psi$ & crossing in $V_{\CS_e}$ (the additional data of the 1-morphism) & local operator, $\Phi(\psi)$\\
$\psi\,\psi=\psi$ & $\psi\ast\psi=\psi$ (a summand of $W_{\CS_e}$) & 1-form gauging (projection onto vacua)\\
$e_{pq}$, face spins $p,q$ & $\CB$-walls, $M_{pq}$, with ${\triangleleft_{M_{pq}}}(e\otimes1)=(-1)^pe$ and ${\triangleright_{M_{pq}}}(1\otimes e)=(-1)^qe$ & the four vacua\\
junction labelled by $\Delta$ & summand, $\bigoplus_{(p,q)\in\Delta}M_{pq}$ & $|\Delta|$ vacua\\
face flips by $m$ lines & invertible lines, taking $M_{pq}\Rightarrow M_{p+1,q}$ and $M_{pq}\Rightarrow M_{p,q+1}$ & symmetry lines, $\Phi(\tau,\tau')$\\
\bottomrule
\end{tabularx}
\caption{Concepts in Sec.~\ref{subsec:Z2acrossgauging} (left column) in the language of orbifold completion (middle column) and of the $1+1$d TQFT, $\CZ_{\CS_e}$, obtained from the SymTFT sandwich, $\bra{\p_e}\CS_e\ket{\p_e}$ (right column).}
\label{tab:s3-dictionary}
\end{table}

Finally, let us comment on precisely what the fifteen images count. To that end, note that two surfaces of the gauged theory are isomorphic if there is an invertible topological line between them. In $\CT_{\rm orb}$, where the surfaces and lines of the gauged theory are described by surfaces and lines of $\CT$ together with their junctions with the mesh, such a line is an invertible line of $\CT$ that lives between the two $\CB$-walls and is compatible with the mesh (in other words, the endings of the mesh on the two $\CB$-walls can be moved across the line).

For the $\CB$-walls related to $\CS_e$, the automorphism $e\to-e$ of the $\CS_e$ algebra gives $M_{pq}\cong M_{p+1,q+1}$, and the bulk $m$ line pushed onto the right (left) face is an invertible 2-morphism, $M_{pq}\Rightarrow M_{p,q+1}$ ($M_{pq}\Rightarrow M_{p+1,q}$). Indeed, the mesh can be moved across this line, because the braiding phase, $\beta(e,m)=-1$, compensates the flipped face spin \cite[(5.26)--(5.27)]{Carqueville:2023aak} (we have also checked the remaining conditions, (T6) and (T7), of \cite{Carqueville:2023aak} for these lines by evaluating them directly). The $m$ lines are the face flips of Sec.~\ref{subsec:Z2acrossgauging}. Therefore, all four $\CB$-walls, $M_{pq}$, are isomorphic in $\CT_{\rm orb}$ to the identity, $1_\mathbb{A}=M_{00}$, and the image of $\CS_e$ labelled by $\Delta$ is isomorphic to $|\Delta|\cdot1_\mathbb{A}$. In other words, up to isomorphism, $\CT_{\rm orb}$ only counts the number of vacua on the surface.

Instead, the fifteen images of Sec.~\ref{subsec:Z2acrossgauging} classify pairs consisting of the surface, $\CS_e$, and a junction, together with the dual symmetry action on them (and the three ancestors correspond to $\mathbb{Z}_2^{(0)}$-invariant orbits). This is the natural classification for our purposes, since a UV defect flows to a definite surface of $D(\bZ_2)$. Indeed, in the following sections we are interested in understanding which junction is selected by gauging or proliferation in a (non-topological) UV theory.

We conclude with a remark on algebras that are not Lagrangian. If $\CB$ is the algebra of a proper subgroup of the electric lines, then $W_\CS$ is still a $\CB$-wall, and parts (ii) and (iii) of Theorem~\ref{thm:s3-main} still hold and have the same proofs (with $\Gamma_\CS$ restricted to pairs of $\CB$ lines, and with $|G|$ replaced by the order of the subgroup in \eqref{eq:s3-Calg}). We have checked this statement for $\CB=1\oplus e^2$ in $D(\bZ_4)$. However, the sheets no longer open into boundaries, so \eqref{eq:s3-factor} does not apply, and the images are surfaces of the gauged theory.

\section{A lattice perspective on $\CS_e$ and its ancestors}\label{Lattice1}
In this section, we discuss the lattice version of gauging the electric $\mathbb{Z}_2$ 1-form symmetry to produce distinct ancestors of $\CS_e$ in the paramagnet (a lattice model that gives the trivial $\mathbb{Z}_2$ SPT at long distances).\footnote{In Appendix \ref{sec:gauge0form}, we then consider the inverse mapping implemented by gauging the $\mathbb{Z}_2$ 0-form symmetry of the paramagnet.} In particular, we recover the three ancestors of $\CS_e$ described in Sec.~\ref{subsec:Z2acrossgauging} (recall that these surfaces are given by the junctions $\Delta_\pm$ and $\hat\Gamma$ of Table~\ref{tab:Sejunctions}). In Sec. \ref{sec:proliferation}, we discuss the closely related physics of $\CS_e$ in a bulk undergoing a proliferation transition, and we compare the effect of proliferation with the effect of gauging.

\subsection{Toric code with an $\CS_e$ surface}\label{sec:TCSe}
Let us take our spatial manifold to be the torus, and let us label the lattice sites by $r=(x,y)$, with $0\le x,y\le N_{x,y}-1$. Let $(x,y)(\pm\hat x)$ denote the link between sites $(x,y)$ and $(x\pm1,y)$, and let $(x,y)(\pm\hat y)$ denote the link between sites $(x,y)$ and $(x,y\pm1)$. On each link we place a qubit. The bulk \lq\lq toric code" Hamiltonian
\begin{eqnarray}\label{TCH}
H_{TC}&=&-\sum_{r}A_r-\sum_p B_p~,\ \ \ \
\end{eqnarray}
is built from star and plaquette operators
\begin{equation}\label{starplaq}
A_r=\prod_{\ell=\langle rr'\rangle,r'}X_\ell=X_{r\hat x}X_{r\hat y}X_{r(-\hat x)}X_{r(-\hat y)}~,\ \ \ B_p=\prod_{\ell\in p}Z_\ell~,
\end{equation}
where $X_\ell$ and $Z_\ell$ are the Pauli $X$ and $Z$ operators on link $\ell$.\footnote{We take $X_\ell|\pm,\ell\rangle=\pm|\pm,\ell\rangle$, $Z_\ell|0,\ell\rangle=|0,\ell\rangle$, and $Z_\ell|1,\ell\rangle=-|1,\ell\rangle$.} Our interest in this model lies in the well-known fact that it flows at long distances to the $D(\bZ_2)$ TQFT reviewed in Sec.~\ref{sec:Z2theories}.

To arrive at the configuration we wish to study, we insert $\CS_e$ along the columns $x=0,1$, winding in the $y$ direction
\begin{eqnarray}\label{VHV}
\widehat H_\lambda&=&-\sum_{r\ne(0,y),(1,y)}A_r-\sum_p B_p-\sum_yZ_{(0,y)\hat y}-\sum_yZ_{(1,y)\hat y}-\lambda\sum_yZ_{(0,y)\hat x}~.\ \ \ \
\end{eqnarray}
We will refer to the $(0,y)(\hat x)$ links as the \lq\lq rung'' links, and their $\lambda$ coupling will play a key role in the physics we describe below.\footnote{Closely related lattice realizations of $\CS_e$ are given in \cite{Tantivasadakarn:2023cheshire,Zhao:2024fusion,ZhangPace:2025bidw} (such defects are discussed more broadly in \cite{hofmeier2026latticegauginginterfacesnoninvertible}). Below, we will make contact with the defect in \cite{ZhangPace:2025bidw}.}

Clearly the ground states have
\begin{equation}\label{01columns}
Z_{(0,y)\hat y}=Z_{(1,y)\hat y}=1~,
\end{equation}
and the plaquettes on the strip (i.e., between $x=0,1$) satisfy $B_p=Z_{(0,y)\hat x}Z_{(0,y+1)\hat x}=1$. As a result, all rung links have a common value $Z_{(0,y)\hat x}=\pm1$. The constraints in \eqref{01columns} mean that the $e$-type particles condense at $x=0,1$. Said differently, the $A_r$ star operators are absent on columns 0 and 1, and so $e$ lines can end there at no energy cost. In terms of the 1-form gauge field, we write $Z_{\ell}=(-1)^{a_{\ell}}$, and we recognize \eqref{01columns} as the lattice version of Dirichlet boundary conditions (the absence of star operators on these columns turns off gauge transformations affecting $a_{(i,y)}$).\footnote{We can also understand our construction as a lattice analog of higher gauging (see \cite{Roumpedakis:2022aik,ZhangPace:2025bidw} and our continuum expression in \eqref{eq:Sehighergauging}). To understand this point, note that the terms in \eqref{VHV} are commuting products of Pauli operators that can be minimized simultaneously. As a result, the ground state projector is a product of factors, ${1\over2}(1+O)$, one for each term in the Hamiltonian of the form $-\eta\,O$ with $\eta>0$. The defect terms in \eqref{VHV} therefore produce factors of the form
\begin{equation}
\prod_y{1\over2}(1+Z_{(i,y)\hat y})=2^{-N_y}\sum_{S\subseteq{\rm column\ links}}\prod_{\ell\in S} Z_\ell~,\ \ \ i=0,1~,
\end{equation}
in the ground state projector. As a result, we obtain a spatial insertion of the $1+e$ condensation algebra (including open $e$ segments). Moreover, the absence of star terms means the ground state projector drops factors of the form ${1\over2}(1+A_{(i,y)})$, which would forbid an $e$ particle at $(i,y)$. The absence of these terms allows for $e$ worldlines along the time direction at the $x=0,1$ columns, on which the open spatial segments can end, and so we insert the $1+e$ condensation algebra in the temporal direction as well. Putting everything together, these lines give $\sum_{\gamma\in\Sigma}e^{i\pi\oint_\gamma a}$, where $\Sigma$ is the worldvolume of each column (i.e., we have higher-gauged $1+e$). We have therefore produced two $\CS_e$ condensation surfaces coupled together via the terms in $\lambda$.}

When $\lambda\ne0$, the two columns are coupled together and produce a single $\CS_e$ surface. On the other hand, when $\lambda=0$ we should distinguish between two possibilities:
\begin{itemize}
\item[\bf(A)] Toric code with the rung qubits as in \eqref{VHV}. When $\lambda\ne0$, this is the only case we consider.
\item[\bf(B)] Toric code without the rung qubits (hence $\lambda=0$ by definition). In this case, the strip plaquette $B_p$ operators are also absent. Note that no local operator commuting with the electric 1-form symmetry couples the two faces without creating $e$ particles in the bulk.\footnote{For example, the local operator $Z_{(N_x-1,y)\hat x}Z_{(1,y)\hat x}$ creates $e$ particles at $(N_x-1,y)$ and $(2,y)$ (the remaining pair of $e$ particles are absorbed by the defect).} Therefore, no local term can act like the rung term on the ground state subspace.\footnote{More precisely, we can couple the two faces without rung qubits and without creating $e$ particles in the bulk. However, this maneuver requires a non-local operator: a Wilson line going from $x=1$ to $x=0$ the long way around the torus,
\begin{equation}
W_{e,B}=\prod_{x=1}^{N_x-1} Z_{(x,y)\hat x}~.
\end{equation}
Note that the Wilson line path can differ from the above by a topologically trivial path (which acts trivially on the ground state subspace) or a path that winds around the $y$ direction (which also acts trivially because such a Wilson line can be brought topologically to the $\CS_e$ operator and absorbed). The upshot is that the Hamiltonian $\widehat H_{0,s}-\lambda W_{e,B}$, with $\widehat H_{0,s}$ the case {\bf(B)} Hamiltonian \eqref{Hstrip} below, is not just toric code with $\CS_e$ inserted, but rather $\CS_e$ with a normal Wilson line attached, appearing as a term in the Hamiltonian. This term forces $W_{e,B}={\rm sign}(\lambda)$ and removes the ground state degeneracy. We will see below that this non-local Hamiltonian is what the paramagnet defect with $\lambda\ne0$ gauges to if the rung qubits are dropped.\label{fn:WeB}} The reason we can remove the rung qubits is that this column of links is hidden behind two columns of $e$ condensate. Dropping the qubits on any other column of $\hat x$ links, together with the plaquettes containing them, would add an additional defect to our construction at the location of that column.
\end{itemize}

Let us analyze the ground state degeneracy in the different cases:
\begin{enumerate}
\item \underline{$\lambda=0$ and $\CS_e\times \CS_e$:} For $\lambda=0$ and rung gauge qubits (i.e., case {\bf(A)}), both values of $Z_{(0,y)\hat x}$ are allowed. This freedom gives a factor of two for the ground state degeneracy (the total degeneracy is four as we will see). One way to understand this counting is to consider the following four operators that commute with $\widehat H_\lambda$
\begin{equation}\label{l0A}
W_{e,B}:=\prod_{x=1}^{N_x-1}Z_{(x,y)\hat x}~, \  W_{m,B}:=\prod_yX_{(x\ne0,y)\hat x}~, \  W_{e,S}:=Z_{(0,y)\hat x}~, \ W_{m,S}:=\prod_yX_{(0,y)\hat x}~.
\end{equation}
Note that the pairs of anti-commuting operators, $(W_{e,B},W_{m,B})$ and $(W_{e,S},W_{m,S})$, commute with each other. Therefore, the four ground states are labeled by $W_{e,B}=\pm1$ and $W_{e,S}=\pm1$. Applying $W_{m,B}$ flips $W_{e,B}=\pm1\to W_{e,B}=\mp1$, and applying $W_{m,S}$ flips $W_{e,S}=\pm1\to W_{e,S}=\mp1$. Note that $W_{e,S}$ is a topological local operator that describes the fact that this case has two $\CS_e$ operators\footnote{Throughout this section, when we discuss topological operators, we mean operators that are topological when acting on the ground states of the system.}
\begin{equation}
\CS_e\times \CS_e=2\CS_e=\CS_e\oplus \CS_e~,
\end{equation}
where the first factor on the LHS corresponds to the $x=0$ column, and the second factor corresponds to the $x=1$ column. The two summands on the RHS are distinguished by the value of $W_{e,S}$.\footnote{We have arrived at a lattice version of \eqref{eq:fusionZ2} (note that $\CZ_{\mathbb{C}[\bZ_2]}(T^2)=2$ by \eqref{eq:CZ2}). See also the discussion in \cite{Zhao:2024fusion,Tantivasadakarn:2023cheshire}. Here, $W_{e,S}$ is a non-trivial topological local operator of the $1+1$d $\bZ_2$ gauge theory that appears as the fusion coefficient.}
\item \underline{$\lambda=0$ and a single $\CS_e$:} For $\lambda=0$ and no rung qubits (i.e., case {\bf(B)}), there are no $X_{(0,y)\hat x}$ or $Z_{(0,y)\hat x}$ operators. Therefore, the Hamiltonian becomes
\begin{eqnarray}\label{Hstrip}
\widehat H_{0,s}&=&-\sum_{r\ne(0,y),(1,y)}A_r-\sum_{p\not\in{\rm strip}} B_p-\sum_yZ_{(0,y)\hat y}-\sum_yZ_{(1,y)\hat y}~,
\end{eqnarray}
and the ground state degeneracy is two. Indeed, the surviving operators in \eqref{l0A} are
\begin{equation}\label{l0B}
W_{e,B}~, \  W_{m,B}~,
\end{equation}
with the two ground states labeled by $W_{e,B}=\pm1$. These ground states are exchanged by the action of $W_{m,B}$.

Crucially, this case corresponds to the presence of a {\it single} $\CS_e$ interface. As a result, there is no non-trivial topological local operator living on this defect.
\item \underline{$\lambda\ne0$ and a single $\CS_e$:} For $\lambda\ne0$ (which is part of case {\bf(A)}), the final term in \eqref{VHV} leads to the ground state constraint that $W_{e,S}=Z_{(0,y)\hat x}={\rm sign}(\lambda)$. Therefore, the ground state degeneracy is again two. Here $W_{m,S}$ is non-topological (it maps us out of the ground state subspace and takes $\widehat H_\lambda\to\widehat H_{-\lambda}$). The remaining topological operators are those in \eqref{l0B}, and the two ground states labeled by $W_{e,B}=\pm1$ are exchanged by the action of $W_{m,B}$. The $\lambda\ne0$ term leads again to a single $\CS_e$ and no non-trivial topological local operator (on ground states, $W_{e,S}={\rm sign}(\lambda)$).
\end{enumerate}

\subsection{Condensing $1+e$: gauging the $\mathbb{Z}_2$ 1-form symmetry}\label{sec:condense}
Let us now describe the gauging map from the toric code phase to the paramagnet in the presence of $\CS_e$. Our treatment of this gauging follows \cite{ZhangPace:2025bidw} (see also the discussion in \cite{Choi:2024rjm}). To proceed, we gauge the $\mathbb{Z}_2^{(1)}$ 1-form symmetry generated by the electric Wilson lines
\begin{equation}\label{Wegamma}
W_e(\gamma)=\prod_{\ell\in\gamma}Z_\ell~, \ \ \ W_e(\gamma)^2=\mathds{1}~,
\end{equation}
where $\gamma$ is any closed loop of links. Note that $\widehat H_\lambda$ commutes with every $W_e(\gamma)$.\footnote{The $\mathbb{Z}_2^{(1)}$-symmetric operator algebra is
\begin{equation}
{\rm Symm}_{\mathbb{Z}_2^{(1)}}:=\langle A_r, Z_\ell\rangle~,
\end{equation}
where $\ell$ runs over all links, and $r$ runs over all sites.} We can concretely implement this procedure as follows (see the discussion in footnote~\ref{fn:otherjunctions} for a generalization):
\begin{enumerate}

\item Add gauge qubits on the lattice sites. In the 0-form gauging of Appendix~\ref{sec:gauge0form}, the gauge qubits live on links and carry a 1-form gauge field $a$, with $Z_\ell=(-1)^{a_\ell}$. To gauge a 1-form symmetry, we need a 2-form gauge field $b\in Z^2(M;\mathbb{Z}_2)$. The field $b$ is Poincar\'e dual to the $W_e(\gamma)$ that run along links, and so it lives on the dual lattice. The sites of the dual lattice are the centres of our plaquettes, and each dual link, $\ell^*$, crosses exactly one link $\ell$. The spatial component of $b$ lives on the dual plaquettes. Each of these plaquettes is a unit square, $r^*$, centred on a site, $r$, and its boundary, $\partial r^*$, consists of the dual links crossing the links that end on $r$. We therefore label this component of the gauge field by sites and define $b_r:=\int_{r^*}b$ with $X_r=(-1)^{b_r}$. The charged operators are the magnetic lines (these operators run along the dual lattice and act by $X_\ell$ on each link, $\ell$, they cross).

The endpoints, $r=(0,y)$ and $r=(1,y)$, of the rung links, $\ell_y$, play a special role in the presence of our $\CS_e$ defect because of the case {\bf(A)} / case {\bf(B)} dichotomy above. However, the effect of the dichotomy in this step of the $\mathbb{Z}_2^{(1)}$ gauging is rather limited:
\begin{enumerate}
\item[{\bf(A)}] For the toric code with rung qubits, \eqref{VHV}, add gauge qubits on all sites. The dual plaquettes, $(0,y)^*$ and $(1,y)^*$, share the dual link, $\ell_y^*$, that crosses the rung.
\item[{\bf(B)}] For the toric code without rung qubits, \eqref{Hstrip}, add gauge qubits on all sites as well. The dual plaquettes $(0,y)^*$ and $(1,y)^*$ still share the dual link $\ell_y^*$, but there is no qubit on the rung link $\ell_y$.
\end{enumerate}
\item Couple the star operators to the 2-form gauge field and impose the resulting Gauss' law on each link, $\ell=\langle rr'\rangle$. We should separate the discussion into the two cases above (recall that for $\lambda\ne0$, we only have case {\bf(A)}):
\begin{enumerate}
\item[{\bf(A)}] On every link, impose
\begin{equation}\label{Gauss1form}
\widetilde G_\ell:=Z_rZ_\ell Z_{r'}=1\ \Rightarrow \ \widetilde G_{r\hat x}=Z_rZ_{r\hat x}Z_{r+(1,0)}=1~,\ \widetilde G_{r\hat y}=Z_rZ_{r\hat y}Z_{r+(0,1)}=1~.
\end{equation}
\item[{\bf(B)}] Impose \eqref{Gauss1form} on all links except the rungs, which do not host qubits. The gauge qubits at $(0,y)$ and $(1,y)$ then form parts of three Gauss' laws instead of four.
\end{enumerate}
Here, $\widetilde G_\ell=Z_\ell\cdot Z_rZ_{r'}$ is the product of the restriction $W_e(\gamma)|_{\ell}=Z_\ell$ and the operator $Z_rZ_{r'}$. This latter operator implements the gauge transformation $b\to b+d\chi_\ell$ by acting on the dual plaquettes, $r^*$ and $r'^*$, that share the dual link, $\ell^*$.\footnote{Note that $\chi_\ell$ is the dual 1-cochain that is zero everywhere except on $\ell^*$, where it equals one.} In other words, \eqref{Gauss1form} is Gauss' law for the 2-form gauge field, $b$.

We can think of the $\widetilde G_\ell$ operators as generating the group of 1-form gauge transformations, $\mathbb{Z}_2^{|E|}:=\langle \widetilde G_\ell|\ell\in E\rangle$ (i.e., one $\mathbb{Z}_2$ per dual link). Here the number of links is $|E|=2N_xN_y$ in case {\bf(A)} and $|E|=2N_xN_y-N_y$ in case {\bf(B)}. These Gauss' laws commute and are independent, so the $|E|$ constraints on $|E|+N_xN_y$ qubits leave a $2^{N_xN_y}$-dimensional space, precisely the Hilbert space of the paramagnet. Note that imposing the Gauss' laws trivializes our $\mathbb{Z}_2^{(1)}$ symmetry generators
\begin{equation}\label{prodGtilde}
W_e(\gamma)=\prod_{\ell\in\gamma}\widetilde G_\ell\to1~,
\end{equation}
since the site factors cancel in pairs around a closed loop. This statement is consistent with the fact that we gauge the symmetry generated by $W_e(\gamma)$.
\item When gauging the 0-form symmetry in Appendix \ref{sec:gauge0form}, we will have to add plaquette terms by hand to impose flatness of the gauge field. In our present discussion, the plaquettes are products of Gauss' laws
\begin{equation}\label{BpGtilde}
B_p=\prod_{\ell\in p}\widetilde G_\ell~,
\end{equation}
so they become redundant once the Gauss' laws are imposed (i.e., $B_p\to1$).\footnote{We do not need to add terms to impose flatness of $b$ because its field strength has no purely spatial component in $2+1$d.} Again, this step is sensitive to our case {\bf(A)} / case {\bf(B)} dichotomy:
\begin{enumerate}
\item[{\bf(A)}] All plaquettes on the torus become redundant.
\item[{\bf(B)}] All plaquettes except those in the strip become redundant (the strip plaquettes are absent from \eqref{Hstrip}).
\end{enumerate}
\end{enumerate}

Let us proceed to implement the above recipe. To that end, we add gauge qubits to each site and impose the Gauss' laws \eqref{Gauss1form}. The immediate issue is that the star operators are not gauge invariant: $A_r$ anticommutes with each Gauss' law on its links. To construct a gauge invariant Hamiltonian, we modify $\widehat H_\lambda$ as follows (via a \lq\lq minimal'' coupling, $A_r\to X_rA_r$)
\begin{eqnarray}\label{Hgauge1form}
\widehat H^{\rm mc}_\lambda&=&-\sum_{r\ne(0,y),(1,y)}X_rA_r-\sum_p B_p-\sum_yZ_{(0,y)\hat y}-\sum_yZ_{(1,y)\hat y}-\lambda\sum_yZ_{(0,y)\hat x}~.
\end{eqnarray}
Note that only the stars are modified (the $Z$-type terms are all gauge invariant). Physically, the star is the smallest magnetic line, $A_r=W_m(\partial r^*)$, on the dual loop around the dual plaquette, $r^*$. To minimally couple $A_r$ to the gauge field, we dress it with the 2-form holonomy over the dual plaquette it bounds,
\begin{equation}\label{mc2form}
A_r\to X_rA_r=W_m(\partial r^*)\,e^{i\pi\int_{r^*}b}~.
\end{equation}
More generally, a magnetic line wrapping a contractible loop, $\partial R$, of the dual lattice is the product of the stars inside $R$, $W_m(\partial R)=\prod_{r\in R}A_r$, and it is dressed by $e^{i\pi\int_Rb}=\prod_{r\in R}X_r$. Since $\prod_{r\in R}X_r$ is the restriction of the paramagnet $\mathbb{Z}_2$ 0-form symmetry generator, $U=\prod_rX_r$, to $R$ (see Appendix~\ref{sec:gauge0form}), this is the lattice form of dressing a magnetic line with an open surface operator of the dual quantum symmetry. By contrast, in case {\bf(A)}, the $W_{m,B}$ and $W_{m,S}$ magnetic lines wind around the torus and bound no surface to which $b$ can be attached, so they anticommute with the Gauss' laws on the links they cross and cannot be made individually gauge invariant via dressing with $b$.\footnote{Since $X_\ell$ anticommutes with $\widetilde G_\ell$ and with no other Gauss' law, $W_m(\gamma^\vee)$ maps the sector in which all Gauss' laws hold to the sector in which $\widetilde G_\ell=-1$ on the links it crosses.} In case {\bf(B)}, the three-link stars on the right face give $\prod_yA_{(1,y)}=\prod_yX_{(1,y)\hat x}$, so $W_{m,B}$ (at $x=1$) bounds the column of dual plaquettes $(1,y)^*$ (note that the other edge of this column runs along the rungs, which carry no qubits), and it has the gauge-invariant completion $\prod_yX_{(1,y)}A_{(1,y)}$. By the same token, on the left face, $\prod_yA_{(0,y)}=\prod_yX_{(N_x-1,y)\hat x}$ is $W_{m,B}$ at $x=N_x-1$, with gauge-invariant completion $\prod_yX_{(0,y)}A_{(0,y)}$. We describe the paramagnetic images of these operators below.

To convert \eqref{Hgauge1form} into a more physically transparent form, let us conjugate our Hamiltonian by
\begin{eqnarray}\label{Vdef}
V&=&\prod_{\ell}{\rm CNOT}_{r\to\ell}\cdot{\rm CNOT}_{r'\to\ell}=\prod_{\ell}X_\ell^{n_\ell}=\prod_\ell\left[\left(1-n_\ell\right)\mathds{1}_\ell+n_\ell X_\ell\right]~,
\end{eqnarray}
where $n_\ell:={1\over2}(1-Z_rZ_{r'})$ measures spin-flip domain walls between neighboring spins $r$ and $r'$. Note that the product in \eqref{Vdef} is over all links, and $ {\rm CNOT}_{r\to\ell}:=X_\ell^{(1-Z_r)/2}$ flips the link qubit $\ell$ if the $r$th spin is down while doing nothing if the $r$th spin is up. The reason this expression is helpful is that the Gauss' laws become particularly simple. Indeed, conjugating by $V$ leaves the site variables $Z_r$ and the link variables $X_\ell$ unaffected, while\footnote{The proof of this transformation follows from the fact that the definition of $V$ in \eqref{Vdef} depends on vertices through $Z_r$ and $Z_{r'}$ and hence commutes with the $Z_r$ operators. The only source of non-commutativity of $V$ and $Z_rZ_\ell Z_{r'}$ is through $Z_\ell$ and the $X_\ell^{n_\ell}={\rm CNOT}_{r\to\ell}{\rm CNOT}_{r'\to\ell}$ factor in $V$. In particular, we have
\begin{eqnarray}
{\rm CNOT}_{r\to\ell}{\rm CNOT}_{r'\to\ell}Z_\ell ({\rm CNOT}_{r\to\ell}{\rm CNOT}_{r'\to\ell})^\dagger|a,r\rangle\otimes|b,\ell\rangle\otimes|c,r'\rangle&=&(-1)^{a+b+c}|a,r\rangle\otimes|b,\ell\rangle\otimes|c,r'\rangle\cr&=& Z_rZ_\ell Z_{r'}|a,r\rangle\otimes|b,\ell\rangle\otimes|c,r'\rangle~.\ \ \ \ \ \ \ \
\end{eqnarray}
\label{ZellTrans}}
\begin{equation}\label{VZV}
VZ_\ell V^\dagger=Z_rZ_\ell Z_{r'}~, \ \ \ \ell\in\langle rr'\rangle~.
\end{equation}
Therefore, we find
\begin{equation}\label{UnitaryGauge1form}
1=V\widetilde G_\ell V^\dagger=Z_rZ_rZ_\ell Z_{r'}Z_{r'}=Z_\ell~,
\end{equation}
and imposing the Gauss' laws forces every link spin to equal $|0,\ell\rangle^V$ in the basis given by acting with $V$. In other words, we have effectively transformed to unitary gauge and absorbed all fluctuating link degrees of freedom in the 2-form gauge field.\footnote{In \eqref{UnitaryGauge} of Appendix~\ref{sec:gauge0form}, we use the same $V$ to implement unitary gauge for the dual 0-form gauging that takes us from the SPT to $D(\bZ_2)$. See also the construction in \cite{Verresen:2022mcr}.}

Another consequence of \eqref{UnitaryGauge1form} is that the link dependence must drop from the minimally coupled stars. Indeed, a simple computation shows that\footnote{To understand this claim, first note that the action of $X_rX_\ell$ conjugated by ${\rm CNOT}_{r\to\ell}$ on the state $|a,r\rangle\otimes|b,\ell\rangle$ is
\begin{equation}
{\rm CNOT}_{r\to\ell}X_rX_\ell{\rm CNOT}_{r\to\ell}^\dagger|a,r\rangle\otimes|b,\ell\rangle=|a+1,r\rangle\otimes|2a+2+b,\ell\rangle=|a+1,r\rangle\otimes|b,\ell\rangle=X_r|a,r\rangle\otimes|b,\ell\rangle~.
\end{equation}
Since $V$ contains CNOTs on each link ending on $r$, we see that $V(X_rA_r)V^\dagger=X_r$.}
\begin{equation}\label{VXAV}
V\left(X_rA_r\right)V^\dagger=X_r~.
\end{equation}
It is also easy to check that $VB_pV^\dagger=B_p$ as a consequence of \eqref{VZV}, and so $B_p\to1$ after imposing the Gauss' laws. On the other hand, the $Z_\ell$ operators become Ising couplings, $VZ_\ell V^\dagger=Z_rZ_\ell Z_{r'}\to Z_rZ_{r'}$. Conjugating \eqref{Hgauge1form} term by term, imposing Gauss' law, and dropping an overall shift by the identity operator gives
\begin{equation}\label{Hl}
H_\lambda=-\sum_{r\ne(0,y),(1,y)}X_r-\sum_yZ_{(0,y)}Z_{(0,y+1)}-\sum_yZ_{(1,y)}Z_{(1,y+1)}-\lambda\sum_yZ_{(0,y)}Z_{(1,y)}~.
\end{equation}
This is the paramagnet with a defect localized at $x=0,1$ and winding in the $y$ direction.\footnote{Before imposing the Gauss' laws, we have the minimally coupled paramagnet
\begin{eqnarray}\label{Hgauge}
\widetilde H_\lambda:=V\widehat H^{\rm mc}_\lambda V^\dagger&=&-\sum_{r\ne(0,y),(1,y)}X_r-\sum_yZ_{(0,y)}Z_{(0,y)\hat y}Z_{(0,y+1)}-\sum_yZ_{(1,y)}Z_{(1,y)\hat y}Z_{(1,y+1)}\cr&-&\lambda\sum_yZ_{(0,y)}Z_{(0,y)\hat x}Z_{(1,y)}-\sum_p B_p~.
\end{eqnarray}}

Let us consider the ground-state degeneracy. To that end, for $\lambda\ne0$, the ground state degeneracy is two, while for $\lambda=0$, the ground state degeneracy is four. More precisely, defining
\begin{eqnarray}\label{PMgdst}
\mathfrak{S}_- &:=& \left\{\begin{array}{l}
\displaystyle\bigotimes_{r\ne(0,y),(1,y)}|+,r\rangle\bigotimes_y |0,(0,y)\rangle\otimes|1,(1,y)\rangle~, \\[4pt]
\displaystyle\bigotimes_{r\ne(0,y),(1,y)}|+,r\rangle\bigotimes_y |1,(0,y)\rangle\otimes|0,(1,y)\rangle
\end{array}\right\}~, \cr
\mathfrak{S}_+ &:=& \left\{\begin{array}{l}
\displaystyle\bigotimes_{r\ne(0,y),(1,y)}|+,r\rangle\bigotimes_y |0,(0,y)\rangle\otimes|0,(1,y)\rangle~, \\[4pt]
\displaystyle\bigotimes_{r\ne(0,y),(1,y)}|+,r\rangle\bigotimes_y |1,(0,y)\rangle\otimes|1,(1,y)\rangle
\end{array}\right\}~,
\end{eqnarray}
we have the following ground state spectrum
\begin{equation}
\lambda<0\Leftrightarrow\mathfrak{S}_-~, \ \ \ \lambda>0\Leftrightarrow\mathfrak{S}_+~, \ \ \ \lambda=0\Leftrightarrow\mathfrak{S}_-\cup\mathfrak{S}_+~.
\end{equation}
For $\lambda\ne0$, we have arrived at lattice counterparts of \eqref{eq:Seimage} and \eqref{eq:SeimageDminus}. At $\lambda=0$ the two columns decouple and we end up with the four states discussed around \eqref{eq:faceSpin}. We map onto the corresponding junctions in \eqref{latticeidem}.

We can understand this discussion in terms of the mutually commuting topological local operators
\begin{equation}\label{topoOps}
\CO_{\rm loc}\in\left\{\mathds{1}~,\  Z_0:=Z_{(0,y)}~,\  Z_1:=Z_{(1,y)}~,\ Z_1Z_0:=Z_{(0,y)}Z_{(1,y)}\right\}~,
\end{equation}
where the eigenvalues of $Z_0=(-1)^p$ and $Z_1=(-1)^q$ are the face spins of \eqref{eq:faceSpin}. On the ground states, the couplings along the defect enforce $Z_{(0,y)}Z_{(0,y+1)}=1$. In other words, $Z_{(0,y)}$ and $Z_{(0,y+1)}$ act identically, so $Z_0:=Z_{(0,y)}$ is independent of $y$. Combined with the fact that $Z_0$ and $H_\lambda$ commute, we see that $Z_0$ is topological. Similar comments apply to $Z_1$ and $Z_0Z_1$. Note that these operators are the lattice analogs of the $\phi_{\alpha\beta}$ we introduced in Sec.~\ref{subsec:Z2acrossgauging}.\footnote{The precise dictionary is $(\mathds{1},Z_0,Z_1,Z_0Z_1)\leftrightarrow(\phi_{00},\phi_{10},\phi_{01},\phi_{11})$.}

Given the operators in \eqref{topoOps}, we see that the ground states in \eqref{PMgdst} are in one-to-one correspondence with their eigenvalues. Note that when $\lambda\ne0$, $Z_1Z_0={\rm sign}(\lambda)$ is fixed on ground states (it is proportional to the identity operator), and the degeneracy is two. On the other hand, when $\lambda=0$, $Z_1Z_0$ is unconstrained, and the degeneracy is four.

In case {\bf(B)}, the same steps go through without the rung Gauss' laws and without the strip plaquettes, and \eqref{Hstrip} becomes $H_{\lambda=0}$ (i.e., the paramagnet with two decoupled ferromagnetic columns). Note that, as alluded to in Sec.~\ref{subsec:Z2acrossgauging}, the two toric-code Hamiltonians at $\lambda=0$, \eqref{VHV} (i.e., $2\CS_e$) and \eqref{Hstrip} (i.e., a single $\CS_e$), have the same ancestor on the lattice. Which of the two we land on when running the procedure backwards and gauging the dual $\mathbb{Z}_2$ 0-form symmetry (see Appendix~\ref{sec:gauge0form} for a discussion of this gauging) is determined by whether the rungs carry gauge qubits (the paramagnet does not see this data).

Let us now follow the operators defined in \eqref{l0A} through the gauging in the different cases:
\begin{enumerate}
\item \underline{$\lambda=0$ and $\CS_e\times \CS_e$:} For $\lambda=0$ and rung qubits (i.e., case {\bf(A)}), the electric operators that cross from one face to the other both become the topological local operator $Z_0Z_1$ of the paramagnet,
\begin{equation}\label{eMap}
W_{e,S}\to Z_0Z_1~,\ \ \ W_{e,B}\to Z_0Z_1~.
\end{equation}
Note that this map holds in the untwisted sector. Indeed, $W_{e,B}W_{e,S}=W_e(\gamma_x)$ is a symmetry generator, and so $W_{e,B}W_{e,S}\to1$ by \eqref{prodGtilde}. In the sector twisted along a cycle of the dual lattice that crosses $\gamma_x$ an odd number of times (i.e., with $\widetilde G_\ell=-1$ on the links it crosses), the images of $W_{e,S}$ and $W_{e,B}$ differ by a sign. On the other hand, the $W_{m,B}$ and $W_{m,S}$ operators become SPT $\mathbb{Z}_2$ 0-form twist operators. Indeed, $X_\ell$ anticommutes only with $\widetilde G_\ell$, so these operators map the untwisted sector to the sector with $\widetilde G_\ell=-1$ on the links they cross. By \eqref{UnitaryGauge1form}, this sector has $Z_\ell=-1$ on those links. Once fixed by the Gauss' laws, the link variables in \eqref{Hgauge} become a background gauge field for $U=\prod_rX_r$, so this sector is the paramagnet with boundary conditions twisted by $U$ along the cycle crossed. At $\lambda=0$, there are no Ising terms sitting on the crossed links (and each $B_p$ contains zero or two of them). As a result, the twist does not change the Hamiltonian. For $\lambda\ne0$, it flips the sign of the rung coupling crossed by $W_{m,S}$ (see item~3).

At the level of the four toric-code ground states in the presence of $2\CS_e$, the two with $W_{e,B}=W_{e,S}$ lie in the untwisted sector, and they become the two $U$-even ground states of $H_{\lambda=0}$ (one in the span of $\mathfrak{S}_+$ and one in the span of $\mathfrak{S}_-$). The other two lie in the twisted sector. The two $U$-odd ground states of $H_{\lambda=0}$ lie in the sector with an odd number of $e$ particles (i.e., a non-trivial background for $\mathbb{Z}_2^{(1)}$). These states are absent from the toric-code Hilbert space (since $\prod_rA_r=1$).
\item \underline{$\lambda=0$ and a single $\CS_e$:} For $\lambda=0$ and no rung qubits (i.e., case {\bf(B)}), there is no $W_{e,S}$. As a result, $W_{e,B}$ cannot be closed and completed into a symmetry generator. Note that the topological local operator $Z_0Z_1$ of the paramagnet comes from a {\it non-local} operator in the toric code
\begin{equation}
W_{e,B}\to Z_0Z_1~.
\end{equation}
No closed Wilson loop crosses the strip (i.e., passes from $x=0$ to $x=1$), so both toric-code ground states, $W_{e,B}=\pm1$, are in the untwisted sector, and they become the two $U$-even ground states of $H_{\lambda=0}$, with $Z_0Z_1=\pm1$. Together with the two $U$-odd ground states, the two ground states of a single $\CS_e$ become four. Unlike in case {\bf(A)}, $W_{m,B}$ does not map these ground states out of the untwisted sector. Indeed, by \eqref{VXAV}, the gauge-invariant completions of $W_{m,B}$ (see the discussion below \eqref{mc2form}) become $\prod_yX_{(1,y)}$ and $\prod_yX_{(0,y)}$. These completions flip $Z_1$ and $Z_0$ respectively, thereby exchanging the two $U$-even ground states, and are the lattice analogs of the face flips of Sec.~\ref{subsec:Z2acrossgauging}.
\item \underline{$\lambda\ne0$ and a single $\CS_e$:} For $\lambda\ne0$ (which is part of case {\bf(A)}), $W_{e,S}={\rm sign}(\lambda)$ on ground states, and \eqref{eMap} becomes the statement that the rung term, $-\lambda Z_{(0,y)\hat x}$, maps to the rung coupling, $-\lambda Z_{(0,y)}Z_{(1,y)}$, of \eqref{Hl}. In the untwisted sector, $W_{e,B}=W_{e,S}={\rm sign}(\lambda)$, so only one of the two toric-code ground states lies in this sector. This ground state becomes the $U$-even ground state in the span of $\mathfrak{S}_{{\rm sign}(\lambda)}$, while the other toric-code ground state lies in the twisted sector. The $U$-odd ground state in the span of $\mathfrak{S}_{{\rm sign}(\lambda)}$ lies in the sector with an odd number of $e$ particles (these particles sit on the columns $x=0,1$, where the stars are absent and their presence costs no energy). As in item 1, this ground state has no counterpart in the toric-code Hilbert space. The ground state degeneracy is two in both the toric code with the defect and the paramagnet with the corresponding ancestor, but the second state has been traded (effectively a holonomy for a charge). As in the first item, $W_{m,B}$ becomes a $\mathbb{Z}_2$ 0-form twist operator, while $W_{m,S}$ takes $H_\lambda\to H_{-\lambda}$.\footnote{We can also obtain $H_{-\lambda}$ from $H_\lambda$ via conjugation with $\prod_yX_{(0,y)}$ or $\prod_yX_{(1,y)}$.}
\end{enumerate}
We summarize our results in Table \ref{outcomes} and highlight the connections with Table~\ref{tab:Sejunctions}.

\begin{table}[h]
\centering
\begin{tabular}{c|c|c|c|c}
Toric code & Rung qubits & GSD (toric code) & $\lambda$ & GSD (paramagnet) \\
\hline
no defect & -- & 4 & no defect & 1 \\
$\CS_e$ & yes & 2 & $\lambda\neq0$ & 2 \\
$\CS_e\times \CS_e\cong2\CS_e$ & yes & 4 & $\lambda=0$ & 4 \\
$\CS_e$ & no & 2 & $\lambda=0$ & 4 \\
\end{tabular}
\caption{Ground-state degeneracies on the torus. Reading from left to right, the table describes gauging the 1-form symmetry generated by $e$, while, reading in the opposite direction, the table describes gauging the 0-form symmetry generated by $U=\prod_rX_r$ (see App.~\ref{sec:gauge0form}). Recall that rung qubits are those on the links $\langle(0,y),(1,y)\rangle$. Note that the paramagnet column gives figures that agree with the number of states on $T^2$ in Table~\ref{tab:Sejunctions}: two for $\Delta_\pm$ ($\lambda\ne0$), and four for $\lambda=0$. For vanishing $\lambda$, we find $\hat\Gamma$ in case {\bf(B)} and the images $\Delta_+$ and $\Delta_-$ of the two summands of $2\CS_e$ in case {\bf(A)}. See the discussion around \eqref{latticeidem} for the mapping onto junctions. Although we do not include the analysis here, we can also obtain the remaining junctions in Table~\ref{tab:Sejunctions} by modifying the gauging prescription at the faces (see footnote~\ref{fn:otherjunctions}).}
\label{outcomes}
\end{table}

Let us make a few clarifying comments. First, the site qubits we added in the gauging procedure carry the 2-form gauge field $b$. After the gauging, they are the spins of the paramagnet. Note that by \eqref{VXAV}, the transverse field acting on these spins, $X_r$, is the image of the dressed star, $X_rA_r$, of \eqref{mc2form} (not of the bare $X_r=e^{i\pi\int_{r^*}b}$, which is not gauge invariant).

Second, $b$ detects $e$ anyons. On the space of solutions to the Gauss' law \eqref{Gauss1form}, an open electric string is just the product of $Z_r$ at its ends, $\prod_{\ell\in{\rm path}}Z_\ell=Z_rZ_{r'}$. Therefore, $Z_r$ creates or absorbs an $e$ at $r$, and the states with $X_r=-1$ (a violated dressed star) describe an $e$ anyon at site $r$. As a result, $U=\prod_rX_r$ is the parity of the number of $e$'s present. Summing over $b$ is therefore equivalent to summing over the segments of $e$ worldlines along time, while the Gauss' law projector, $\frac12(1+\widetilde G_\ell)$, is the sum over no line and an $e$ line along the link $\ell$. Together, they insert the $\mathcal B$-mesh, with $\mathcal B=1\oplus e$, throughout spacetime (i.e., they condense $e$).

This discussion also has the benefit of identifying the junction vector, $\psi$, describing the junction of the $\mathcal{B}$ mesh with  $\CS_e$ and therefore of identifying the corresponding ancestor. Indeed, in case {\bf(A)}, the mesh threads the strip through the Gauss' laws on the rungs. This threading turns the rung term into the coupling $-\lambda Z_{(0,y)}Z_{(1,y)}$. For $\lambda\ne0$, this coupling locks the two faces. In case {\bf(B)}, the rungs carry no qubits and hence no Gauss' laws, so the mesh ends on each face separately. Applying concepts from our continuum discussion around \eqref{eq:s3-matrixelement} and \eqref{eq:s3-psisolution}, the idempotent, $\Phi(\psi)$, is the projector onto the ground space of the paramagnet defect written in terms of the topological local operators \eqref{topoOps} (where $\phi_{11}\leftrightarrow Z_0Z_1$):
\begin{equation}\label{latticeidem}
\lambda>0:\ \ \tfrac12(\mathds 1+Z_0Z_1)=e_{00}+e_{11}~, \ \
\lambda<0:\ \ \tfrac12(\mathds 1-Z_0Z_1)=e_{01}+e_{10}~, \ \
\text{case {\bf(B)}}:\ \ \mathds 1=\sum_{p,q}e_{pq}~.
\end{equation}
These are precisely the $\bZ_2^{(0)}$-symmetric junctions, $\Delta_+$, $\Delta_-$, and $\hat\Gamma$, of Table~\ref{tab:Sejunctions}.\footnote{The remaining twelve junctions of Table~\ref{tab:Sejunctions} also arise by modifying the gauging prescription at the faces in case {\bf(B)}. As described at the end of Sec.~\ref{subsec:Z2acrossgauging}, dropping the gauge qubits on one or both faces and replacing $Z_r$ by a fixed sign in the Gauss' laws \eqref{Gauss1form} fixes $Z_0$, $Z_1$, or both, and gives $\rho'_p$, $\rho_q$, and $\rho_{pq}$ respectively. If we instead impose the constraint $\big(1+(-1)^pZ_{(0,y)}\big)\big(1+(-1)^qZ_{(1,y)}\big)=0$ for all $y$, we remove the state with $Z_0=(-1)^p$ and $Z_1=(-1)^q$, and obtain $T_{pq}$. As we will see, single primitive idempotents also arise in the proliferated phase (see Table~\ref{tab:hprime}).\label{fn:otherjunctions}} Note that in case {\bf(A)} at $\lambda=0$, the two summands of $2\CS_e$ map to $\Delta_\pm$ by \eqref{eMap} (the subscript is fixed by the eigenvalue, $W_{e,S}=\pm1$).

Before concluding this subsection, we note that there is a simpler Hamiltonian for a defect that flows to the $\CS_e$ surface
\cite{Tantivasadakarn:2023cheshire,Zhao:2024fusion,ZhangPace:2025bidw}
\begin{equation}\label{Hcolgauged}
\widehat H^{\rm col}=-\sum_{r\neq(0,y)}A_r-\sum_pB_p-\sum_yZ_{(0,y)\hat y}~.
\end{equation}
Indeed, since the star operators are absent at $x=0$, the $e$ lines are again allowed to end there at no energy cost. By arguments similar to those around \eqref{l0B}, we see that the ground state degeneracy in this case is two (the ground states are labeled by $W'_{e,B}:=\prod_{x=0}^{N_x-1}Z_{(x,y)\hat x}=\pm1$, and they are exchanged by $W'_{m,B}:=\prod_y X_{(x,y)\hat x}$). This Hamiltonian is simpler, and its paramagnet ancestor is
\begin{equation}\label{Hcol}
H^{\rm col}=-\sum_{r\neq(0,y)}X_r-\sum_yZ_{(0,y)}Z_{(0,y+1)}~,
\end{equation}
which has ground-state degeneracy two. In the language of our discussion above, this Hamiltonian only realizes $\Delta_+$, since the two faces share a single column of sites (and therefore $\phi_{10}=\phi_{01}=Z_{(0,y)}$, which gives $\phi_{11}=\mathds 1$ and equal face spins).

Therefore, although our Hamiltonian is more complicated, it has the added virtue of transparently capturing all of the $\CS_e$ defect's SPT ancestors with the gauging prescription used in this paper: \eqref{Hcolgauged} is unable to capture the $\Delta_-$ and $\hat\Gamma$ ancestors (recall from our discussion above that the latter has ground-state degeneracy equal to four). Given this fact, one may worry that \eqref{Hcolgauged} and our Hamiltonians are inequivalent. However, in Appendix \ref{sec:GappedEquiv} we show that $\widehat H^{\rm col}$
is equivalent (i.e., in the same gapped defect phase) to \eqref{VHV} when $\lambda\ne0$ and to \eqref{Hstrip} when $\lambda=0$ and there are no rung qubits (i.e., we are in case {\bf(B)}).\footnote{As we explain in detail in the appendix, the equivalence for $\lambda=0$ and case {\bf(B)} involves stacking a set of ancilla qubits so that the Hilbert spaces match. Note that our $\lambda=0$ Hamiltonian in case {\bf(A)} is manifestly inequivalent to \eqref{Hcolgauged}. Indeed, the ground-state degeneracy is different since our setup realizes the product $\CS_e\times \CS_e=2\CS_e$ in this case.} There is no contradiction here, since equivalent toric-code defects can have inequivalent ancestors.\footnote{This is a restatement of our claim of multiple ancestors discussed above (see also Sec.~\ref{subsec:s3-counts}). Indeed, the particular ancestor depends not just on the gapped defect phase but also on how the $\mathcal{B}$ mesh interacts with the defect.}

\section{The proliferation transition on the lattice in the presence of $\CS_e$}\label{sec:proliferation}
So far we have related the $\CS_e$ surface of the toric code to its paramagnet ancestors by gauging the electric 1-form symmetry. In this section we instead drive the proliferation transition of \cite{Cheng:2026qax,Cheng:2026dxn} on the lattice by deforming the toric code, and we follow $\CS_e$ along it. As we will see, introducing a defect allows us to further clarify subtleties in the relation between proliferation and gauging. We discuss the continuum version of the proliferation transition in the presence of $\CS_e$ in Sec.~\ref{sec:transitionfieldtheory}.

Before introducing a defect, we start from the deformed bulk Hamiltonian\footnote{For example, see the recent discussion in \cite{Eck:2026chq}. Note that our conventions differ by the interchange $X\leftrightarrow Z$.}
\begin{equation}\label{HTCh}
H_{\rm TC}(h)=-\sum_rA_r-\sum_pB_p-h\sum_\ell Z_\ell~, \ \ \ h\ge0~.
\end{equation}
Since $Z_\ell$ creates a pair of $e$ particles or moves an $e$ particle by a link, the deformation encourages the production and hopping of $e$ particles. Moreover, $H_{\rm TC}(h)$ has an electric 1-form symmetry, $\mathbb{Z}_2^{(1)}$, generated by $W_e$ for all $h\ge0$. As such, we are free to gauge $\mathbb{Z}_2^{(1)}$ via the procedure in Sec. \ref{sec:condense}. Indeed, the gauging dictionary \eqref{dict} yields
\begin{equation}\label{TFIM}
H_{\rm Ising}(h)=-\sum_rX_r-h\sum_{\langle rr'\rangle}Z_rZ_{r'}~,
\end{equation}
which is the Hamiltonian for the transverse field Ising model (TFIM). We can then return to the deformed toric code by gauging the dual $\mathbb{Z}_2^{(0)}$ 0-form symmetry generated by $U=\prod_rX_r$ via the procedure of Appendix~\ref{sec:gauge0form} to produce \eqref{HTCh}. At different points in the argument below, it will be useful to adopt the perspective of one or the other of these Hamiltonians.\footnote{Note that taking $h\to\infty$ in \eqref{HTCh} is not equivalent to the gauging procedure of Sec.~\ref{sec:condense}, even though both operations result in $Z_\ell=1$ for all $\ell$. In the case of gauging, we add qubits to each site and impose $\widetilde G_\ell=Z_rZ_\ell Z_{r'}=1$ exactly. The Gauss' law allows us to trade link degrees of freedom for site degrees of freedom, and $Z_\ell=1$ holds in the unitary gauge while leaving the site spins entirely unconstrained. These spins are instead governed by \eqref{TFIM}. As an example, in Sec.~\ref{sec:condense}, we had $h=0$, and the $X_r$ operators disorder the site spins, resulting in the paramagnetic phase of the TFIM. On the other hand, taking $h\to\infty$ in \eqref{HTCh} results in the gauged ferromagnetic phase (we gauge the $\mathbb{Z}_2^{(0)}$ symmetry in the $h\to\infty$ limit of \eqref{TFIM} in which the spins align, $Z_rZ_{r'}=1$). As we will discuss in more detail below, the two phases differ in their symmetries.}

Let us describe some important aspects of the phase diagram of the above systems. To that end, we note that the TFIM has a paramagnetic phase for $h<h_c$ and a ferromagnetic phase for $h>h_c$ separated by a second-order phase transition in the Ising CFT universality class. Gauging these phases and the transition results in the toric code for $h<h_c$, the gauged ferromagnet for $h>h_c$, and a second-order phase transition in the Ising$^*$ CFT universality class (i.e., the $U$-even Ising CFT local operators, twisted sector $m$-lines, and a $\mathbb{Z}_2^{(1)}$ dual 1-form symmetry with $e$ endpoint operators) \cite{Schuler:2016kuw,Ji:2019jhk}. The \lq\lq duality'' between the gauged and ungauged models was first discussed in \cite{Wegner:1971} (see the discussion of the phase diagram in \cite{Fradkin:1978th}). Crucially for us in what follows, the Ising$^*$ transition at $h=h_c$ is the proliferation transition of \cite{Cheng:2026qax} with $e$ the proliferating anyon.

To gain a better understanding of our system, we should study how the states are related in going between \eqref{HTCh} and \eqref{TFIM}. After introducing our defect, it will be important to generalize this relationship.  To that end, we note that our deformation commutes with the $B_p$ plaquette operators. Therefore, the flux-free sector, $B_p=1$ for all $p$, is invariant under the deformation in \eqref{HTCh}. This sector is important, because it contains the ground states of \eqref{HTCh}. Indeed, inserting a flux costs energy $+2$ and also frustrates the couplings along an $X$-string that creates it. This frustration can only raise the energy of the remaining terms (see the discussion in footnote~\ref{fn:sectors}).

Let us now analyze the flux-free sector, since it governs the low-energy physics.  Recall that \eqref{HTCh} is obtained by coupling \eqref{TFIM} to a dynamical $\bZ_2$ gauge field on the full Hilbert space, with flatness imposed energetically via plaquette terms. By contrast, gauging $\bZ_2^{(0)}$ as in Sec.~\ref{sec:Z2theories} sums only over flat gauge fields, and, as we now review, corresponds to the flux-free sector (see also \cite{Schuler:2016kuw}, where the same map appears with the roles of $e$ and $m$ exchanged).

To understand this claim, we note that, on the flux-free sector, where the gauge field is flat, we can undo the unitary gauge and recover the Ising spins explicitly. Indeed, writing $Z_\ell=(-1)^{a_\ell}$ to make the dependence on the 0-form symmetry gauge field manifest, we note that the $B_p=1$ sector is characterized by flat gauge fields, $da=0$. Such fields can be written as $a=ds+\eta$, with $s_r=0,1$ on the sites and $[\eta]\in H^1(T^2,\mathbb{Z}_2)$. There is a redundancy in this description because shifting the pair $(s,\eta)\to(s+\chi,\eta+d\chi)$ does not change $a$ (once a representative $\eta$ is fixed, the remaining freedom is a shift of $s$ by a constant $\chi$). Therefore, on the flux-free subspace, we have the relations
\begin{equation}\label{fluxfree}
Z_\ell=(-1)^{\eta_\ell}Z_rZ_{r'}~,\ \ \ Z_r:=(-1)^{s_r}~,\ \ \ \ell=\langle rr'\rangle~.
\end{equation}
We emphasize that \eqref{fluxfree} holds only on the flux-free subspace and adds no degrees of freedom: the site spins, $Z_r$, are built from the link variables, up to the global flip $s\to s+1$. In the language of Appendix~\ref{sec:gauge0form}, $s$ plays the role of the Ising matter, and \eqref{fluxfree} undoes the unitary gauge in \eqref{UnitaryGauge}. For $[\eta]=0$, \eqref{fluxfree} has the same form as the 1-form Gauss' law \eqref{Gauss1form}, because the two gaugings are inverses of each other. Here, however, \eqref{fluxfree} defines $Z_r$ rather than constraining it, and it does not trivialize $\mathbb{Z}_2^{(1)}$. Indeed, $W_e(\gamma)=(-1)^{\oint_\gamma\eta}$ takes both values on the flux-free subspace, and the classes $[\eta]\ne0$ are physical toric-code states.\footnote{They are the twisted sectors of the gauged $\mathbb{Z}_2^{(0)}$, labelled by the eigenvalues of its dual symmetry, $\mathbb{Z}_2^{(1)}$ (i.e., $W_e$ wraps the cycles dual to $[\eta]$).}

Next, let us consider the action of the $A_r$ star operators on the flux-free sector. Since the star operator flips the spins of the four links that end on $r$, we can understand its action as the shift $s_r\to s_r+1$. As a result, $A_r$ acts as $X_r$ on the site spins. In other words, the 0-form Gauss' law in \eqref{Gauss}, $G_r=X_rA_r=1$, holds identically. The global shift, $\prod_rA_r=\prod_rX_r=1$, which is the image of $U$ under gauging the TFIM, acts trivially. We conclude that the flux-free sector spectrum of \eqref{HTCh} is in bijective correspondence with the $U$-even union of the four $[\eta]$ classes of \eqref{TFIM} with couplings twisted by $\eta$ and shifted by a constant corresponding to the flux-free condition, $-\sum_rX_r-h\sum (-1)^{\eta_\ell}Z_rZ_{r'}-N_p$.

Including twisted sectors and projecting out $U$-odd states is precisely the Hilbert space description of gauging the TFIM. In this sense, the flux-free sector of \eqref{HTCh} (which contains its low-energy physics) is the gauged TFIM: the toric code is the \lq\lq flat” gauging of the paramagnetic ($U$ unbroken) phase of the TFIM, and the proliferated phase is the corresponding gauging of the ferromagnetic ($U$ spontaneously broken) phase of the TFIM. The transition between the two is then the gauged Ising CFT, Ising$^*$. In the untwisted sector, $Z_\ell=Z_rZ_{r'}$, so at large $h$, where the deformation favors $Z_\ell\simeq1$, we have $Z_rZ_{r'}\simeq1$ (i.e., the spins align). In this phase, $s$ is constant, and $a=ds$ vanishes (this is the lattice version of the trivialization of the gauge field in the Higgs phase that we discuss in Sec.~\ref{subsec:Qphases}). In twisted sectors, $Z_\ell=(-1)^{\eta_\ell}Z_rZ_{r'}$, so $Z_\ell\simeq1$ forces $Z_rZ_{r'}\simeq-1$ across the twist line. The result is a domain wall along the twist line that costs energy proportional to its length (this is the lattice version of the continuum statement that a non-trivial holonomy requires a kink in $\theta$ whose action grows with its area, see Sec.~\ref{subsec:Qphases}).

Now let us add the $\CS_e$ defect to the story. Our Hamiltonian becomes
\begin{equation}\label{HTChdef}
\widehat H_\lambda(h):=\widehat H_\lambda-h\sum_\ell{}'\,Z_\ell~,\ \ \  \widehat H_{0,s}(h):=\widehat H_{0,s}-h\sum_\ell{}'\,Z_\ell~,
\end{equation}
where $\widehat H_\lambda$ is our defect Hamiltonian in \eqref{VHV}, and $\widehat H_{0,s}$ is the defect Hamiltonian in \eqref{Hstrip} (i.e., the case in which we don't include rung qubits). In writing \eqref{HTChdef}, we turn on the deformation everywhere on the torus except at the location of the defect: the primed sum runs over all links except $(0,y)\hat y$, $(1,y)\hat y$ and the rungs $(0,y)\hat x$.\footnote{This choice is a matter of convenience. The defect links commute with every term in \eqref{HTChdef}, so including them in the sum only shifts the coefficients of conserved operators. The column couplings would change from $1$ to $1+h$, but a positive coefficient only sets the energy cost of reversing a column link. Similarly, the rung couplings would change from $\lambda$ to $\lambda'=\lambda+h$. Since $\lambda$ is a free parameter, this maneuver amounts to a renaming (it corresponds to a change of scheme in the continuum RG flow). For example, the special point $\lambda=0$, which results in $2\CS_e$ in case {\bf(A)}, would instead occur at the shifted coupling $\lambda'=0$ (the original $\lambda=0$ point describes a single $\CS_e$ after summing over the defect links). The links attaching the defect to the bulk are different: they do not commute with the stars, so their coupling enters the dynamics. In \eqref{HTChdef}, this coupling is tied to $h$, but we consider more general attaching link couplings later on in Sec.~\ref{sec:prolifVgauging}.\label{defectLinks}}

Since our $\CS_e$ defect is built from Pauli $Z$ operators, the $\mathbb{Z}_2^{(1)}$ symmetry generated by $W_e(\gamma)$ is still preserved. Moreover, $B_p$ commutes with the deformed Hamiltonians in \eqref{HTChdef}, and so it will be useful to analyze the $B_p=1$ flux-free sector in the presence of the defect. Furthermore, note that the defect column and rung operators---$Z_{(0,y)\hat y}$, $Z_{(1,y)\hat y}$, and $W_{e,S}=Z_{(0,y)\hat x}$ (see \eqref{l0A})---also commute with the deformed Hamiltonians. Indeed, the deformation only adds $Z$ operators, and the only terms that could fail to commute with these operators, the $A_r$’s on the defect columns, are already absent from \eqref{VHV} and \eqref{Hstrip}. Therefore, the $h$ deformation preserves the ability of the $e$ lines to end on $\CS_e$, and the eigenvalue of $W_{e,S}$, $w_S=\pm1$, which labels the junction in \eqref{latticeidem} via \eqref{eMap}, remains a good quantum number for any $h$. $W_{e,B}$ also commutes with the deformed Hamiltonians, and so its eigenvalue, $\sigma=\pm1$, will be a useful handle as well.

Let us now consider the magnetic operators in \eqref{l0A}. Clearly $W_{m,S}$ continues to anticommute with the rung term and send 
$\widehat H_\lambda(h)\to\widehat H_{-\lambda}(h)$. In the presence of the deformation, $W_{m,B}$ is no longer a symmetry. However, it continues to anticommute with $W_{e,B}$ and sends $\sigma\to-\sigma$. In the presence of $h\ne0$, it is therefore crucial to understand whether $W_{m,B}$ remains topological on the ground space (more precisely, whether a dressed version of this operator does \cite{Hastings:2005,Bachmann:2011xxt}), whether it becomes critical, or whether it confines and obeys an area law.

To understand the IR fate of $W_{m,B}$ and hence of $\CS_e$ in our phase diagram, we work in the following subsector of the flux-free sector
\begin{equation}\label{gdSector}
B_p=1~, \ \ \ Z_{(0,y)\hat y}=Z_{(1,y)\hat y}=1~, \ \ \  \forall\ p,y~, \ \ \ W_{e,S}=w_S=
\begin{cases}
{\rm sign}(\lambda)~, & \lambda\ne0~,\\[2pt]
\pm1~, & \lambda=0~.
\end{cases}
\end{equation}
Note that there is no $w_S$ in case {\bf(B)} (i.e., when we remove the rung qubits). Moreover, the subsector in \eqref{gdSector} contains the ground states of the system. Indeed, the plaquettes, the column links, and the rungs commute with every term in \eqref{HTChdef}, and every other sector differs from \eqref{gdSector} by reversing some of their eigenvalues. Each reversal costs at least $2$ for a column link or plaquette and $2|\lambda|$ for a rung. In footnote~\ref{fn:sectors}, we show that the remaining terms (i.e., the stars away from the defect columns as well as the deformation) cannot compensate this cost.

In analogy with the discussion around \eqref{fluxfree}, let us solve the flux-free sector constraints in the subsector characterized by \eqref{gdSector}. To that end, we immediately see that $\prod_yZ_{(1,y)\hat y}=1$, and, using the flatness constraint, $B_p=1$, we have that $\prod_yZ_{(2,y)\hat y}=1$ as well. Working inductively, we conclude $\prod_yZ_{(x,y)\hat y}=1$ for any $x$, and so there is no twist along the $y$ direction. Since the defect data is fixed, we wish to solve the corresponding constraints on the cylinder between the two faces of the defect (we assume $N_x\ge4$ in what follows)
\begin{equation}
{\rm cyl}:=\{(x,y)\,|\,2\le x\le N_x-1\}~.
\end{equation}
Therefore, we introduce spins, $Z_r=(-1)^{s_r}$, on sites $r\in{\rm cyl}$ along with two face variables $\tau_0,\tau_1=\pm1$. Given this groundwork, we claim the following gives a parametrization of the states in \eqref{gdSector}
\begin{eqnarray}\label{face}
Z_{(x,y)\hat x}=Z_{(x,y)}Z_{(x+1,y)}~,&&\ \ \ 2\le x\le N_x-2~,\cr
Z_{(x,y)\hat y}=Z_{(x,y)}Z_{(x,y+1)}~,&&\ \ \ 2\le x\le N_x-1~,\cr
Z_{(1,y)\hat x}=\tau_1Z_{(2,y)}~,&&\ \ \ Z_{(N_x-1,y)\hat x}=Z_{(N_x-1,y)}\tau_0~.
\end{eqnarray}
Here $\tau_1$ and $\tau_0$ are the analogs of the face spins, $Z_1$ and $Z_0$ of \eqref{topoOps}, at $x=1$ and $x=0\cong N_x$ respectively. Note that, via \eqref{face}, they control the value of $W_{e,B}$
\begin{equation}\label{WeBtau}
W_{e,B}=\prod_{x=1}^{N_x-1}Z_{(x,y)\hat x}=\tau_0\tau_1~.
\end{equation}

Let us check that the parametrization in \eqref{face} makes sense. First, note that $\tau_{0,1}$ are indeed independent of $y$.\footnote{To understand this statement in more detail, note that the flux-free condition on the plaquette with lower-left corner $(1,y)$ gives $1=Z_{(1,y)\hat y}Z_{(1,y)\hat x}Z_{(2,y)\hat y}Z_{(1,y+1)\hat x}$. Applying $Z_{(1,y)\hat y}=1$ from \eqref{gdSector} yields $1=Z_{(1,y)\hat x}Z_{(2,y)\hat y}Z_{(1,y+1)\hat x}$, and applying $Z_{(2,y)\hat y}=Z_{(2,y)}Z_{(2,y+1)}$ from \eqref{face} gives $Z_{(1,y)\hat x}Z_{(2,y)}=Z_{(1,y+1)\hat x}Z_{(2,y+1)}$. In other words, $\tau_1$ defined by the third line of \eqref{face} takes the same value on rows $y$ and $y+1$. Induction in $y$ then shows that $\tau_1$ is independent of $y$. A similar argument on the other face shows $\tau_0$ is also independent of $y$.} Next, we should also check that \eqref{face} gives a map onto the cylinder Hilbert space, $\CH_{\rm cyl}$, which we define to be the span, at fixed $w_S$, of the link configurations satisfying \eqref{gdSector}. With this motivation in mind, we can straightforwardly check that every configuration satisfying \eqref{face} also satisfies \eqref{gdSector} and therefore lies in $\CH_{\rm cyl}$. Then, showing injectivity and performing a count of the number of states described gives the result we want. When studying injectivity, we need to work modulo the relation
\begin{equation}\label{redundancy}
(s,\tau_0,\tau_1)\sim(s+1,-\tau_0,-\tau_1)~,
\end{equation}
where $s\to s+1$ denotes the flip at each site, $s_r\to s_r+1$, modulo two. Recall that here $s$ encodes $Z_{r}=(-1)^{s_r}$ for any $r\in{\rm cyl}$. Now, to show injectivity, suppose $(s,\tau_0,\tau_1)$ and $(s',\tau_0',\tau_1')$ give the same value to every $Z_\ell$. On an interior link $\ell=\langle rr'\rangle$ (i.e., a link having both ends on the interior of the cylinder with constraints given by the first two lines in \eqref{face}), this statement implies that $(-1)^{s_r+s_{r'}}=(-1)^{s'_r+s'_{r'}}$. In other words, the difference, $c_r:=s_r+s'_r$ mod $2$, takes the same value at the two ends of every interior link. Since any two sites of the cylinder are joined by a path of interior links, $c_r$ is a single constant $c\in\{0,1\}$, and $s'=s+c$. On an attaching link $(1,y)\hat x$ (i.e., a link with one end on the boundary and constraints given by the third line of \eqref{face}), we have $\tau_1Z_{(2,y)}=\tau_1'Z'_{(2,y)}=(-1)^c\tau_1'Z_{(2,y)}$, so $\tau_1'=(-1)^c\tau_1$, and likewise $\tau_0'=(-1)^c\tau_0$ at the other face. Hence $(s',\tau_0',\tau_1')$ is either equal to $(s,\tau_0,\tau_1)$ or to its image under \eqref{redundancy}.

Given these facts, the following counting argument suffices to show that \eqref{face} gives a map onto $\CH_{\rm cyl}$. The number of free link variables, $N_L$, satisfying \eqref{gdSector} is
\begin{equation}
N_L=2N_yN_x-3N_y-(N_y(N_x-1)-1)=N_y(N_x-2)+1~,
\end{equation}
where the first term is the number of links (horizontal plus vertical) in the system, the second term is the number of links that are fixed (the $N_y$ rung links and $2N_y$ column links), and the third term comes from subtracting the plaquette constraints (noting that the strip plaquette constraints are already satisfied by imposing the previous constraints and recalling that the product over all plaquettes is $+1$). This logic leads to $\dim(\CH_{\rm cyl})=2^{N_L}=2^{N_y(N_x-2)+1}$ link configurations in the cylinder Hilbert space. On the other hand, \eqref{face} involves $2^{N_y(N_x-2)}$ choices for $s$ encoding $Z_{r}=(-1)^{s_r}$ for $r\in{\rm cyl}$ and four choices of $\tau_{0,1}$ for a total of $2^{N_y(N_x-2)+2}$ choices. Quotienting out by \eqref{redundancy} gives $2^{N_y(N_x-2)+1}=\dim(\CH_{\rm cyl})$ choices. Since the map in \eqref{face} is injective modulo \eqref{redundancy}, it is a bijection onto $\CH_{\rm cyl}$.

Given our above discussion, we can simplify the Hamiltonians in \eqref{HTChdef} when restricting them to the subsector in \eqref{gdSector}. Using \eqref{redundancy} to set $\tau_1=1$, each sector, $W_{e,B}=\sigma=\pm1$, is in bijection with the cylinder spins, and we obtain
\begin{eqnarray}\label{Hcyl}
\widehat H_\lambda(h)&=&H_{\rm cyl}(h,\sigma)-\lambda N_yw_S-N_p-2N_y~,\cr
H_{\rm cyl}(h,\sigma)&:=&-\sum_{r\in{\rm cyl}}X_r-h\sum_{\langle rr'\rangle\subset{\rm cyl}}Z_rZ_{r'}-h\sum_y\Big(Z_{(2,y)}+\sigma Z_{(N_x-1,y)}\Big)~.
\end{eqnarray}
In writing the above expressions, we have replaced the operators constrained in \eqref{gdSector} by their values on this subsector, and $N_p$ is the number of plaquette terms present (recall that the strip plaquettes are missing in case {\bf(B)}). We have also used the fact that the bulk $A_r=X_r$ argument applies again in the presence of the defect because the action of stars doesn't change the $\tau_{0,1}$ values.\footnote{Recalling that we set $\tau_1=1$ and $\tau_0=\sigma$, we see that the attaching links give the $\tau_{0,1}$ dependence of the final two terms in \eqref{Hcyl}.} Note that in case {\bf(B)} the term in $\lambda$ is absent.

What we have described in \eqref{Hcyl} is the TFIM on a cylinder of width $N_x-2$ and circumference $N_y$. The boundary magnetic field has strength $h$ on both faces of the cylinder. The fields on the faces are parallel in the $W_{e,B}=1$ sector and anti-parallel in the $W_{e,B}=-1$ sector. To go between these sectors we act with $W_{m,B}$. We should also emphasize that, after fixing $\tau_1=1$ (and using the redundancy in \eqref{redundancy}), all $2^{N_y(N_x-2)}$ spin configurations on the cylinder appear in each $\sigma$ sector. This statement holds because $\prod_{r\in{\rm cyl}}A_r=\prod_yX_{(1,y)\hat x}X_{(N_x-1,y)\hat x}$ is not fixed to be the identity on the cylinder. As a result, we need to analyse the full TFIM on the cylinder (not just its $U$-even subsector, as on the torus).\footnote{Note that the same boundary problem arises in the case of the one-column Hamiltonian \eqref{Hcolgauged} deformed and restricted in the analogous way: we instead obtain a TFIM cylinder of width $N_x-1$ sandwiched between the two faces of the single column, with the same boundary fields. As a result, for $h\ne h_c$, the deformed one-column wall has the same ground-state counts and splittings of the same form as the deformed two-column wall in case {\bf(A)} with $\lambda\ne0$ and in case {\bf(B)}. We expect these deformed walls to be gapped defect equivalent in the sense of Appendix~\ref{sec:GappedEquiv} for all $h\ne h_c$, but we have not explicitly constructed a gapped path.}

Before continuing, it is useful to disentangle two a priori distinct objects in this section that we refer to as $\CS_e$ (or more precisely as UV ancestors thereof). The first is a more direct UV lattice analog of the condensation surface, $\frac{1}{\sqrt{|H_1(\Sigma)|}}\sum_{\gamma\in H_1(\Sigma)}W_e(\gamma)$, that fixes $W_e(\gamma)=1$ when $\gamma$ is a closed loop on the surface.\footnote{This operator was constructed on a spatial slice of a lattice in \cite{Delcamp:2023kew} (see also \cite{Choi:2024rjm}). We will instead realize it as a surface extended in time (i.e., as a defect in the Hamiltonian).} For this definition to make sense, $W_e$ should be topological. In the toric code, $W_e$ is topological only on the $B_p=1$ subspace.\footnote{When discussing $\CS_e$ as a condensation surface in Sec. \ref{sec:TCSe}, we restricted to this subspace. In fact we restricted to the ground state subspace, which is itself a subspace of the $B_p=1$ subspace. Below we will see that we can relax this extra restriction.} More generally, we can define a UV ancestor of $\CS_e$ as a surface that allows $e$ to condense on it (see \eqref{HTChdef} and the discussion below it) and that flows to $\CS_e$ in the toric code TQFT (i.e., on the ground state subspace of toric code; note that this space is considerably smaller than the subspace on which $W_e$ is topological). To distinguish the two objects, we will refer to the first one as $\CS_e^{\rm cond}$ below and to the second object simply as $\CS_e$. We will primarily follow $\CS_e$ through proliferation below. However, we will return to a UV model of $\CS_e^{\rm cond}$ that describes the condensation surface through the proliferation transition.

To get a quantitative handle on the fate of $\CS_e$, and, in particular, the number of ground states, we study the quantity
\begin{equation}\label{DeltaE}
\Delta E(h):=E_0(h,-)-E_0(h,+)~,
\end{equation}
where $E_0(h,\sigma)$ is the ground state energy of $H_{\rm cyl}(h,\sigma)$ in the sector with $W_{e,B}=\sigma=\pm1$. We go between these sectors by applying $W_{m,B}$, and so \eqref{DeltaE} encodes the IR fate of $W_{m,B}$ as well. Using our results in the previous sections, $\Delta E(0)=0$, which is consistent with the fact that $W_{m,B}$ acts topologically on the low-energy subspace in this case.

More generally, we claim that $\Delta E(h)$ is non-negative. To understand this point, we go to a basis $|x\rangle=\bigotimes_r|x_r\rangle$ in which $X_r|x\rangle=x_r|x\rangle$. All terms in \eqref{Hcyl} that involve $Z$ flip spins in this basis and hence do not contribute to the diagonal. As a result
\begin{equation}
D(x):=\langle x|H_{\rm cyl}(h,\sigma)|x\rangle=-\sum_rx_r~,
\end{equation}
which is independent of $\sigma$. The off-diagonal elements, $\langle x'|H_{\rm cyl}(h,\sigma)|x\rangle$, are zero unless two ends of an internal cylinder link are flipped (the matrix element is then $-h$), an $x=2$ spin is flipped (the matrix element is again $-h$), or if an $x=N_x-1$ spin is flipped (the matrix element is $-\sigma h$). Therefore
\begin{equation}\label{stoq}
H_{\rm cyl}(h,\pm)=D+O_\pm~,\ \ \ \ \ O_+(x,x')\le0~,\ \ \ \ \ |O_-(x,x')|\le|O_+(x,x')|~,
\end{equation}
and $H_{\rm cyl}(h,+)$ is a real symmetric matrix with non-positive off diagonal elements. Let $\psi_-$ be a unit-normalized real ground state of the real symmetric matrix $H_{\rm cyl}(h,-)$, and define $\phi_-:=|\psi_-|$. Then, 
\begin{eqnarray}
O_+(x,x')\phi_-(x)\phi_-(x')&=&-|O_+(x,x')||\psi_-(x)||\psi_-(x')|\le-|O_-(x,x')||\psi_-(x)||\psi_-(x')|\cr&\le& O_-(x,x')\psi_-(x)\psi_-(x')~,
\end{eqnarray}
 for every pair $x\ne x'$. Since $D(x)$ agrees in both sectors, $\langle\phi_-|H_{\rm cyl}(h,+)|\phi_-\rangle\le E_0(h,-)$. Moreover, using the fact that $\langle\phi_-|H_{\rm cyl}(h,+)|\phi_-\rangle\ge E_0(h,+)$, we have $0\le\Delta E(h)$ as promised.\footnote{A similar argument shows that flipping the signs of any couplings in \eqref{Hcyl} (or \eqref{TFIM}) relative to the ferromagnetic choice does not lower the ground-state energy (for \eqref{Hcyl}, the ferromagnetic choice is $\sigma=+1$, with ground-state energy $E_0(h,+)$). To understand this statement, note that the diagonal, $D$, is unchanged, and the off-diagonal elements change sign but not magnitude. This fact completes the argument that all ground states lie in \eqref{gdSector}. Indeed, in any other sector, the parametrization \eqref{face} still applies, on the same space of cylinder spins, up to signs, $\epsilon_\ell=\pm1$, fixed by the sector (e.g., an interior link satisfies $Z_\ell=\epsilon_\ell Z_rZ_{r'}$). Wherever $\epsilon_\ell=-1$, the corresponding Ising bond or boundary field flips sign. For example, a pair of reversed plaquettes flips the bonds crossed by a dual string joining them, while a reversed column link flips the boundary field on some rows. Reversed rungs, on the other hand, do not flip an Ising coupling. Instead, they only change the term $-\lambda\sum_yZ_{(0,y)\hat x}$, which is constant on each sector (i.e., $-\lambda N_yw_S$ in \eqref{Hcyl}). As a result, the stars and the deformation give $H_{\rm cyl}(h,\sigma)$ with the signs of some couplings flipped, so their ground-state energy is at least $E_0(h,+)$. At the same time, the constant terms in \eqref{Hcyl} increase by $2$ per reversed plaquette or column link and by $2|\lambda|$ per reversed rung for $\lambda\ne0$ (at $\lambda=0$, both values of $w_S$ are included in case {\bf(A)}, and there is no $w_S$ in case {\bf(B)}).\label{fn:sectors}}

We can also obtain a useful upper bound for $\Delta E(h)$ as follows. By definition, $H_{\rm cyl}(h,-)=H_{\rm cyl}(h,+)+2h\sum_yZ_{(N_x-1,y)}$. Next, define $\psi_+$ to be a unit normalized ground state of $H_{\rm cyl}(h,+)$. Then $E_0(h,-)\le\langle\psi_+|H_{\rm cyl}(h,-)|\psi_+\rangle=E_0(h,+)+2h\sum_y\langle\psi_+|Z_{(N_x-1,y)}|\psi_+\rangle$ and so
\begin{equation}\label{DeltaEbound}
0\le\Delta E(h)\le2h\sum_y\big\langle \psi_+\big|Z_{(N_x-1,y)}\big|\psi_+\big\rangle\le2hN_y~.
\end{equation}
The ground states of \eqref{HTChdef} therefore lie in the sector $\sigma=+1$ if $\Delta E(h)>0$ and in $\sigma=\pm1$ if $\Delta E(h)=0$. In particular, the $\sigma=-1$ sector is reached by applying $W_{m,B}$ to the $\sigma=+1$ sector and costs energy $\Delta E(h)\ge0$. Depending on the behavior of this quantity, the ground state degeneracy on the wall will split. 

We are now ready to confront our three regimes (the two phases and the second-order phase transition)
\begin{itemize}
\item\underline{$h<h_c$:} In this case, the bulk of the cylinder governed by \eqref{Hcyl} is disordered and has finite correlation length, $\xi(h)$ (at small $h$ we have $\xi(h)^{-1}=\log h^{-1}+\CO(1)$). The $\sigma=\pm1$ sectors are almost degenerate (this statement is exact at $h=0$) and do not mix. The energy difference arises through connected correlations involving at least $N_x-1$ field insertions to stretch between the faces (this count includes boundary field insertions). As a result, $\Delta E(h)\sim N_y\exp\left({-(N_x-1)\over\xi(h)}\right)$ at leading order. This statement holds analytically in perturbation theory at small $h$ (it is expected to hold for all $h<h_c$ by exponential clustering in a gapped phase \cite{Nachtergaele:2006urn,Hastings:2005pr}).\footnote{It is the same mechanism that underlies the stability of the toric code against local perturbations (see \cite[Sec.~1.2]{McGreevy:2024lec} and \cite{Bravyi:2010,Michalakis:2013} more generally).} As a result, we can extend the degeneracies computed in previous sections for $h=0$ to $h<h_c$: two $\CS_e$ states in case {\bf(A)} with $\lambda\ne0$ and case {\bf(B)} and four states in case {\bf(A)} with $\lambda=0$. Note that although $W_{m,B}$ is no longer a symmetry for $h\ne0$, its \lq\lq dressed" image, $\widetilde V(h)W_{m,B}\widetilde V(h)^\dagger$, maps ground states to ground states up to corrections that are exponentially small in the width of its support (the dressed image is therefore topological on the ground state subspace). Here $\widetilde V(h)$ is the quasi-adiabatic continuation along the family of gapped Hamiltonians as described in \cite{Hastings:2005}. The dressed image is supported, up to exponential tails, on a strip around the $W_{m,B}$ loop whose width is of order $\xi(h)$ times a factor that grows logarithmically with $N_y$, and its action on the ground state subspace depends only on the homology class of its support.
\item\underline{$h>h_c$:} In this case, it is useful to return to the link variables in \eqref{HTChdef}. Putting in the defect column and rung constraints from \eqref{gdSector} then yields
\begin{equation}\label{largeh}
\frac1h\,\widehat H_\lambda(h)=\sum_\ell{}'\,(1-Z_\ell)+\frac1h\Big(\sum_r(1-A_r)+\sum_p(1-B_p)\Big)+{\rm const}~,
\end{equation}
where we have absorbed part of the constant to turn the three terms above into twice the sums of projectors onto the orthogonal complements of the $Z_\ell=1$, $A_r=1$, and $B_p=1$ subspaces respectively. Note that the stars are summed over sites away from the defect columns.

The sector $W_{e,B}=-1$ requires at least one flip, $Z_{\ell}=-1$, along each row (for example, by inserting a $W_{m,B}$ line along a column). Each flipped link costs energy $2h$ by the first term in \eqref{largeh}. As a result, ${\Delta E(h)\over2hN_y}\to1$ from below as $h\to\infty$ for fixed lattice size, thereby saturating \eqref{DeltaEbound} in the limit. We can say more. Indeed, for large $h$, the second two terms in \eqref{largeh} are small local perturbations of norm at most $2h^{-1}$ each. Stability of a frustration-free Hamiltonian with a unique gapped ground state under weak local perturbations is a statement that holds uniformly in the volume \cite{Yarotsky:2005,Yarotsky:2006,Bravyi:2010,Michalakis:2013}. In other words, there are finite constants, $h_0$ and $\gamma>0$, independent of $N_x$ and $N_y$, such that, for all $h>h_0$, the operator \eqref{largeh} has a unique ground state and a spectral gap of at least $\gamma$. Combined with our lower bound in \eqref{DeltaEbound}, uniqueness means our ground state is in the $\sigma=+1$ sector for $h>h_0$, and $\Delta E(h)\ge\gamma h$. 

These results apply to each fixed $w_S$ block in \eqref{gdSector} separately. By the discussion around \eqref{stoq}, the sectors other than \eqref{gdSector} lie at least $\min(2,2|\lambda|)$ above the ground state. Therefore, for $h>h_0$ and uniformly in $N_x$ and $N_y$, the ground state of $\widehat H_\lambda(h)$ is unique in case {\bf(A)} with $\lambda\ne0$ and in case {\bf(B)}. On the other hand, in case {\bf(A)} with $\lambda=0$, the two blocks, $w_S=\pm1$, have identical Hamiltonians, and the ground state is two-fold degenerate. In all cases, the gap above the ground space is at least $\min(\gamma h,2,2|\lambda|)$ (or $\min(\gamma h,2)$ when $\lambda=0$). Since this gap is uniformly bounded below along $[h_0,\infty)$ (and independently of $N_{x,y}$), the bulk-wall pair is gapped equivalent, in the sense of Appendix~\ref{sec:GappedEquiv} \cite{Bachmann:2011xxt}, to the product state with $Z_\ell=1$ away from the defect and with the defect links taking the values in \eqref{gdSector} (note that, because the bulk changes as $h$ changes, this is {\it not} a gapped defect equivalence).\footnote{To directly apply the definition in Appendix~\ref{sec:GappedEquiv} (which involves paths with bounded coefficients in the corresponding Hamiltonians and $t\in[0,1]$), we can scale the stars and the plaquettes outside the strip to zero at fixed $h_0$
\begin{equation}
H_t:=\widehat H_\lambda(h_0)+t\Big(\sum_rA_r+\sum_{p\not\in{\rm strip}}B_p\Big)~,\ \ \ t\in[0,1]~,
\end{equation}
and similarly for $\widehat H_{0,s}(h_0)$ (we do not modify the couplings for the strip plaquettes because, at $\lambda=0$, they are the only terms that involve the rungs, and removing them would make all $2^{N_y}$ rung configurations degenerate). Here the sums run over terms present in $\widehat H_\lambda$. Therefore, the corresponding coefficients become $-(1-t)$ in $H_t$ (versus $-1$ in $\widehat H_\lambda$). Restricted to each joint eigenspace of the column links and rungs, $H_t$ is just $(1-t)\,\widehat H_\lambda\big(h_0/(1-t)\big)$ up to an additive constant for $t<1$. As a result, the stability bound and the argument of footnote~\ref{fn:sectors} apply for every $t<1$ and give a gap of at least $\min(\gamma h_0,2,2|\lambda|)$ (or $\min(\gamma h_0,2)$ when $\lambda=0$). At $t=1$, all remaining terms are diagonal in the $Z$ basis, and the ground states are product states with $Z_\ell=1$ on every link away from the rungs.}

Note that the above discussion holds for $h>h_0$ with an $h_0$ that, while finite, can a priori satisfy $h_0\gg h_c$. However, this result is enough to understand the large $h$ behavior (and we expect it to extend to all of $h>h_c$ if the standard TFIM phase diagram is correct).
\item \underline{$h=h_c$:} In this case, the bulk of the cylinder in \eqref{Hcyl} is described by the 3d Ising CFT. More precisely, the cylinder \eqref{Hcyl} is a slab of Ising CFT with a boundary magnetic field on each face. For the free boundary fixed point, the boundary spin has scaling dimension below two.\footnote{According to both Monte Carlo and the conformal bootstrap, the scaling dimension is approximately $1.28$ \cite{hasenbusch2011thermodynamic,Gliozzi:2015qsa}.} Therefore, turning on the boundary magnetic field is a relevant perturbation, and each face flows to the \lq\lq normal'' fixed point where the boundary spin is pinned \cite{Diehl:1986,Burkhardt:1994}. Since this magnetic field has the same strength as the bulk Ising coupling (see \eqref{Hcyl}), the crossover length is of order the lattice spacing.

The wall at the transition is then the factorized conformal defect given by the two pinned boundary conditions. In the sector with $W_{e,B}=\sigma=+1$, the boundary conditions have equal field orientations, while in the sector $W_{e,B}=-1$ they have opposite orientations. The splitting between the two sectors is a Casimir energy, and so, for $N_y\gg N_x$, we expect
\begin{equation}\label{Casimir}
\Delta E(h_c)\simeq v\,(\mathfrak{D}_{+-}-\mathfrak{D}_{++})\,\frac{N_y}{N_x^{2}}~,
\end{equation}
where $v$ is the non-universal velocity, and $\mathfrak{D}_{++}<0<\mathfrak{D}_{+-}$ are the universal Casimir amplitudes of the Ising conformal field theory between boundaries with equal and opposite pinned boundary conditions respectively \cite{Krech:1994,Vasilyev:2009}. Note that the sign agrees with \eqref{DeltaEbound}. For $N_x\sim N_y\sim L$ the splitting is still of order $1/L$, with a universal scaling function of the aspect ratio as a prefactor. This is the algebraic scaling of \cite{Schuler:2016kuw,Eck:2026chq} for the insertion of an $m$ loop on the torus (but here we use boundary data rather than torus data to fix the amplitude). Note that the $W_{m,B}$ loop parallel to the wall is critical. By contrast, the $m$ loop that crosses the wall must reverse the pinned column links $(0,y)\hat y$ and $(1,y)\hat y$ and costs an amount of energy bounded from below by a positive constant at every $h$, because $m$ braids non-trivially with the $e$ condensed on the wall. Finally, the $e$ point excitation, which in the bulk flows to the spin field \cite{Eck:2026chq}, is absorbed by the wall at every $h$ (the operators that would detect its endpoint, the stars on the columns, are absent).
\end{itemize}

We summarize our results on the proliferation transition in Table \ref{proliferationLattice}.
\begin{table}[h]
\centering
\begin{tabular}{c|c|c|c|c|c}
 & & & Toric code & Paramagnet & Proliferated phase \\
Defect & Rung qubits? & $\lambda$ & ($h<h_c$) & (gauging) & ($h>h_c$) \\
\hline
no defect & -- & -- & 4 & 1 & 1 \\
$\CS_e$ & yes & $\lambda\neq0$ & 2 & 2 & 1 \\
$\CS_e\times \CS_e\cong2\CS_e$ & yes & $\lambda=0$ & 4 & 4 & 2 \\
$\CS_e$ & no & -- & 2 & 4 & 1 \\
\end{tabular}
\caption{Ground-state degeneracies on the torus. The columns $h<h_c$ and $h>h_c$ are the two phases of the proliferation family \eqref{HTChdef}, and the column $h<h_c$ coincides with the toric-code column of Table~\ref{outcomes}. The paramagnet column is reproduced from Table~\ref{outcomes} and corresponds to the result of gauging $\mathbb{Z}_2^{(1)}$ at $h=0$ (or, more generally, for $h<h_c$) as in Sec.~\ref{sec:condense}. For $0<h<h_c$, the entries in the toric code and paramagnet columns hold modulo splittings exponentially small in the system size. The paramagnet and the proliferated phase (i.e., the gauged ferromagnet) are both trivially gapped in the bulk, and their degeneracies agree in the absence of a defect. However, in the presence of a non-trivial defect, their degeneracies differ in every row above.}
\label{proliferationLattice}
\end{table}
Note that the results for $h<h_c$ agree with our $h=0$ analysis of the toric code in the previous section. By contrast, the $h>h_c$ phase in which $e$ has proliferated is different from the $h=0$ gauging we discussed in Sec. \ref{sec:condense}. This conclusion is to be expected, because the former is the gauged ferromagnetic phase of the TFIM, and the latter is the paramagnetic phase. While both phases are trivial TQFTs at low energies, they differ in their symmetry content. Indeed, the paramagnet has a dual $\mathbb{Z}_2^{(0)}$ generated by $U$, while $W_e\to\mathds{1}$ by the Gauss' law in \eqref{Gauss1form}. On the other hand, the gauged ferromagnet has no 0-form symmetry, but it retains the unbroken 1-form symmetry generated by $W_e$. The image of $\CS_e$ is a probe of this difference, since the final column of Table~\ref{proliferationLattice} differs from the paramagnet column.

\subsec{Proliferation versus 1-form symmetry gauging in the presence of $\CS_e$: tuning and robustness}\label{sec:prolifVgauging}
Before moving on to proliferation in the continuum in the next section, we would like to address two sets of questions:
\begin{enumerate}
\item It is possible to realize other UV ancestors of $\CS_e$ on the lattice by modifying the proliferation transition locally around the defect?\footnote{In the next section, we will understand how such modifications work in the continuum.} If so, what are their images in the proliferated (i.e., gauged ferromagnetic) phase?
\item How robust is the ground-state degeneracy of $\CS_e$ as a probe that distinguishes the paramagnet from the gauged ferromagnet? In particular, can local deformations of the proliferation transition reproduce the ground-state degeneracies of Sec.~\ref{sec:condense}?
\end{enumerate}

We will not answer the first set of questions in full generality, because local modifications of the deformation near the defect can be combined in many ways. For example, as we will see below, every additional column of undeformed links, separated from the defect and from other such columns by the proliferated bulk, stacks the defect with a further copy of $\mathbb{C}[\bZ_2]$. Instead of attempting a classification, we focus on two of the most local modifications: changing the coupling on the links that attach the defect to the bulk, and adding a short electric string across the defect. This family already exhibits the main phenomena, and within it we can answer the second set of questions (see Table~\ref{tab:hprime} below).

In our discussion thus far, the deformation acts on the links attaching the defect to the bulk, $(1,y)\hat x$ and $(N_x-1,y)\hat x$, with the same strength as in the rest of the bulk. Unlike the defect links in footnote~\ref{defectLinks}, these attaching links are not conserved, since each of them touches a bulk star, and, via the third line of \eqref{face}, they produce the boundary fields in \eqref{Hcyl}. It is therefore natural to give them their own coupling, $h'$.\footnote{For a boundary of the toric code to the vacuum, the analogous coupling was studied in \cite{Long:2023rst}. There, short strings of the proliferated anyon across a thin strip of toric code next to the boundary act as a longitudinal field, explicitly break the loop symmetry of the confined anyon (see \cite{Lichtman:2020nuw} for this symmetry), and leave a single gapped boundary phase. The same coupling appears in \cite[Sec.~4.4]{Verresen:2022mcr}, where it is set to zero to preserve a global symmetry of the boundary. The two-fold degeneracy that results is interpreted as an edge mode of the Higgs phase. Each face of $\CS_e$ is just such a boundary.} We also add the most local term that couples the two sides of the defect, namely a short electric string across it, thereby letting $e$ hop directly from one side of the defect(s) to the other. In other words, we consider
\begin{eqnarray}\label{HTChdefk}
\widehat H_\lambda(h,h',\kappa)&:=&\widehat H_\lambda+\Delta H(h,h')-\kappa\sum_yZ_{(N_x-1,y)\hat x}Z_{(0,y)\hat x}Z_{(1,y)\hat x}~,\cr
\widehat H_{0,s}(h,h',\kappa)&:=&\widehat H_{0,s}+\Delta H(h,h')-\kappa\sum_yZ_{(N_x-1,y)\hat x}Z_{(1,y)\hat x}~,\cr
\Delta H(h,h')&:=&-h\sum_\ell{}''\,Z_\ell-h'\sum_y\Big(Z_{(1,y)\hat x}+Z_{(N_x-1,y)\hat x}\Big)~,
\end{eqnarray}
where the double-primed sum omits the attaching links in addition to the defect links. Setting $h'=h$ and $\kappa=0$ gives \eqref{HTChdef}. As we will see, at $\kappa=0$ the value of $h'$ does not affect the ground-state counts as long as it is non-zero (for $h>h_c$, the sign of $h'$ determines which ground state is selected). However, the point $h'=0$ is special, and we will discuss this case further below.

In case {\bf(B)}, there is no rung qubit, so the $\kappa$ term consists of factors involving the two attaching links alone. Each of its two segments ends on a face, where the star has been removed, so an $e$ absorbed by one face is re-emitted by the other. In case {\bf(A)}, the same two-link string is available, but we choose to include the rung factor.\footnote{Since the rung factor is conserved, omitting it has the effect of simply replacing $\kappa$ by $\kappa w_S$. For $\lambda\ne0$, this flips the sign of $\kappa$ when $\lambda<0$. At $\lambda=0$, it changes which idempotents survive, but not the counts in Table~\ref{tab:hprime}.} The $\kappa$ string is then a connected electric string through the defect, and, together with the interior links of its row, it closes into the electric loop around the $x$-cycle, $W_{e,S}W_{e,B}$. As a result, the sign of the $\kappa$ term on the cylinder will be set by this loop.\footnote{This is the same loop that the 1-form Gauss' law \eqref{Gauss1form} fixes in the paramagnet. Including the rung therefore makes the comparison with the paramagnet more transparent, since the $\kappa$ term favors the same value of this loop as the Gauss' law for $\kappa>0$.} In both cases, the $\kappa$ term creates $e$ particles only at the bulk sites $(N_x-1,y)$ and $(2,y)$, and, like the $h'$ term, it commutes with the operators fixed in \eqref{gdSector}.\footnote{When both $h'$ and $\kappa$ are non-zero and $\lambda\ne0$, we also take $|\kappa|<|\lambda|$ in case {\bf(A)}. Since $|\delta\lambda|\le|\kappa|$ (see below), this condition ensures that the effective rung coupling has the sign of $\lambda$. Reversing rungs then still costs energy, as in footnote~\ref{fn:sectors}, even though it now also flips the signs of the $\kappa$ bonds in \eqref{Hcylk}.} Restricting to \eqref{gdSector} as before, \eqref{face} gives $Z_{(N_x-1,y)\hat x}Z_{(0,y)\hat x}Z_{(1,y)\hat x}=w_S\sigma Z_{(N_x-1,y)}Z_{(2,y)}$ in case {\bf(A)} and $Z_{(N_x-1,y)\hat x}Z_{(1,y)\hat x}=\sigma Z_{(N_x-1,y)}Z_{(2,y)}$ in case {\bf(B)}. Therefore,
\begin{eqnarray}\label{Hcylk}
\widehat H_\lambda(h,h',\kappa)&=&H_{\rm cyl}(h,h',\kappa w_S,\sigma)-\lambda N_yw_S-N_p-2N_y~,\cr
\widehat H_{0,s}(h,h',\kappa)&=&H_{\rm cyl}(h,h',\kappa,\sigma)-N_p-2N_y~,\cr
H_{\rm cyl}(h,h',\kappa,\sigma)&:=&-\sum_{r\in{\rm cyl}}X_r-h\sum_{\langle rr'\rangle\subset{\rm cyl}}Z_rZ_{r'}\cr
&&-h'\sum_y\Big(Z_{(2,y)}+\sigma Z_{(N_x-1,y)}\Big)-\kappa\,\sigma\sum_yZ_{(N_x-1,y)}Z_{(2,y)}~.
\end{eqnarray}

In other words, the $h'$ terms are a pair of boundary fields, while the $\kappa$ term is a bond that closes the cylinder into a torus. This closing bond is ferromagnetic if ${\rm sign}(\kappa)\,w_S\sigma=1$ in case {\bf(A)}, or ${\rm sign}(\kappa)\,\sigma=1$ in case {\bf(B)}, and antiferromagnetic otherwise. For $h<h_c$, these terms do not lift the degeneracy between the two $\sigma$ sectors. Indeed, both act at the ends of the disordered cylinder, and $\sigma$ is a relative sign between the two ends that can only be detected by correlations stretching across the cylinder. At small bulk proliferation coupling $h$, these correlations give $\Delta E\sim N_y\,|\kappa|\,h^{N_x-3}$ for $\kappa\ne0$ and $\Delta E\sim N_y\,h'^2h^{N_x-3}$ for $\kappa=0$ and $h'\ne0$ (which reduces to our earlier estimate when $h'=h$). In both cases, the splitting is exponentially small in the width of the cylinder (as before, this behavior is expected to persist for all $h<h_c$).\footnote{This statement holds as long as $|\kappa|$ is not too large. Indeed, when $|\kappa|h\gtrsim1/2$, the two columns of cylinder spins coupled by $\kappa$ form an effective Ising chain that can order on its own (even for $h<h_c$). This is a transition localized on the defect, which we do not consider.\label{largekh}} In case {\bf(A)}, however, the $\kappa$ term also depends on $w_S$ (via $\kappa w_S$), and this dependence is unsuppressed by the width of the cylinder. Indeed, the two boundary fields and the $\kappa$ bond act on the same pair of spins, and together they shift the rung coupling to $\lambda+\delta\lambda$, with $\delta\lambda(h,h',\kappa)\simeq h'^2\kappa$ to leading order in $h'$ and $\kappa$ at small $h$. Since flipping $w_S$ changes $H_{\rm cyl}$ by the $\kappa$ term alone, an operator of norm $2|\kappa|N_y$, we also have $|\delta\lambda|\le|\kappa|$. The point at which the two values of $w_S$ are degenerate (giving $2\CS_e$) therefore moves from $\lambda=0$ to $\lambda=-\delta\lambda$ (as in the discussion of footnote~\ref{defectLinks}). Up to this shift, the ground-state degeneracies for $h<h_c$ are unchanged. In all the cases we tabulate, $h'\kappa=0$ and $\delta\lambda=0$ exactly.

One interesting aspect of studying the family \eqref{HTChdefk} is that it contains the more \lq\lq direct'' UV lattice analog of the condensation surface, $\CS_e^{\rm cond}=\frac{1}{\sqrt{|H_1(\Sigma)|}}\sum_{\gamma\in H_1(\Sigma)}W_e(\gamma)$, we hinted at earlier in this section. Indeed, we claim this analog is given by \eqref{Hcylk} with $(h',\kappa)=(0,h)$. As a simple consistency check, note that we are working on the subspace \eqref{gdSector} where $W_e(\gamma)$ is topological.

Let us analyse the $(h',\kappa)=(0,h)$ case in more detail. Our first hint that something special happens arises from noting that $H_{\rm cyl}(h,0,hw_S,\sigma)$ becomes the Hamiltonian for the TFIM on the torus of width $N_x-2$ and height $N_y$. Indeed, for $\sigma w_S=1$, we have
\begin{equation}\label{Hp}
H_{\rm cyl}(h,0,hw_S,w_S)=-\sum_{r\in (T^2)'}X_r-h\sum_{\langle rr'\rangle\subset (T^2)'}Z_rZ_{r'}~,
\end{equation}
where, for case {\bf(B)}, we should simply set $w_S=1$ (technically speaking there is no $w_S$ in this case since there are no rung qubits), and we have written \lq\lq$(T^2)'$'' to distinguish our truncated $(N_x-2)\times N_y$ torus from the original $N_x\times N_y$ one. The sites of $(T^2)'$ are those of ${\rm cyl}$, and its bonds are those of ${\rm cyl}$ together with the $N_y$ seam bonds, $\langle(N_x-1,y),(2,y)\rangle$, which come from the $\kappa$ term in \eqref{Hcylk}. On the other hand, for $\sigma w_S=-1$, we find
\begin{equation}\label{Hm}
H_{\rm cyl}(h,0,hw_S,-w_S)=-\sum_{r\in (T^2)'}X_r-h\sum_{\langle rr'\rangle\subset{\rm cyl}}Z_rZ_{r'}+h\sum_yZ_{(N_x-1,y)}Z_{(2,y)}~.
\end{equation}
Recalling that the states we consider involve both values of the Ising parity, since $\prod_{r\in{\rm cyl}}A_r$ is not fixed (see the discussion below \eqref{Hcyl}), we claim that
\begin{eqnarray}\label{ScondClaim}
{\rm Tr}_{\eqref{gdSector}}\,e^{-\beta\widehat H}&=&e^{-\beta c}\sum_{\eta_x=0,1}{\rm Tr}_{\mathcal{H}(\eta_x,0)}\,e^{-\beta H_{\rm Ising}(h)}\cr
&=&e^{-\beta(c+N_p')}\,Z_{\rm TC}'\big(\CS_e^{\rm cond}(\Sigma)\big)~,\qquad \Sigma=\gamma_y\times S^1~.
\end{eqnarray}

Let us unpack this claim: ${\rm Tr}_{\eqref{gdSector}}$ is the trace over the subspace \eqref{gdSector} at fixed $w_S$, $\widehat H=\widehat H_\lambda(h,0,h)$ in case {\bf(A)} and $\widehat H=\widehat H_{0,s}(h,0,h)$ in case {\bf(B)}, and the $c$ in the prefactor is the corresponding constant in \eqref{Hcylk}. The trace after the first equality is over $\mathcal{H}(\eta_x,0)$, where $\mathcal{H}(\eta_x,\eta_y)$ is the Hilbert space of the TFIM \eqref{TFIM} on $(T^2)'$ with periodic ($\eta=0$) or antiperiodic ($\eta=1$) twist in the $x$ and $y$ directions. By our above discussion, the traces run over both values of $U=\prod_{r\in(T^2)'}X_r$, the image of $\prod_{r\in{\rm cyl}}A_r$ under \eqref{face}. On the right-hand side, $\gamma_y$ is the $y$-cycle of $(T^2)'$, $S^1$ is the Euclidean time circle of length $\beta$, $Z_{\rm TC}'$ is the partition function of $H_{\rm TC}(h)$ on the flux-free subspace of $(T^2)'$, and $N_p'=(N_x-2)N_y$. The first line of \eqref{ScondClaim} follows from \eqref{Hp} and \eqref{Hm}, since the trace over \eqref{gdSector} includes both values of $\sigma$, and, at fixed $w_S$, $\eta_x=(1-\sigma w_S)/2$ takes both values.\footnote{As in \eqref{fluxfree}, the $x$-twist multiplies the seam bonds by $(-1)^{\eta_x}$, which gives \eqref{Hp} for $\eta_x=0$ and \eqref{Hm} for $\eta_x=1$.}

To derive the second line of \eqref{ScondClaim}, note that, by \eqref{fluxfree}
\begin{equation}
Z_{\rm TC}'={\rm Tr}_{B_p=1}\,e^{-\beta H_{\rm TC}(h)}=e^{\beta N_p'}\sum_{\eta_x,\eta_y=0,1}{\rm Tr}_{\mathcal{H}(\eta_x,\eta_y)}\,\frac{1+U}{2}\,e^{-\beta H_{\rm Ising}(h)}~,
\end{equation}
with $W_e(\gamma_x)=(-1)^{\eta_x}$ and $W_e(\gamma_y)=(-1)^{\eta_y}$. In $\CS_e^{\rm cond}(\Sigma)=\frac12\sum_{\gamma\in H_1(\Sigma)}W_e(\gamma)$, the line $W_e(\gamma_y)$ is an operator that commutes with $H_{\rm TC}(h)$, so it weights each sector by $(-1)^{\eta_y}$. On the other hand, the line $W_e(S^1)$ along the time circle is a static $e$ particle that flips the sign of one star term, $H_{\rm TC}(h)\to H_{\rm TC}(h)+2A_{r_0}$ with $r_0\in (T^2)'$. On the flux-free subspace, this replaces $\frac{1+U}{2}$ by $\frac{1-U}{2}$. Therefore,
\begin{eqnarray}
Z_{\rm TC}'\big(\CS_e^{\rm cond}(\Sigma)\big)&=&\frac12\Big[Z_{\rm TC}'+Z_{\rm TC}'\big(W_e(\gamma_y)\big)+Z_{\rm TC}'\big(W_e(S^1)\big)+Z_{\rm TC}'\big(W_e(\gamma_y)W_e(S^1)\big)\Big]\cr
&=&\frac{e^{\beta N_p'}}{2}\sum_{\eta_x,\eta_y=0,1}\big(1+(-1)^{\eta_y}\big)\,{\rm Tr}_{\mathcal{H}(\eta_x,\eta_y)}\Big[\frac{1+U}{2}+\frac{1-U}{2}\Big]e^{-\beta H_{\rm Ising}(h)}\cr
&=&e^{\beta N_p'}\sum_{\eta_x=0,1}{\rm Tr}_{\mathcal{H}(\eta_x,0)}\,e^{-\beta H_{\rm Ising}(h)}~,
\end{eqnarray}
which gives the second line of \eqref{ScondClaim}. In other words, the column links fixed in \eqref{gdSector} implement the sum over $W_e(\gamma_y)$, the stars removed on the defect implement the sum over $W_e(S^1)$, and $\sigma$ supplies both $x$-twists.

The upshot of the above discussion is that, on the subspace \eqref{gdSector}, the $(h',\kappa)=(0,h)$ defect on the $N_x\times N_y$ torus is, for every $h$, a lattice realization of $\CS_e^{\rm cond}(\gamma_y\times S^1)$ inserted in the deformed toric code on the reduced $(N_x-2)\times N_y$ torus, restricted to its flux-free subspace (on which $W_e(\gamma)$ is topological). The two defect columns, which carry no degrees of freedom in \eqref{gdSector}, are removed in performing this identification.

Returning to the general family, let us now understand why $h'=0$ is special for $h>h_c$ (we will discuss the critical case, $h=h_c$, below). To that end, consider the magnetic loops along the two columns of attaching links
\begin{equation}\label{Wmattach}
W_m^{(1)}:=\prod_yX_{(1,y)\hat x}~,\ \ \ W_m^{(N_x-1)}:=\prod_yX_{(N_x-1,y)\hat x}~.
\end{equation}
Both are representatives of $W_{m,B}$, and both anticommute with $W_{e,B}=\sigma$. Among the terms in \eqref{HTChdefk}, they fail to commute only with the $h'$ and $\kappa$ terms. At $h'=\kappa=0$, they are therefore exact symmetries, and the two $\sigma$ sectors are degenerate. The $\kappa$ term contains one $Z$ on each column of attaching links, so it anticommutes with each loop but commutes with their product, $W_m^{(1)}W_m^{(N_x-1)}=\prod_{r\in{\rm cyl}}A_r$.  This product acts on the cylinder spins as the $\mathbb{Z}_2$ symmetry of the TFIM on the cylinder, $\prod_{r\in{\rm cyl}}X_r$, and only $h'$ breaks it explicitly.

For $h>h_c$, the cylinder orders. Therefore, at $h'=0$, the symmetry generated by $W_m^{(1)}W_m^{(N_x-1)}$ is spontaneously broken, and each $\sigma$ sector in the ground state subspace contributes two states. For $\kappa=0$, both $\sigma$ sectors are degenerate, and each defect entry in the last column of Table~\ref{proliferationLattice} is multiplied by four. For $\kappa\ne0$, an antiferromagnetic closing bond costs a domain wall of energy $\propto N_y$, so only $\sigma={\rm sign}(\kappa)\,w_S$ (with $w_S$ dropped in case {\bf(B)}) remains in the ground state subspace, and the counts are doubled instead. We collect our results in Table~\ref{tab:hprime}.\footnote{At $h=h_c$ and $\kappa=0$, setting $h'=0$ places the two faces of the critical cylinder at the ordinary/free boundary fixed point (rather than the normal/pinned fixed point we discussed previously). The symmetry generated by the operators in \eqref{Wmattach} remains, so $\Delta E(h_c)=0$ (i.e., there is no Casimir splitting of the type we saw in \eqref{Casimir}). Since the boundary field is relevant at the ordinary fixed point, any $h'\ne0$ leads to the restoration of the normal fixed point.

By the argument around \eqref{stoq}, for $\kappa\ne0$ (still taking $h'=0$), the sector $\sigma={\rm sign}(\kappa)\,w_S$ is never higher in energy. However, the size of the splitting depends on $|\kappa|$. For $|\kappa|<h_c$, the $\kappa$ term couples the boundary spins of the two faces, which each have dimension greater than one at the ordinary fixed point, so the coupling is irrelevant \cite{Krishnan:2023cff}. Therefore, the splitting is parametrically smaller than \eqref{Casimir}. At $|\kappa|=h_c$, the closing bond equals a bulk bond, and the cylinder becomes a uniform critical Ising torus, periodic or antiperiodic in $x$. For $|\kappa|>h_c$, the wall orders on its own \cite{Krishnan:2023cff}. In these last two cases, the splitting is again of the Casimir form $\propto N_y/N_x^2$.}
\begin{table}[h]
\centering
\setlength{\tabcolsep}{5pt}
\begin{tabular}{c|c|c|c|c|c|c|c}
& & & Toric code & Paramagnet & \multicolumn{3}{c}{Proliferated ($h>h_c$), $(h',\kappa)=$} \\
Defect & Rungs? & $\lambda$ & ($h<h_c$) & (gauging) & $(h,0)$ & $(0,0)$ & $(0,\kappa\ne0)$ \\
\hline
no defect & -- & -- & 4 & 1 & 1 & -- & -- \\
$\CS_e$ & yes & $\lambda\neq0$ & 2 & 2 & 1 & 4 & 2 \\
$2\CS_e$ & yes & $\lambda=0$ & 4 & 4 & 2 & 8 & 4 \\
$\CS_e$ & no & -- & 2 & 4 & 1 & 4 & 2 \\
\end{tabular}
\caption{Ground-state degeneracies on the torus, up to splittings that vanish in the thermodynamic limit. The first three columns of degeneracies are those of Table~\ref{proliferationLattice}, whose proliferated column has $(h',\kappa)=(h,0)$. For $h<h_c$, the counts do not depend on $h'$ or $\kappa$ as long as $|\kappa|$ is not too large (see footnote~\ref{largekh}).}
\label{tab:hprime}
\end{table}

Although $h'=0$ is protected by a symmetry, it is still fine-tuned. Indeed, the $h'$ terms are odd under $W_m^{(1)}W_m^{(N_x-1)}=\prod_{r\in{\rm cyl}}A_r$. However, this operator does not generate a symmetry of the proliferated phase. Instead, it is the restriction to the cylinder of the dual $\mathbb{Z}_2^{(0)}$, which the gauged ferromagnet does not have. In particular, without the defect, the product of all $A_r$ on the torus is the identity. To see what a small $h'\ne0$ does, set $\kappa=0$ and consider its effect on the four ordered states. In the sector with $\sigma=+1$, the two boundary fields in \eqref{Hcylk} are parallel, so they lower the energy of one ordered state and raise that of the other, each by an amount proportional to $|h'|N_y$. In the sector $\sigma=-1$, the fields are antiparallel, and their effects cancel to leading order. The unique ground state (which has $\sigma=+1$) is therefore separated from the other three by an energy of order $|h'|N_y$. These energies are linear in $h'$ and cross at $h'=0$, so, as for a ferromagnet at zero longitudinal field, $h'=0$ is a level crossing. The coupling $\kappa$, on the other hand, preserves $\prod_{r\in{\rm cyl}}A_r$, so once this symmetry is imposed, $\kappa\ne0$ is generic. Setting $\kappa=0$ as well requires each loop in \eqref{Wmattach} to be a symmetry on its own, even though the deformation breaks magnetic loops everywhere else in the bulk.

Where do the extra states live? Recall that, at $h'=0$, the attaching links are undeformed. For $h>h_c$, each column of attaching links is therefore a thin slab of toric code between an $e$-condensing face and the proliferated bulk. This is an example of the two-edge geometry discussed in \cite{Long:2023rst}, in which short strings of the proliferated anyon across the slab (in our case controlled by the $h'$ coupling) act as a symmetry-breaking field. A slab of toric code between two $e$-condensed boundaries has $\braket{\p_e|\p_e}_{T^2}=2$ states. Moreover, since $\CS_e=\ket{\p_e}\bra{\p_e}$, the two slabs together realize the SymTFT sandwich of Sec.~\ref{subsec:Z2acrossgauging}, with $\bra{\p_e}\CS_e\ket{\p_e}_{T^2}=\braket{\p_e|\p_e}_{T^2}^2=4$. The extra states can therefore be thought of as carried by the undeformed links. Indeed, without any defect, switching off the deformation on the same two columns of links gives two slabs of toric code separated by proliferated regions, and hence four ground states for sufficiently large $h$ (a single such column corresponds to the insulating defect of \cite{Verresen:2022mcr}, where its two ground states are related to the topological degeneracy of a \lq\lq sliver" of toric code).\footnote{The strip between the two columns is only two sites wide, so $e$ proliferates in it only above the critical coupling of an Ising ladder (this critical coupling exceeds $h_c$). Below this coupling, the strip and the two columns form a single slab, and there are two ground states.} By contrast, if the links at $x=0,1$ are also left undeformed, the two slabs merge into a single slab sandwiched between proliferated regions, and there are only two ground states. In this sense, each separate slab of undeformed links is a UV ancestor of the trivial surface of the toric code, and its proliferated image is the trivial surface dressed by $\mathbb{C}[\bZ_2]$ (see \eqref{eq:s3-keyclaim} and \eqref{eq:s3-GammaZ2}).

Let us now make contact with the discussion of $\CS_e$ in Secs.~\ref{subsec:Z2acrossgauging} and \ref{subsec:s3-counts} in order to complete our answer to the first set of questions posed at the beginning of this section. To that end, recall that $\bra{\p_e}\CS_e\ket{\p_e}_\Sigma$ is the partition function on $\Sigma$ of the $1+1$d TQFT with Frobenius algebra $\mathbb{C}[\bZ_2^2]$. In particular, $\bra{\p_e}\CS_e\ket{\p_e}_{T^2}=4$ counts its vacua (i.e., the primitive idempotents $e_{pq}$), which we identify with the four states at $h'=\kappa=0$. On the lattice, these states are labelled by the signs of the electric strings across the two thin slabs, $Z_{(N_x-1,y)\hat x}=Z_{(N_x-1,y)}\tau_0$ and $Z_{(1,y)\hat x}=\tau_1Z_{(2,y)}$. These strings play the role of the face spins, $Z_0$ and $Z_1$ of \eqref{topoOps}, and their product corresponds to $\sigma=W_{e,B}$, in agreement with \eqref{eMap}. The loops in \eqref{Wmattach} then act on these labels: $W_m^{(N_x-1)}$ flips the string across the slab next to $x=0$, and $W_m^{(1)}$ flips the one next to $x=1$. These operators are therefore the lattice versions of the lines, $\Phi(1,0)$ and $\Phi(0,1)$ of Sec.~\ref{subsec:s3-main}, that descend from the magnetic lines on the two sides of the surface. The lines $\Phi(\tau,\tau')$ act as $(-1)^{\tau\alpha+\tau'\beta}$ on $\ket{\phi_{\alpha\beta}}$, and therefore as $e_{pq}\to e_{p+\tau,q+\tau'}$ on the idempotents (see the description around \eqref{eq:s3-twistedresult} and in Table~\ref{tab:s3-dictionary}). Together, they generate a $\bZ_2\times\bZ_2$ 0-form symmetry of the defect TQFT, with one factor for each face.

The couplings on the defect specify which subgroup, $G\le\mathbb{Z}_2\times\mathbb{Z}_2$, of the symmetry remains. In the ordered phase, this subgroup is broken spontaneously, and in each $w_S$ block, the ground states (or idempotents) are organized into a single orbit of $G$.\footnote{More precisely, in the situation described by \eqref{HTChdefk}, the ground states form a single orbit of the larger group generated by $G$ and the reflection that exchanges the two faces, $e_{pq}\to e_{qp}$. Due to the fact that $h'$ is the same on each attaching column, this reflection is a symmetry of \eqref{HTChdefk} (however, it is not an element of the $\bZ_2\times\bZ_2$ generated by $W_m^{(1)}$ and $W_m^{(N_x-1)}$). For example, for $\kappa w_S<0$ and sufficiently small $h'\ne0$, the ground states are $e_{01}$ and $e_{10}$, even though $G\cong1$. Unequal couplings on the two attaching columns break the reflection and lift this degeneracy. At the transition between this regime and the regime with a single ground state, $e_{00}$ (for $h'>0$) or $e_{11}$ (for $h'<0$), two orbits are degenerate, and the ground space is $T_{11}$ or $T_{00}$.\label{fn:reflection}} At $h'=\kappa=0$, $G=\bZ_2\times\bZ_2$, and all four idempotents survive. As a defect in the trivial TQFT, this image of $\CS_e$ agrees with the paramagnetic one in case {\bf(B)} (see $\sum_{p,q}e_{pq}$ in \eqref{latticeidem}), even though the two bulk phases differ as theories with symmetry. For $h'=0$ and $\kappa\ne0$, only the diagonal $\mathbb{Z}_2$ symmetry corresponding to $\Phi(1,1)=\prod_{r\in{\rm cyl}}A_r$ remains.\footnote{This is the symmetry generated by the lines $\Phi(\tau,\tau)$ of Sec.~\ref{subsec:s3-main}. For these lines, the selection rule in \eqref{eq:s3-twistedresult} reduces to $\delta_{\tau,0}$, which reflects the spontaneous breaking of this symmetry.} The $\kappa$ term then keeps $e_{00}+e_{11}$ for $\kappa w_S>0$ and $e_{01}+e_{10}$ for $\kappa w_S<0$. For $\kappa>0$, we reproduce \eqref{latticeidem} in case {\bf(A)}, including $\lambda=0$ (where the two values of $w_S$ combine into $\sum_{p,q}e_{pq}$). In particular, in the proliferated phase, the lattice realization of $\CS_e^{\rm cond}$ at $(h',\kappa)=(0,h)$ flows to $\Delta_{{\rm sign}(\lambda)}$ in case {\bf(A)} with $\lambda\ne0$ (this statement follows from the fact that $w_S={\rm sign}(\lambda)$) and to $\Delta_+$ in case {\bf(B)}. These are the images under 1-form symmetry gauging when the mesh crosses the surface (with a sign at each crossing in the case of $\Delta_-$; see Table~\ref{tab:Sejunctions}). In case {\bf(A)}, this is also the result of the lattice gauging of Sec.~\ref{sec:condense}. In case {\bf(B)}, by contrast, the lattice gauging prescription allows the mesh to end on each face separately and gives $\hat\Gamma$. Finally, for $h'\ne0$ and $\kappa=0$, none of the $\bZ_2\times\bZ_2$ symmetry remains, and the boundary fields select a single primitive idempotent in each $w_S$ block, giving the counts of Table~\ref{proliferationLattice}.\footnote{In the continuum language of Sec.~\ref{sec:transitionfieldtheory}, setting $h'=0$ corresponds to decoupling the matter from the two faces, for example by imposing $\phi=0$ on each side of $\Sigma$, which leaves a slab of $D(\bZ_2)$ on each side of the defect. Similarly, $\kappa$ corresponds to the gauge-invariant coupling $\bar\phi_\ell\,e^{i\pi\int a}\,\phi_r$ across $\Sigma$, which favors a particular holonomy of $a$ across the defect.}

We can now answer the second set of questions posed above and state precisely how $\CS_e$ distinguishes proliferation from gauging. In the proliferated phase, the image of $\CS_e$ is controlled by $G$, the subgroup of the defect symmetry generated by \eqref{Wmattach} that survives (we should also include the reflection described in footnote~\ref{fn:reflection}). Generic couplings ($h'\ne0$) lead to $G\cong1$. On the other hand, the paramagnet degeneracies described in Table~\ref{proliferationLattice} do not require tuning, because the symmetries that protect them are guaranteed by the 1-form symmetry gauging procedure we have implemented. To see this, consider gauging $\mathbb{Z}_2^{(1)}$ in the deformed defect Hamiltonians \eqref{HTChdefk} for $h<h_c$, using the same procedure as in Sec.~\ref{sec:condense} for the case that $h=h'=\kappa=0$. The local $\mathbb{Z}_2^{(1)}$-symmetric operators of the toric code are generated by $A_r$ and $Z_\ell$, and gauging maps these to $X_r$ and $Z_rZ_{r'}$ respectively (see \eqref{VXAV} and \eqref{VZV}). Therefore, the gauged Hamiltonian commutes with $U$ for any choice of couplings. For example, the $h'$ terms in \eqref{HTChdefk} become Ising bonds between the face spins and the bulk spins, $Z_{(1,y)}Z_{(2,y)}$ and $Z_{(N_x-1,y)}Z_{(0,y)}$, rather than boundary fields, and so they cannot select between ground states related by $U$. In other words, in the paramagnet, the diagonal flip of the two face spins, $e_{pq}\to e_{p+1,q+1}$, is implemented by the exact symmetry $U$, and no local $\mathbb{Z}_2^{(1)}$-symmetric deformation of the toric-code defect can break it explicitly.\footnote{Such a deformation can still lift the degeneracy (e.g., by restoring $U$ on the defect). Indeed, sufficiently large star terms on the defect columns become transverse fields that disorder the ferromagnetic columns of the paramagnet. However, the UV defect then no longer flows to $\CS_e$ at long distances.} In the proliferated phase, by contrast, the same flip is implemented by $\prod_{r\in{\rm cyl}}A_r$, which is a symmetry only for $h'=0$.

In case {\bf(A)}, the 1-form Gauss' law \eqref{Gauss1form} also sets $W_{e,B}W_{e,S}=\sigma w_S=1$ in the untwisted sector, so the two faces are locked without a $\kappa$ term. Each value of $w_S$ then comes with a single orbit of the diagonal symmetry, and $\lambda$ selects $w_S$. In case {\bf(B)}, there are no rung qubits, so every local $\mathbb{Z}_2^{(1)}$-symmetric term of the toric code that couples the two faces maps to a term that also involves bulk spins (the rung term, $Z_{(0,y)}Z_{(1,y)}$, is the image of the non-local operator $W_{e,B}$). An example is given by the TFIM image, $Z_{(N_x-1,y)}Z_{(0,y)}Z_{(1,y)}Z_{(2,y)}$, of the case {\bf(B)} $\kappa$ string in \eqref{HTChdefk}. Such terms can distinguish the ground states only through correlations that propagate across the bulk from one face to the other. The resulting splitting between the sectors $Z_0Z_1=\pm1$ vanishes at $h=0$, and for $0<h<h_c$ it is exponentially small in the cylinder width (it is the analog of \eqref{DeltaE} with $Z_0Z_1$ in place of $\sigma$). Therefore, all four idempotents survive.

On the other hand, in the proliferated phase, the same terms select idempotents because the bulk is ordered. The proliferated phase reproduces a paramagnet image only when the defect preserves a symmetry that relates the idempotents of that image. Within the family \eqref{HTChdefk}, this happens for $h'=0$, with $\kappa\ne0$ in case {\bf(A)} and $\kappa=0$ in case {\bf(B)} (the idempotents themselves then agree in case {\bf(B)}, and they agree in case {\bf(A)} if $\kappa>0$). For $\Delta_-$, it also happens in the reflection-protected regime of footnote~\ref{fn:reflection}. Nothing in the proliferated phase enforces these symmetries.\footnote{The same logic still applies when we modify the gauging prescription at the faces as in footnote~\ref{fn:otherjunctions}. Indeed, the proliferated phase reproduces one of the eleven subgroup junctions of Table~\ref{tab:Sejunctions} when the idempotents of that junction form an orbit of the symmetry preserved by the defect. The couplings that break the remaining symmetry then select the orbit (more concretely, the sign of $\kappa w_S$ selects between $\Delta_+$ and $\Delta_-$, and the sign of a boundary field selects the corresponding face spin). The junctions $T_{pq}$ are not single orbits and are therefore not governed by this rule.} More generally, since the proliferated bulk has a unique gapped ground state, any additional ground states on the defect must either be protected by a symmetry that is exact on the defect or be fine-tuned.\footnote{The vacua of a $1+1$d TQFT are distinguished by topological local operators (in our case, the $\phi_{\alpha\beta}$) \cite{Moore:2006dw}. When added to the defect Hamiltonian, these operators lift the ground state degeneracy. The corresponding statement for gapped spin chains with matrix product ground states appears in \cite{Schuch:2011niz}.} We therefore expect the proliferated-phase counts of Table~\ref{proliferationLattice} to be the generic ones beyond this family as well. The image of $\CS_e$ thus distinguishes proliferation from gauging for generic UV realizations of $\CS_e$. The two agree only when the defect preserves a symmetry that organizes the idempotents arising under gauging into a single orbit. In summary, proliferation and gauging lead to the same bulk TQFT in this case \cite{Cheng:2026qax} with generally different defects.

Next, using our continuum analysis, we arrive at the same conclusion in Sec.~\ref{subsec:Qsurfaces} (recall that the lattice and continuum results were summarized side-by-side in Table~\ref{Dictionary}).

\newsec{The proliferation transition in the continuum}\label{sec:transitionfieldtheory}
In the previous section we worked on the lattice and studied the proliferation transition of the deformed toric code. We now study the same physics in the continuum and note various connections along the way. In particular, we give a continuum derivation of the single $\CS_e$ cases in Table~\ref{tab:hprime} (the case involving $2\CS_e$ follows from summing over the two values of the holonomy, $w_S$, in footnote~\ref{fn:caseA}).

\subsection{The transition field theory}\label{subsec:Qmodel}
The authors of \cite{Cheng:2026qax,Cheng:2026dxn} (see also \cite{Cordova:2025eim,Schafer-Nameki:2026hgx,Cheng:2026hgu,Gai:2026vgz}) constructed a general class of effective \lq\lq proliferation" transition field theories capturing the behavior we wish to examine. We are particularly interested in the case in which the deep IR of one phase is described by a TQFT, $\CT$, and the deep IR of the other is described by $\CT$'s 1-form gauging, $\CT_{\CB}$. As we have seen in Sec.~\ref{sec:proliferation}, the relation between proliferation and gauging is more subtle when one includes surfaces.

In what follows we specialize to the case of a non-anomalous $\bZ_2^{(1)}$ symmetry. Then, the relevant phase diagram is captured by a QFT, $\CQ$, with partition function
\begin{equation}\label{eq:Qgeneral}
    \CZ_\CQ(M,g) \propto \sum_{a\in H^1(M;\bZ_2)}\,\sum_{b \in H^2(M;\bZ_2)} \CZ_{\CT}(M;b)\,\exp \bigg(i\pi \int_{M} a\cup b\bigg)\, \CZ_\text{matter}(M,g;a)~,
\end{equation}
where $g$ is the metric, and $\CZ_\CT(M;b)$ is the partition function of $\CT$ with the $\bZ_2^{(1)}$ generator inserted along the 1-cycle Poincar\'e dual to $b$. The matter theory consists of a dynamical complex scalar, $\phi$, charged under a $\bZ_2^{(0)}$ symmetry acting as $\phi \to-\phi$. Specifically, $a$ defines a principal $\bZ_2$-bundle over $M$ up to isomorphism, and $\phi$ is a section of the associated complex line bundle. More explicitly, on an open cover, $\{P_i\}$, of $M$, $\phi$ is given by local functions, $\phi_i$, glued together via $\phi_i=(-1)^{a_{ij}}\phi_j$ on the intersection, $P_i\cap P_j$ ($a_{ij}\in\bZ_2$ is the value of a representative of $a$ on the intersection). This perspective will be useful in the Higgs phase below, where the $P_i$ play the role of lattice sites and the overlaps play the role of lattice links. Note that the action itself is the integral over $M$ of a globally defined density,
\begin{align}\label{eq:Qaction}
   S(a,\phi) = \int_{M} \bigg[\frac{1}{2}\text{d}\bar{\phi}\wedge \star\, \text{d}\phi + \star\Big(\frac{1}{2}\mu^2 |\phi|^2 + \frac{1}{4}u\, |\phi|^4 + \frac{1}{4}\big(\nu^2 \phi^2 + \nu^2\bar{\phi}^2\big)\Big) \bigg]~,
\end{align}
where $u>0$, and we have used a phase rotation of $\phi$ to make $\nu$ real (this latter term breaks the $U(1)$ symmetry to $\mathbb{Z}_2$ and ensures that there is no genuine Goldstone boson in the Higgs phase). The integrand is invariant under $\phi\to-\phi$ and is therefore globally defined ($a$ only enters through the gluing conditions on $\phi$).

Let us now specialize to the simplest example of such a transition theory and take $\CT=D(\bZ_2)$, $\CB=1\oplus e$, and let $e$ be the proliferating anyon in the sense of \cite{Cheng:2026qax,Cheng:2026dxn}. Since we have $D(\bZ_2)(M;b) \propto \sum_{a' \in H^1(M;\bZ_2)} \mathfrak{spt}^0_{\bZ_2}(M;a')\, e^{i\pi \int_M a'\cup b} $, we can do the sum over $b$ to set $a=a'$ and find
\begin{equation}\label{eq:Qdef}
    \CZ_\CQ(M,g) \propto \sum_{a\in H^1(M;\bZ_2)}\mathfrak{spt}_{\bZ_2}^0 (M;a) \cdot \CZ_\text{matter}(M,g;a)~.
\end{equation}
One upshot of this gauging is that the bundle specified by $a$ gives rise to twisted periodicities for $\phi$ around cycles in spacetime.\footnote{For example, on a circle with $\oint a=1$, the principal bundle is the connected double cover of the circle, and $\phi$ is antiperiodic.} In what follows, we pick local gauges on our cover of $M$ with transition functions controlled by $a$ (i.e., we think of $\phi$ as a local function, $\phi:P_i \to \mathbb{C}$, transforming as $\phi \to -\phi$ under gauge transformations).

Let us now discuss some of the operator content of the above theory. At the level of gauge-invariant local operators, we have sums of monomials in $\phi$ and $\bar{\phi}$ (and their derivatives) of even total degree. There are also open line operators, $\bar{\phi}\,e^{i\pi\int a}\,\phi$, with the scalars at the endpoints (they are invariant under simultaneous sign flips of $\phi$ on each open set and corresponding shifts of $a$ by an exact cochain). We can also construct 't Hooft loops, $W_m(\gamma)$, on closed curves. These operators source the gauge field and are non-topological due to the presence of charged matter.\footnote{To define a 't Hooft operator, we remove a tubular neighborhood of $\gamma$ and impose $\oint a=1$ around its meridian.} We will see that $W_m(\gamma)$ flows to the magnetic topological line as an emergent 1-form symmetry in the $\mu^2>0$ phase (it is confined in the Higgs phase).

The phase transition is controlled by the mass of the scalar, $\mu^2$, via a Higgs mechanism \cite{Fradkin:1978th}. When $\mu^2\gg\nu^2,u^2$ (which we will somewhat abusively abbreviate as $\mu^2\gg0$), the scalar can be integrated out to give an IR EFT described by $\CT$. On the other hand, for $-\mu^2\gg\nu^2,u^2$ (which we abbreviate as $\mu^2\ll0$), we have a Higgs phase involving a gauged sine-Gordon model for the angular mode, $\theta$, of $\phi$. Due to the presence of kinks in the saddle-point contributions, non-trivial holonomies for $a$ are exponentially suppressed at long distances, and the deep IR is trivially gapped. The quadratic part of the potential is $\frac12(\mu^2+\nu^2)({\rm Re}\,\phi)^2+\frac12(\mu^2-\nu^2)({\rm Im}\,\phi)^2$. Therefore, at tree level, the transition is at $\mu^2=\nu^2$, where the real field ${\rm Im}\,\phi$ becomes massless, while ${\rm Re}\,\phi$ remains massive (both become massless if $\nu=0$, and the local transition is in the XY universality class \cite{Cheng:2026qax}). Locally, this is the Ising transition, in which ${\rm Im}\,\phi$ condenses (globally, $\phi\to-\phi$ is gauged, and there is no local order parameter \cite{Cheng:2026qax}). The result is a continuum description of the Ising$^*$ transition discussed in Sec.~\ref{sec:proliferation}, with $\mu^2-\mu_c^2\leftrightarrow h_c-h$ near the transition (and $\mu_c^2=\nu^2$ at tree level). In that language, the $\mu^2>0$ phase (more precisely, $\mu^2>\mu_c^2$) corresponds to the toric code, and the Higgs phase is the gauged ferromagnet.

\subsection{Phases of the theory}\label{subsec:Qphases}
Let us begin by studying the bulk phases of our theory.

\subsubsection*{$\mu^2>0$ phase}
When $\mu^2$ is positive and parametrically large compared to the other terms in the potential, the scalar is weakly coupled (interactions are parametrically suppressed by $u/\mu$ and $\nu^2/\mu^2$). The matter action, \eqref{eq:Qaction}, is then strictly convex in $\phi$, and so its only saddle point is $\phi=0$. As a result, the saddle-point action is independent of $a$. Moreover, since $\phi$ is massive, its correlation functions are exponentially suppressed at long distances, and the fluctuations around the saddle only depend on $a$ through terms that are exponentially small in the lengths of the cycles of $M$. In this sense, the scalar can be freely integrated out, and $\CZ_\text{matter}(M,g;a)$ becomes independent of $a$. Therefore, the sum over $a$ in \eqref{eq:Qdef} becomes \eqref{eq:DZ2closed} (with $\omega=0$). We conclude that our theory $\CQ$ flows as follows
\begin{align}\label{eq:QCoulomb}
    \CQ \xrightarrow{\ \mu^2 \gg 0\ } D(\bZ_2)~,
\end{align}
to a gapped phase with $D(\bZ_2)$ anyons.

\subsubsection*{Higgs phase}
Let us now consider $\mu^2$ negative, with $|\mu^2|\gg\nu^2, u^2$, and go deep into the Higgs phase. Writing $\phi=|\phi|\,e^{i\theta}$ on each open set, the potential is minimized at $\theta=\pm\frac\pi2$ mod $2\pi$ and $|\phi|=F:=\sqrt{(\nu^2-\mu^2)/u}$ (i.e., at $\phi=\pm iF$). The two minima are exchanged by the gauge transformation $\phi\to-\phi$ and therefore describe a single Higgs vacuum. By contrast, a kink across which $\theta$ rotates from $\frac\pi2$ to $-\frac{\pi}2$ costs action (such a kink must arise if there is a non-trivial holonomy of $a$ around a cycle). In terms of the radial mode, $|\phi|$, and the angular mode, $\theta$, the Lagrangian becomes
\begin{align}\label{eq:Qradial}
\begin{split}
    \CL_\text{matter}(|\phi|,\theta) &= \frac{1}{2}\text{d}|\phi|\wedge\star\, \text{d}|\phi| + \frac{1}{2}|\phi|^2\, \text{d}\theta \wedge \star\, \text{d}\theta \\
    &\quad+ \frac{1}{2}\star |\phi|^2\Big(\mu^2 +\frac{1}{2}u\,|\phi|^2 + \nu^2 \cos(2\theta)\Big)~.
\end{split}
\end{align}
Expanding to quadratic order, we see the radial and angular modes have masses $m_{\rm rad}^2=2(\nu^2-\mu^2)$ and $m_\theta^2=2\nu^2$ respectively. The radial mode is much heavier than the angular mode (recall $|\mu^2|\gg\nu^2$), and we can safely integrate it out first. Moreover, since $|\mu^2|\gg u^2$, the radial mode is weakly coupled, and, to leading order, integrating it out sets $|\phi|=F$ (with corrections parametrically small in $u/|\mu|$ and $\nu^2/|\mu^2|$). Going to long distances by rescaling $g\to \zeta^2 g$, we arrive at the following effective theory for $\theta$ (up to a shift by a constant)
\begin{align}\label{eq:QsineGordon}
    \CL_\text{eff} = \frac{F^2\zeta}{2}\text{d}\theta \wedge \star\, \text{d}\theta + \star\, \frac{\zeta^3 F^2 \nu^2}{2} \cos(2\theta)~.
\end{align}
In \eqref{eq:QsineGordon}, we have made the dependence on $\zeta$ explicit (note that Hodge star is taken with respect to the original $g$). We also see that, as discussed above, the explicit $U(1)$-breaking coupling, $\nu$, gaps the Goldstone mode.

More precisely, \eqref{eq:QsineGordon} is the action for $\theta$ modes of momentum up to $\zeta\Lambda$ (as measured using $g$), where $\Lambda\lesssim m_{\rm rad}$ is the cutoff of the effective description in terms of $\theta$ alone. To obtain the effective action with the same cutoff, $\Lambda$, we integrate out the shell $\Lambda<|k|<\zeta\Lambda$. To leading order in the potential, this maneuver replaces $\cos(2\theta)\to e^{-2\langle\theta^2\rangle_{\rm shell}}\cos(2\theta)$, with $\langle\theta^2\rangle_{\rm shell}=\frac{1}{F^2\zeta}\int_{\Lambda<|k|<\zeta\Lambda}\frac{\text{d}^3k}{(2\pi)^3}\frac{1}{k^2}=\frac{\Lambda}{2\pi^2F^2}\big(1-\zeta^{-1}\big)$, and does not affect the coefficient of the kinetic term. It is convenient to absorb all our dependence on $\zeta$ into running couplings
\begin{equation}\label{eq:Qnurun}
F(\zeta)^2:=\zeta F^2~,\qquad \nu(\zeta):=\zeta\,\nu\,\exp\Big(-\frac{\Lambda}{2\pi^2F^2}\big(1-\zeta^{-1}\big)\Big)~,
\end{equation}
so that the effective theory with cutoff $\Lambda$ is
\begin{equation}\label{eq:QsineGordonrun}
\CL_\text{eff}=\frac{F(\zeta)^2}{2}\Big[\text{d}\theta\wedge\star\,\text{d}\theta+\star\,\nu(\zeta)^2\cos(2\theta)\Big]~,
\end{equation}
with $F(1)=F$ and $\nu(1)=\nu$. Classically, each coupling carries one power of $\zeta$ per unit of mass dimension, as dimensional analysis requires. Note that the only quantum effect at this order is the exponential factor in $\nu(\zeta)$. This factor is close to one for all $\zeta$ in our limit since $\Lambda/F^2\lesssim m_{\rm rad}/F^2\sim u/|\mu|\ll1$.\footnote{Quantum corrections to $F^2$ from loops of the radial mode and from higher orders in the potential are suppressed by  $u/|\mu|$ and $(\nu/F^2)^2$, respectively. Moreover, they do not change the powers of $\zeta$ in \eqref{eq:Qnurun}.} Therefore, $\nu(\zeta)$'s growth in the IR is indeed classical.

We end up with a sine-Gordon model, but with $\theta$ subject to the gluing conditions imposed by $a$ (between neighboring open sets, it can jump by $\pi$). Since $\CL_\text{eff}$ is invariant under $\theta\to\theta+\pi$, the effective action, $S_\text{eff}[\theta]=\int_M\CL_\text{eff}$, is nevertheless globally defined. Before solving for the saddle points, let us briefly discuss the reason they control the path integral. To that end, working in terms of the metric, $\nu(\zeta)^2g$, that measures lengths in units of $\nu(\zeta)^{-1}$, \eqref{eq:QsineGordonrun} becomes $\frac{F^2(\zeta)}{\nu(\zeta)}\big[\frac12\text{d}\theta\wedge\star\,\text{d}\theta+\star\,\frac12\cos(2\theta)\big]$. Therefore, $F^2(\zeta)/\nu(\zeta)$ plays the role of $1/\hbar$. By \eqref{eq:Qnurun}, the classical powers of $\zeta$ cancel in this ratio, and $F^2(\zeta)/\nu(\zeta)\ge F^2/\nu=(\nu^2-\mu^2)/u\nu\gg1$ in our regime. As a result, we are in the semi-classical limit for every $\zeta$. When we also take the long-distance limit, $\zeta\to\infty$, we make $\nu(\zeta)$ large. Moreover, we will argue that this limit leads to thin walls with large action.

Let us now discuss the saddle points of $S_\text{eff}$. They are solutions of the Euler-Lagrange equation
\begin{align}\label{eq:QEL}
    \nabla^2 \theta + \nu(\zeta)^2\sin(2\theta)=0~,
\end{align}
where $\nabla^2$ is the Laplacian with respect to $g$. This equation should be solved over each open set and glued according to $a\in Z^1(M;\bZ_2)$. Proceeding explicitly in this way is more complicated in general, but the problem simplifies in the long-distance limit. Indeed, away from the extrema of the potential, the second term in \eqref{eq:QEL} is of order $\nu(\zeta)^2$, and so $\theta$ can only deviate from an extremum over distances of order $\nu(\zeta)^{-1}$. Since sitting at a maximum costs an action proportional to the volume, as $\zeta\to\infty$ the least-action solutions become piecewise constant. More precisely, $\theta$ sits at a minimum, $\pm\frac\pi2$ mod $2\pi$, in each region of $M$, and regions with different values are separated by thin walls (i.e., kinks) across which $\theta$ changes by $\pi$. As discussed above, in the presence of non-trivial holonomies of $a$, such kinks must arise. Indeed, around a cycle with $\oint a=1$, the scalar is antiperiodic, so $\theta$ must wind by $\pi$ and cross a kink. As a result, using the semi-classical argument we have described above, we see that 
\begin{align}\label{eq:Qsemiclassical}
    \CZ_\CQ \to \sum_a\, \mathfrak{spt}^0_{\bZ_2}(M;a)\, e^{-S^*[a]}~,
\end{align}
where $S^*[a]$ is the action of the least-action saddle point with the gluing specified by $a$.

Away from walls, the derivative term is unimportant, and the action is minimized by $\theta=\pm\frac{\pi}{2}$. On the other hand, consider a wall at $z=z_0$, where $z$ is the transverse coordinate. To leading order at large $\zeta$, the curvature of the wall and of $M$ can both be neglected, so $\theta$ only depends on $z$. Then, changing variables to $\hat z=\nu(\zeta)(z-z_0)$, we have $\p_{\hat z}^2 \theta + \sin(2\theta)=0$. Multiplying by $\p_{\hat z}\theta$ and integrating, we find
\begin{align}\label{eq:Qfirstintegral}
    \frac{1}{2}(\p_{\hat z} \theta)^2 - \frac{1}{2}\cos(2\theta)=\text{const}~.
\end{align}
In order to derive the constant on the right-hand side, note that as $\hat z\to \pm\infty $ (i.e., going far from the wall), $\theta$ approaches a constant value, $\theta=\pm\pi/2$. Regardless of which choice we make for $\theta$, we find the constant is equal to $\frac{1}{2}$. If we now use the trigonometric identity $\cos(2\theta)=2\cos^2(\theta)-1$, we can take the square root of the equation to find
\begin{align}\label{eq:Qkink}
    \p_{\hat z} \theta = \pm \sqrt2\cos(\theta)\quad\Rightarrow\quad \theta(z)=-\frac{\pi}{2}+2\arctan\Big(\exp \big(\pm \sqrt2\,\nu(\zeta)\,(z-z_0)\big)\Big)~.
\end{align}
This profile becomes a step function in the deep IR limit, $\zeta \to \infty$. 

Evaluating the action on this profile, we find that a wall has action per unit area (measured using $g$)
\begin{equation}
T_\text{wall}(\zeta)=2\sqrt2\,F(\zeta)^2\nu(\zeta)~,
\end{equation}
for every $\zeta$ (we have relative corrections at $\CO(\nu/F^2)$, as well as curvature corrections that vanish as $\zeta\to\infty$). Therefore, a sector with odd holonomy around a cycle is suppressed by $e^{-T_{\rm wall}(\zeta)\,{\rm Area}}$, where \lq\lq${\rm Area}$" is the area of the wall (again, measured using $g$). Equivalently, using the physical metric, $\zeta^2g$, the tension is $T_{\rm wall}(\zeta)/\zeta^2=2\sqrt2\,F^2\nu$, up to the exponential factor in \eqref{eq:Qnurun}, which is parametrically close to one, and is therefore essentially independent of $\zeta$. This wall is the continuum counterpart of the domain wall along a twist line in Sec.~\ref{sec:proliferation}. Moreover, this logic implies that the RG flow localizes onto configurations where
\begin{align}\label{eq:QHiggsIR}
    \theta=\frac\pi2+\pi s~,\qquad s \in C^0(M;\bZ_2)~,\qquad a=\delta s~.
\end{align}
In other words, $a$ is cohomologically trivial, and $\theta$ is constant on each open set. Any other configuration is exponentially suppressed due to the formation of walls. The open sets, $P_i$, therefore play the role of lattice sites, and their overlaps play the role of links (we have a $\bZ_2$ variable, $s_i$, on each site and $a$ on the links related as in \eqref{fluxfree} at trivial twist).\footnote{Physical quantities do not depend on the arbitrary choice of a cover.} The IR partition function is then
\begin{align}\label{eq:QHiggsZ}
    \CZ_\CQ(M,\zeta^2g) \to \sum_{a\in Z^1(M;\bZ_2)} \mathfrak{spt}_{\bZ_2}^0(M;a) \sum_{s \in C^0(M;\bZ_2)} \delta_{a,\delta s}~,
\end{align}
up to normalization. In particular, the gauge field is trivialized in the IR, since only $a=\delta s$, which is pure gauge, survives (any other $a$ requires walls). The sum is then a constant, and so the IR is a trivial TQFT (with no dual $\bZ_2^{(0)}$ symmetry, as we discuss below).

To see how the exponential suppression of holonomies can be reinterpreted as the proliferation of $e$ worldlines, expand the delta function as
\begin{align}\label{eq:Qproliferation}
    \delta_{a,\delta s} \propto \sum_{\gamma \in C_1(M;\bZ_2)}e^{i\pi \int_\gamma (a+\delta s)}~.
\end{align}
For neighboring open sets, $P_i$ and $P_j$, with connecting 1-chain $\gamma = [i,j]$, the exponential gives a factor
\begin{align}\label{eq:Qhop}
    e^{i\pi \int_{[i,j]} (a+\delta s)} = e^{i\pi (a_{ij} + s_i + s_j)} = F^{-2}\,\bar{\phi}_i\, e^{i\pi \int_{[i,j]}a}\, \phi_j~,
\end{align}
which is a short $e$ string. Here we used the IR values of the scalar fields, $\phi_i=iF(-1)^{s_i}$, which are frozen to constant values on each patch. In writing this expansion, we see that the dynamical gauge field is supplemented by the proliferation of $e$ strings, $F^{-2}\bar{\phi}_i\, e^{i\pi \int_{[i,j]}a}\, \phi_j$, across spacetime, and that this sum works to enforce $[a]=0$ in cohomology. This is therefore the continuum version of the lattice deformation in \eqref{HTCh}, where $Z_\ell$ is an open $e$ string of length one.

Note that, in the Higgs phase, $\CZ_\text{matter}(M,g;a)\to\delta_{[a],0}\propto\sum_{b\in H^2(M;\bZ_2)}e^{i\pi\int_M a\cup b}$ is formally the kernel of the 1-form gauging in \eqref{eq:1formgaugepartitionfunction}. Therefore, the IR partition functions of $\CQ$ on closed manifolds agree with those of $\CT_\CB$ at $\hat A=0$. However, this transition is not equivalent to gauging (this distinction has been noted by the authors of \cite{Cheng:2026qax,Cheng:2026dxn} as well). Indeed, the $\bZ_2^{(1)}$ symmetry generated by the Wilson lines is exact and unbroken in the Higgs phase, and there is no dual $\bZ_2^{(0)}$ symmetry: the surface bounded by the magnetic line is a wall with tension, rather than a topological surface (see Sec.~\ref{subsec:Qlines}), and the would-be generator of the dual symmetry is the identity operator (since it acts as a constant gauge transformation, $\phi\to-\phi$).\footnote{Note that the action \eqref{eq:Qaction} is also invariant under $\phi\to\bar\phi$. Up to a gauge transformation, this symmetry is $\phi\to-\bar\phi$, which only acts on the massive field ${\rm Re}\,\phi$. Moreover, it is broken by generic higher-order terms that have been neglected in writing \eqref{eq:Qaction}, it does not have a Sec.~\ref{sec:proliferation} lattice counterpart, and it does not constrain the defect couplings we discuss below in \eqref{eq:QSSigma} (every term there is invariant under $\phi\to-\bar\phi$). We also note that it is not the dual $\bZ_2^{(0)}$ symmetry (this statement follows from the fact that this symmetry is present before and after gauging $\CQ$'s $\bZ_2^{(1)}$ symmetry).}
The Higgs phase is therefore a continuum cousin of the gauged ferromagnet of Sec.~\ref{sec:proliferation}, not the SPT, $\mathfrak{spt}^0_{\bZ_2}$, discussed in Sec.~\ref{subsec:Z2gauging} (i.e., the trivial TQFT enriched by the dual $\bZ_2^{(0)}$). As a result, the images of surface defects in the Higgs phase are not fixed by the gauging analysis of Secs.~\ref{subsec:Z2acrossgauging} and \ref{sec:OrbIdempotent}. Instead, each one has an image that is determined by the couplings of the defect. By choosing these judiciously, we can make the image of a defect in the Higgs phase coincide with a given image obtained by gauging the electric $\bZ_2^{(1)}$ in the $\mu^2>0$ phase and flowing to the IR (see the analogous lattice discussion in Sec.~\ref{sec:prolifVgauging}).

\subsection{Line operators}\label{subsec:Qlines}
Now that we understand the bulk phase diagram, we move on to discuss the observables. We start our analysis with the line operators. Of these observables, the Wilson lines
  \begin{align}\label{eq:QWilson}
      W_e(\gamma)=e^{i\pi \oint_\gamma a}~,
  \end{align}
generate a $\bZ_2^{(1)}$ symmetry (compare with \eqref{Wegamma}) at all length scales. Indeed, it is clear that these lines are topological in the UV, since
  \begin{align}\label{eq:QWtop}
      \braket{W_e(\gamma+\p R)} = \braket{e^{i\pi \oint_\gamma a}\, e^{i \pi \oint_{\p R}a}} = \braket{W_e(\gamma)}~,
  \end{align}
where we have used the fact that $\oint_{\p R}a = \int_R \delta a =0 $ by Stokes' theorem (in this analysis, we assume no 't Hooft line pierces $R$). Since these lines furnish a symmetry in the UV, they give rise to topological lines in the two IR TQFTs as well.

We have seen that the phase behavior is summarized as follows
  \begin{align}\label{eq:Qmatterlimit}
      \lim_{\zeta \to \infty} \CZ_\text{matter}(M,\zeta^2 g;a) \propto \begin{cases}
          1~, & \mu^2 \gg 0~, \\
          \delta_{[a],0}~, & \mu^2 \ll 0~.
      \end{cases}
  \end{align}
Since the Wilson line depends only on the cohomology class of $a$, the above behavior fixes its RG map
  \begin{align}\label{eq:QWflow}
      W_e(\gamma) \xrightarrow{\ \text{RG}\ } \begin{cases}
    \eta_e(\gamma)~,& \mu^2 \gg 0~,
    \\
    1~,&\mu^2 \ll0~.
      \end{cases}
  \end{align}
In general, we expect a group homomorphism from UV to IR symmetry groups. In the $\mu^2>0$ phase, this homomorphism is the identity map $\bZ_2 \to \bZ_2$, while the Higgs phase exhibits the trivial map, $\bZ_2\to \bZ_1$. Clearly, the $\mu^2>0$ phase spontaneously breaks the higher form symmetry generated by the non-trivial Wilson line, since it acts non-trivially on the degenerate vacua (when $\gamma$ is taken to wrap a spatial 1-cycle). In the Higgs phase, $\phi$ condenses, so $W_e$ can end at no cost and acts trivially on the vacuum. The objects that $W_e$ detects, the 't Hooft lines, are confined (see below), and the symmetry is unbroken. Note that the Wilson lines become trivial via dynamics, not through a Gauss' law as in gauging (on the lattice, $W_e$ commutes with the deformation in \eqref{HTCh} for all $h$).

Next we discuss the 't Hooft line, $W_m(\gamma)$, that describes a magnetic flux for the discrete gauge field. This operator is defined by constructing a tubular neighborhood of $\gamma$, and then computing the path integral on its complement with boundary condition $\oint a =1$ around the meridian line on the tube that links $\gamma$ (in terms of cochains, this discussion amounts to $\delta a={\rm PD}(\gamma)$). The 't Hooft line is not topological in the UV due to the presence of charged $\phi$. Indeed, $\phi$ is antiperiodic around $\gamma$ and must vanish there (at a cost that depends on the length and shape of $\gamma$). To compute the long-distance limit of this operator, note that in the IR of the $\mu^2>0$ phase, the path integral localizes onto $\phi=0$, and this cost can be removed by a counterterm on the line. As a result, $W_m(\gamma)$ becomes topological. Moreover, it retains the property that it sources gauge fields, and so it is clearly the magnetic line of the $D(\bZ_2)$ TQFT.

On the other hand, in the Higgs phase, the IR enforces $a=\delta s$, while the line insertion leads to $\delta a={\rm PD}(\gamma)$. There are no solutions for $a\in C^1(M;\bZ_2)$ that satisfy these constraints, so the IR correlator vanishes. More precisely, $\theta$ must jump by $\pi$ across a wall bounded by $\gamma$, and this kink gives the area law $\braket{W_m(\gamma)}\sim e^{-T_\text{wall}(\zeta)\,{\rm Area}}$. We conclude
\begin{align}\label{eq:QTflow}
    W_m(\gamma) \xrightarrow{\ \text{RG}\ } \begin{cases}
        \eta_m(\gamma)~,& \mu^2 \gg0~,
        \\
        0~,& \mu^2 \ll 0~.
    \end{cases}
\end{align}
This discussion implies that $W_m(\gamma)$ flows to an accidental 1-form symmetry in the $\mu^2>0$ phase and is instead confined in the Higgs phase (this is the continuum version of the magnetic loop $W_{m,B}$ discussion in Sec.~\ref{sec:proliferation} for $h>h_c$).

\subsection{Surface operators}\label{subsec:Qsurfaces}
To make contact with the results of Secs.~\ref{subsec:Z2acrossgauging} and \ref{sec:proliferation}, we now consider the IR behavior of surface operators in $\CQ$. Our logic can roughly be summarized as follows: we identify a family of defects that flow to a given surface, $\CS$, in the $\mu^2>0$ phase (i.e., they are in the same universality class in this phase). Then, we argue that, in the Higgs phase, the universality class splits up into different IR surface defects, depending on the different interactions between the proliferated $e$ worldlines and the defect. In what follows, we mostly focus on the case $\CS=\CS_e$.

To find UV ancestors of an IR surface, it is useful to recall the matrix elements of the topological surfaces of $D(\bZ_2)$ in the basis of gauge fields, \eqref{eq:sixsurfacesgauge}. The reason this approach is helpful is that the IR gauge fields are not emergent (they are the same ones appearing in the UV description of $\CQ$ since integrating out the scalar cannot renormalize the discrete gauge field).  Ignoring the prefactors, we see that generally these surfaces drill out a thin slab around $\Sigma$ and connect the dynamical gauge fields on either side in different ways. For example, $\CS_e$ imposes Dirichlet boundary conditions on both sides, $\CS_m$ imposes Neumann boundary conditions on both sides, and so on. This observation suggests a way to construct UV defects, $\CD$, namely we cut $M$ along $\Sigma$ and impose the same boundary conditions on the UV gauge field. This construction does not fix the behavior of $\phi$ at $\Sigma$. Generically, we leave its boundary values on the two faces unconstrained and allow couplings localized on $\Sigma$. It is precisely this freedom that gives rise to different UV ancestors of the same IR surface.

As an example of the above discussion, consider
\begin{align}\label{eq:QDdef}
    \braket{\CD (\Sigma)} = \frac{1}{\CZ_\CQ} \sum_{a_\ell,a_r}\int [\text{D}\phi_\ell][\text{D}\phi_r]\;e^{-S[a_\ell,\phi_\ell] -S[a_r,\phi_r]-S_{\rm def}[\phi_\ell,\phi_r]}\;\CD(a_\ell,a_r)~,
\end{align}
where we write the complement of the slab as $M_\ell \cup M_r$, and we take $a_{\ell,r}$ to be 1-cocycles on $M_{\ell,r}$ respectively.\footnote{If $\Sigma$ does not separate $M$ (e.g., as for a defect wrapping a cycle of $T^2$), then $M_\ell$ and $M_r$ denote neighborhoods of the two faces, and $a_{\ell,r}$ are the corresponding restrictions of a single gauge field on $M$ cut along $\Sigma$. In this case, the two faces are also connected through the bulk (see the discussion below \eqref{eq:QDIR}).} Naively we are free to impose any conditions on $\phi_{\ell,r}$ at $\p M_{\ell,r}$. However, we require that the theory can be consistently quantized if the defect is oriented in the timelike direction. This constraint imposes the condition that the scalars satisfy self-adjoint boundary conditions: Dirichlet, Neumann, or the conditions that follow from a local action, $S_{\rm def}$, on the two faces.\footnote{If we vary the action and do not force the boundary variation to vanish, the spatial Laplacian that governs the modes of $\phi$ is not self-adjoint, and quantization leads to a non-unitary theory \cite{Ibort:2012wi}.}

Let us now study our dynamical fields, $|\phi|$ and $\theta$, more carefully in the presence of the defect, which we place at $z=0$. To that end, we distinguish between $(|\phi_\ell|,\theta_\ell)$ and $(|\phi_r|,\theta_r)$ on either side of the defect. Writing the field as $\phi=|\phi|\,e^{i\theta}$ and accounting for the outward normals on the two sides of the slab, we find that the variation of the action has the boundary term
\begin{align}\label{eq:Qbdyvariation}
    \delta S|_{\p M} = \oint_{\Sigma} \star\,\Big(\p_z |\phi_\ell|\, \delta |\phi_\ell| - \p_z |\phi_r|\,\delta |\phi_r| + |\phi_\ell|^2\,\p_z \theta_\ell\,\delta \theta_\ell - |\phi_r|^2\,\p_z \theta_r\, \delta \theta_r\Big)~.
\end{align}
If we choose Dirichlet conditions for the radial mode, $\delta |\phi_{\ell,r}|=0$, the first two terms vanish. For the last two terms to vanish, we can make the angular fields Neumann or Dirichlet. Alternatively, if we set $|\phi_{\ell,r}|=0$ on the faces, these terms vanish identically: $\theta_{\ell,r}$ is then not defined there, and no constraint is needed.

The most interesting example of the above construction is the UV ancestor for $\CS_e$. For example, we can impose Dirichlet boundary conditions, $\CD_e \propto \delta([a_\ell])\,\delta([a_r])$, for the left and right gauge fields pulled back to $z=0$. Then, no gauge field crosses $\Sigma$, and this is the continuum analog of case {\bf(B)} in Sec.~\ref{sec:TCSe}.\footnote{The analog of case {\bf(A)} maintains a flat gauge field in the slab, with Dirichlet conditions on both faces. The holonomy of the flat gauge field across the slab, $w_S=\pm1$, corresponds to $W_{e,S}$ in \eqref{l0A}, and the defect flows to $2\CS_e$ in the $\mu^2>0$ phase. Adding the continuum version of the rung term in \eqref{VHV} fixes $w_S$ and gives a single $\CS_e$.\label{fn:caseA}} The Dirichlet boundary conditions for the gauge fields can be written in terms of two BF theories on $\Sigma$
\begin{align}\label{eq:QBF}
    \delta([a_\ell])\,\delta([a_r])
    \propto \sum_{\Xi_\ell,\Xi_r \in C^1(\Sigma;\bZ_2)}\ \sum_{k_\ell, k_r \in C^0(\Sigma;\bZ_2)}e^{i\pi \int_\Sigma (\Xi_\ell\cup a_\ell + \Xi_r\cup a_r + k_\ell\cup \delta \Xi_\ell + k_r\cup \delta \Xi_r)}~.
\end{align}
The pullbacks of the bulk gauge fields act as background fields for a 0-form symmetry of the BF theory, whose algebra of local operators is the commutative Frobenius algebra $\mathbb{C}[\bZ_2^2]$. These local operators, $(-1)^{k_\ell}$ and $(-1)^{k_r}$, are the endpoints of Wilson lines on the two faces (i.e., the two operators that generate the group algebra in Sec.~\ref{subsec:Z2acrossgauging}). Below we fix the gauge $k_{\ell,r}=0$. The remaining gauge transformations vanish on the faces, and so $\phi_{\ell,r}|_\Sigma$ are gauge invariant.

Since the $\phi_{\ell,r}|_\Sigma$ are gauge invariant, we are free to dress the defect with any local function of these boundary values, $\CD(\Sigma) \to \CD(\Sigma)\, e^{-S_{\rm def}}$. We would like to understand which terms preserve $\CS_e$ in the IR of the $\mu^2>0$ phase and how these terms manifest themselves in the IR of the Higgs phase. To that end, we keep a physically representative set of terms of lowest dimension. These are linear and quadratic in the boundary values: a field for ${\rm Im}\,\phi$ on each face (recall that this is the component that orders in the Higgs phase), a mass on the defect, and a coupling between the two faces.\footnote{The other terms at this order are a field for ${\rm Re}\,\phi$ on each face, $\phi_{\ell,r}^2+{\rm c.c.}$, a second combination of masses on the two faces, and $\phi_\ell\,e^{i\pi\int a}\,\phi_r+{\rm c.c.}$. On the Higgs vacua, $\phi=\pm iF$, the first vanishes, the second and third are constants, and the fourth is proportional to the $\kappa$ term below. Therefore, they do not change our conclusions.} We therefore consider
\begin{equation}\label{eq:QSSigma}
S_{\rm def}=\oint_\Sigma\star\Big[\mu_\Sigma\,\big(|\phi_\ell|^2+|\phi_r|^2\big)-h'_\ell\,{\rm Im}\,\phi_\ell-h'_r\,{\rm Im}\,\phi_r-\kappa\,\big(\bar\phi_\ell\,e^{i\pi\int a}\,\phi_r+{\rm c.c.}\big)\Big]~.
\end{equation}
The first term is a mass localized on the defect, and it becomes $\phi_{\ell,r}|_\Sigma=0$ for $\mu_\Sigma\to\infty$. The couplings $h'_{\ell,r}$ are the continuum versions of $h'$ in \eqref{HTChdefk}, now with an independent coupling for each face (the lattice family has fixed $h'_\ell=h'_r$). They are boundary fields for ${\rm Im}\,\phi$ and are the most relevant couplings on the defect. When $h'_{\ell,r}$ are large, they become Dirichlet conditions for $\theta_{\ell,r}$. The coupling $\kappa$ is the continuum version of $\kappa$ in \eqref{HTChdefk}, which allows $e$ to hop across $\Sigma$. When $\kappa$ is large, it imposes $\phi_\ell=\pm\phi_r$ with the sign given by the sign of $\kappa w_S$. Here, $w_S$ is the value of the Wilson line, $e^{i\pi\int a}$, across the slab. In particular, $w_S=1$ for $\CD_e$, and it equals the holonomy in footnote~\ref{fn:caseA} for the analog of case {\bf(A)}.

These deformations leave the surface unchanged in the deep IR of the $\mu^2>0$ phase, because $\phi$ is massive there and $S_{\rm def}$ only affects a neighborhood of the defect.\footnote{We assume that the couplings are not so large that $\phi$ orders on the defect while the bulk remains disordered (see footnote~\ref{largekh}).} Therefore, every member of this family flows to $\CS_e$. However, the couplings in $S_{\rm def}$ change the surface in the IR of the Higgs phase. Indeed, there the exponential suppression of non-constant matter fields leads to
\begin{align}\label{eq:QDIR}
\braket{\CD_e}_\text{IR}= \sum_{a_\ell, a_r \in Z^1}\ \sum_{s_\ell,s_r \in C^0} \delta(a_\ell-\delta s_\ell)\,\delta(a_r-\delta s_r)\, \delta(a_\ell |_\Sigma)\, \delta(a_r|_\Sigma)\; e^{-S_{\rm def}(s_\ell,s_r)}~.
\end{align}
Since $a_{\ell,r}$ vanish on the faces (in the gauge $k_{\ell,r}=0$), $s_\ell=p$ and $s_r=q$ are constant there. The values $p$ and $q$ are gauge invariant, and they are the signs of the condensate on the two faces, $\phi_\ell|_\Sigma=iF(-1)^p$ and $\phi_r|_\Sigma=iF(-1)^q$ (more generally, they are the values of the Wilson lines that stretch from the faces into the condensate). Comparing with \eqref{eq:faceSpin}, we see that $p$ and $q$ are just the face spins of Sec.~\ref{subsec:Z2acrossgauging}. All four values of $(p,q)$ contribute to \eqref{eq:QDIR} without involving a wall. Indeed, if $\Sigma$ separates $M$, the faces only couple through $S_{\rm def}$. On the other hand, if $\Sigma$ does not separate $M$, the faces are additionally connected by Wilson lines through the bulk. Since $a=\delta s$, such a line evaluates to $(-1)^{p+q}$ on each configuration in \eqref{eq:QDIR}, and both signs are allowed at no cost in action. Therefore, before taking $S_{\rm def}$ into account, the defect has four vacua. These are the vacua, $e_{pq}$, of the sandwich TQFT, $\CZ_{\CS_e}=\bra{\p_e}\CS_e\ket{\p_e}$ in \eqref{eq:s3-keyclaim}. They are related by a $\bZ_2^\ell\times\bZ_2^r$ symmetry that flips $p$ and $q$ separately. This symmetry consists of the transformations $\phi_\ell\to-\phi_\ell$ and $\phi_r\to-\phi_r$ that do not vanish on the faces. The Dirichlet conditions imply these transformations act as global symmetries of the defect (see \cite{Verresen:2022mcr} for an analogous statement involving boundaries and insulating defects).

The $S_{\rm def}$ couplings determine the preserved subgroup, $G\le\bZ_2^\ell\times\bZ_2^r$. $G$ is spontaneously broken by the condensate, and the couplings that break the rest of $\bZ_2^\ell\times\bZ_2^r$ fix one orbit of $G$ among the four vacua.\footnote{In our discussion we are assuming generic couplings. At special values of the couplings, there can be more symmetry. For example, if $h'_\ell=h'_r$, then $S_{\rm def}$ is also invariant under the reflection that exchanges the two faces, and, for $h'_\ell=-h'_r$, it is invariant under $\phi_\ell\to-\phi_r$, $\phi_r\to-\phi_\ell$. As in footnote~\ref{fn:reflection}, these symmetries can protect $\Delta_-$ (for $\kappa w_S<0$) or $\Delta_+$ (for $\kappa w_S>0$) at small non-zero boundary fields. In these cases, the ground states still form a single orbit, now of the larger group generated by $G$ and the additional symmetry. When the boundary fields and hopping terms favor different vacua, their relative strength decides which orbit is selected. \label{fn:Qreflection}} The IR defect is then the image of $\CS_e$ labelled by the idempotent given by the sum of the $e_{pq}$ over this orbit (it has $|G|$ states on $T^2$). We collect these different cases in Table~\ref{tab:QBC}. For example, the boundary fields select $(-1)^p={\rm sign}(h'_\ell)$ and $(-1)^q={\rm sign}(h'_r)$, while $\bar\phi_\ell\,e^{i\pi\int a}\,\phi_r+{\rm c.c.}=2F^2w_S\,(-1)^{p+q}$, and so the hopping locks the two faces (i.e., $(-1)^{p+q}={\rm sign}(\kappa\, w_S)$). In the language of Sec.~\ref{subsec:Z2acrossgauging}, each image is the 1-form gauging of a subgroup of the $\bZ_2\times\bZ_2$ generated by the two endpoint operators (which measure $(-1)^p$ and $(-1)^q$), and the choice of Dirichlet value for $\theta|_\Sigma$, or the sign of $\kappa w_S$, controls the discrete torsion of the gauging.

\begin{table}[h]
\centering\small
\renewcommand{\arraystretch}{1.25}
\begin{tabular}{>{\raggedright\arraybackslash}p{4.4cm}c>{\raggedright\arraybackslash}p{4.3cm}>{\centering\arraybackslash}p{1.1cm}>{\raggedright\arraybackslash}p{2.2cm}}
\toprule
Matter at $\Sigma$ & $G$ & Image of $\CS_e$ in the Higgs phase & States on $T^2$ & Lattice (Table~\ref{tab:hprime})\\
\midrule
$\theta_\ell=\frac\pi2+\pi p$ and $\theta_r=\frac\pi2+\pi q$ (or $h'_\ell,h'_r\ne0$) & $1$ & gauge $\langle\phi_{10},\phi_{01}\rangle$ with torsion $(p,q)$: $\rho_{pq}=e_{pq}$ & 1 & $h'\ne0$, $\kappa=0$\\
$\theta_\ell=\frac\pi2+\pi p$ and $\p_z\theta_r=0$ (or $h'_\ell\ne0$, $h'_r=\kappa=0$) & $\bZ_2^r$ & gauge $\langle\phi_{10}\rangle$ with torsion $p$: $\rho'_p=e_{p0}+e_{p1}$ & 2 & ---\\
$\phi_\ell=\pm\phi_r$ (or $h'_{\ell,r}=0$, $\kappa\ne0$) & $\bZ_2^{\rm diag}$ & gauge $\langle\phi_{11}\rangle$ with torsion $0$ or $1$: $\Delta_\pm$, for $\kappa\, w_S\gtrless0$ & 2 & $h'=0$, $\kappa\ne0$\\
$\phi_\ell=\phi_r=0$, or $\p_z\theta_\ell=\p_z\theta_r=0$ (or $h'_{\ell,r}=\kappa=0$) & $\bZ_2^\ell\times\bZ_2^r$ & no gauging: $\hat\Gamma=\sum_{p,q}e_{pq}$ & 4 & $h'=\kappa=0$\\
\bottomrule
\end{tabular}
\caption{The Higgs phase images of the UV ancestors of $\CS_e$. By construction, all these defects flow to $\CS_e$ in the $\mu^2>0$ phase. Here $G$ is the subgroup of the defect symmetry preserved by the matter couplings, the images are labelled by the junctions of Table~\ref{tab:Sejunctions}, and \lq\lq$\langle\cdots\rangle$" denotes the subgroup of the defect 1-form symmetry generated by the endpoint operators in \eqref{eq:faceSpin}. The first row gives the pinning conditions of Table~\ref{Dictionary}. Exchanging the two faces in the second row gives $\rho_q$. The counts agree with the rows of Table~\ref{tab:hprime} that have a single $\CS_e$. In the first row, the lattice family \eqref{HTChdefk} only realizes $p=q$, since $h'$ is the same on both faces. The rows assume generic couplings in each class (see footnote~\ref{fn:Qreflection} for special cases with enhanced symmetry).}
\label{tab:QBC}
\end{table}

To see how these images arise from the proliferating $e$ strings, we can expand $\delta(a_{\ell,r}-\delta s_{\ell,r})$ in \eqref{eq:QDIR} as in \eqref{eq:Qproliferation}. The 1-chains, $\gamma_{\ell,r}$, can end on $\Sigma$, where they turn on local operators of the 2d TQFT, weighted by $e^{i\pi \int_{\p \gamma}s}=(-1)^p$ or $(-1)^q$. If $\theta_\ell$ is Dirichlet, the $e$ strings contribute a fixed sign $(-1)^p$ at each endpoint of $\gamma_\ell$ on $\Sigma$. In particular, when $\theta_r$ is Neumann, this describes the $\rho'_p$ junction. If $\theta_\ell$ is Neumann, the endpoints cancel in the sum over $p$. If the faces are locked, only pairs of endpoints survive (they have weight $(-1)^{p+q}=\pm1$). These are $e$ strings that cross $\Sigma$, and they give junctions $\Delta_\pm$. Therefore, we see that the insertion of local operators in the 2d TQFT arises from the matter boundary conditions alone (i.e., they are the junctions of Sec.~\ref{subsec:Z2acrossgauging}, but here they are selected by the couplings on the defect rather than chosen by hand).

The last row of Table~\ref{tab:QBC} has a simple physical interpretation as a thin slab of $D(\bZ_2)$ surrounding the surface with domain walls to the Higgs phase on either side. Indeed, setting $\phi_\ell|_\Sigma=\phi_r|_\Sigma=0$ can be effected by tuning $\mu^2$ to be large and positive in a thin region around the defect. Each of these domain walls is then the $e$-condensing boundary, $\p_e$. To understand this point more precisely, consider a UV setup where $\mu^2 \ll 0$ inside a solid cylinder and $\mu^2\gg 0$ outside. Then, wrap the cylinder with the topological line $W_e$. Given this configuration, we can shrink this line away inside the cylinder (since it is topological for all $\mu^2$) and then flow to the IR, or alternatively we can flow first and then act with the line on the gapped boundary. A line that runs along the cylinder cannot be shrunk, but it can be pushed into the Higgs region. Since $W_e$ flows to the electric line in $D(\bZ_2)$ and to the identity in the Higgs phase, the boundary state satisfies
\begin{align}\label{eq:Qbdystate}
    \eta_e(\gamma) \ket{\p} = \ket{\p}~,
\end{align}
for any cycle, $\gamma$, of the domain wall. This equation is solved only by $\ket{\p_e}$ (or an integer multiple thereof).

\begin{figure}[t]
\centering
\makebox[\textwidth][c]{\hspace{-2.8cm}% Gradient Info
  
\tikzset {_hca6g6jay/.code = {\pgfsetadditionalshadetransform{ \pgftransformshift{\pgfpoint{89.1 bp } { -108.9 bp }  }  \pgftransformscale{1.32 }  }}}
\pgfdeclareradialshading{_l476o20lh}{\pgfpoint{-72bp}{88bp}}{rgb(0bp)=(1,1,1);
rgb(0bp)=(1,1,1);
rgb(25bp)=(0.96,0.65,0.14);
rgb(400bp)=(0.96,0.65,0.14)}
\tikzset{_1slvloja0/.code = {\pgfsetadditionalshadetransform{\pgftransformshift{\pgfpoint{89.1 bp } { -108.9 bp }  }  \pgftransformscale{1.32 } }}}
\pgfdeclareradialshading{_a6moaqxl6} { \pgfpoint{-72bp} {88bp}} {color(0bp)=(transparent!0);
color(0bp)=(transparent!0);
color(25bp)=(transparent!80);
color(400bp)=(transparent!80)} 
\pgfdeclarefading{_990owck5c}{\tikz \fill[shading=_a6moaqxl6,_1slvloja0] (0,0) rectangle (50bp,50bp); } 

% Gradient Info
  
\tikzset {_y0ysrqpio/.code = {\pgfsetadditionalshadetransform{ \pgftransformshift{\pgfpoint{89.1 bp } { -108.9 bp }  }  \pgftransformscale{1.32 }  }}}
\pgfdeclareradialshading{_801j0e1ad}{\pgfpoint{-72bp}{88bp}}{rgb(0bp)=(1,1,1);
rgb(0bp)=(1,1,1);
rgb(25bp)=(0.96,0.65,0.14);
rgb(400bp)=(0.96,0.65,0.14)}
\tikzset{_dw8pksig3/.code = {\pgfsetadditionalshadetransform{\pgftransformshift{\pgfpoint{89.1 bp } { -108.9 bp }  }  \pgftransformscale{1.32 } }}}
\pgfdeclareradialshading{_9n8s2hha0} { \pgfpoint{-72bp} {88bp}} {color(0bp)=(transparent!0);
color(0bp)=(transparent!0);
color(25bp)=(transparent!80);
color(400bp)=(transparent!80)} 
\pgfdeclarefading{_71qj7aydd}{\tikz \fill[shading=_9n8s2hha0,_dw8pksig3] (0,0) rectangle (50bp,50bp); } 

% Gradient Info
  
\tikzset {_nbn2fwnu2/.code = {\pgfsetadditionalshadetransform{ \pgftransformshift{\pgfpoint{89.1 bp } { -128.7 bp }  }  \pgftransformscale{1.32 }  }}}
\pgfdeclareradialshading{_asbk2gba6}{\pgfpoint{-72bp}{104bp}}{rgb(0bp)=(1,1,1);
rgb(0bp)=(1,1,1);
rgb(25bp)=(0.82,0.01,0.11);
rgb(400bp)=(0.82,0.01,0.11)}

% Gradient Info
  
\tikzset {_qonoajwxq/.code = {\pgfsetadditionalshadetransform{ \pgftransformshift{\pgfpoint{89.1 bp } { -128.7 bp }  }  \pgftransformscale{1.32 }  }}}
\pgfdeclareradialshading{_ilvubams6}{\pgfpoint{-72bp}{104bp}}{rgb(0bp)=(1,1,1);
rgb(0bp)=(1,1,1);
rgb(25bp)=(0.82,0.01,0.11);
rgb(400bp)=(0.82,0.01,0.11)}
\tikzset{every picture/.style={line width=0.75pt}} %set default line width to 0.75pt        

\begin{tikzpicture}[x=0.75pt,y=0.75pt,yscale=-1,xscale=1]

%Straight Lines [id:da18539197389203121] 
\draw    (393.2,183.35) -- (659.16,183.35) ;
%Shape: Cube [id:dp4940024501037812] 
\draw  [draw opacity=0][fill={rgb, 255:red, 80; green, 227; blue, 194 }  ,fill opacity=0.2 ] (443.2,111.71) -- (481.76,73.15) -- (571.72,73.15) -- (571.72,183.8) -- (533.16,222.35) -- (443.2,222.35) -- cycle ; \draw  [draw opacity=0] (571.72,73.15) -- (533.16,111.71) -- (443.2,111.71) ; \draw  [draw opacity=0] (533.16,111.71) -- (533.16,222.35) ;
%Straight Lines [id:da6529688835433249] 
\draw [color={rgb, 255:red, 0; green, 0; blue, 0 }  ,draw opacity=0.2 ] [dash pattern={on 0.84pt off 2.51pt}]  (57.24,161.3) -- (149.88,161.3) ;
%Shape: Can [id:dp11930746597972952] 
\draw  [color={rgb, 255:red, 0; green, 0; blue, 0 }  ,draw opacity=0.2 ] (238.88,182.25) -- (148.19,182.25) .. controls (144.72,182.25) and (141.91,172.87) .. (141.91,161.3) .. controls (141.91,149.73) and (144.72,140.35) .. (148.19,140.35) -- (238.88,140.35) .. controls (242.35,140.35) and (245.17,149.73) .. (245.17,161.3) .. controls (245.17,172.87) and (242.35,182.25) .. (238.88,182.25) .. controls (235.41,182.25) and (232.59,172.87) .. (232.59,161.3) .. controls (232.59,149.73) and (235.41,140.35) .. (238.88,140.35) ;
%Shape: Can [id:dp14011313975734419] 
\draw  [color={rgb, 255:red, 0; green, 0; blue, 0 }  ,draw opacity=0.2 ] (148.42,182.25) -- (57.72,182.25) .. controls (54.25,182.25) and (51.44,172.87) .. (51.44,161.3) .. controls (51.44,149.73) and (54.25,140.35) .. (57.72,140.35) -- (148.42,140.35) .. controls (151.89,140.35) and (154.71,149.73) .. (154.71,161.3) .. controls (154.71,172.87) and (151.89,182.25) .. (148.42,182.25) .. controls (144.95,182.25) and (142.14,172.87) .. (142.14,161.3) .. controls (142.14,149.73) and (144.95,140.35) .. (148.42,140.35) ;
%Curve Lines [id:da4372741893304045] 
\draw [color={rgb, 255:red, 144; green, 19; blue, 254 }  ,draw opacity=1 ]   (148.39,161.87) .. controls (137.29,136.09) and (129.75,142.09) .. (120.08,140.87) ;
%Shape: Parallelogram [id:dp8309820992163466] 
\path  [shading=_l476o20lh,_hca6g6jay,opacity=0.45] (131.2,221.34) -- (131.2,112.51) -- (169,75.33) -- (169,184.16) -- cycle ; % for fading
 \draw  [color={rgb, 255:red, 245; green, 166; blue, 35 }  ,draw opacity=1 ] (131.2,221.34) -- (131.2,112.51) -- (169,75.33) -- (169,184.16) -- cycle ; % for border 

%Straight Lines [id:da38540242224137544] 
\draw [color={rgb, 255:red, 144; green, 19; blue, 254 }  ,draw opacity=1 ]   (120.08,140.87) -- (57.57,140.87) ;
%Straight Lines [id:da13055397188320017] 
\draw [color={rgb, 255:red, 144; green, 19; blue, 254 }  ,draw opacity=1 ]   (177.24,140.3) -- (240.28,140.3) ;
%Curve Lines [id:da06251804243727244] 
\draw [color={rgb, 255:red, 144; green, 19; blue, 254 }  ,draw opacity=1 ]   (148.68,161.3) .. controls (159.88,135.52) and (167.48,141.52) .. (177.24,140.3) ;
%Straight Lines [id:da8494765265658656] 
\draw    (147.4,130.27) -- (166.73,130.3) ;
\draw [shift={(166.73,130.3)}, rotate = 180.1] [color={rgb, 255:red, 0; green, 0; blue, 0 }  ][line width=0.75]    (0,5.59) -- (0,-5.59)   ;
\draw [shift={(147.4,130.27)}, rotate = 180.1] [color={rgb, 255:red, 0; green, 0; blue, 0 }  ][line width=0.75]    (0,5.59) -- (0,-5.59)   ;
%Straight Lines [id:da706817861065282] 
\draw [color={rgb, 255:red, 0; green, 0; blue, 0 }  ,draw opacity=0.2 ] [dash pattern={on 0.84pt off 2.51pt}]  (149.88,161.3) -- (242.52,161.3) ;
%Shape: Parallelogram [id:dp8753760282135211] 
\path  [shading=_801j0e1ad,_y0ysrqpio,opacity=0.45] (489.2,220.54) -- (489.2,111.71) -- (527,74.53) -- (527,183.36) -- cycle ; % for fading
 \draw  [color={rgb, 255:red, 245; green, 166; blue, 35 }  ,draw opacity=1 ] (489.2,220.54) -- (489.2,111.71) -- (527,74.53) -- (527,183.36) -- cycle ; % for border 

%Shape: Parallelogram [id:dp654306981276157] 
\path  [shading=_asbk2gba6,_nbn2fwnu2] (443.2,220.54) -- (443.2,111.71) -- (481,74.53) -- (481,183.36) -- cycle ; % for fading 
 \draw  [color={rgb, 255:red, 208; green, 2; blue, 27 }  ,draw opacity=1 ] (443.2,220.54) -- (443.2,111.71) -- (481,74.53) -- (481,183.36) -- cycle ; % for border 

%Shape: Parallelogram [id:dp2521179729268753] 
\path  [shading=_ilvubams6,_qonoajwxq] (533.2,220.54) -- (533.2,111.71) -- (571,74.53) -- (571,183.36) -- cycle ; % for fading 
 \draw  [color={rgb, 255:red, 208; green, 2; blue, 27 }  ,draw opacity=1 ] (533.2,220.54) -- (533.2,111.71) -- (571,74.53) -- (571,183.36) -- cycle ; % for border 

%Straight Lines [id:da04563100817534127] 
\draw    (353.2,222.35) -- (623.16,222.35) ;
%Straight Lines [id:da7854365730578138] 
\draw    (356.2,112.35) -- (623.16,112.35) ;
%Straight Lines [id:da7701639891545423] 
\draw    (395.04,74.9) -- (661,74.9) ;
%Shape: Cube [id:dp5576654104237918] 
\draw  [draw opacity=0][fill={rgb, 255:red, 208; green, 2; blue, 27 }  ,fill opacity=0.2 ] (357,111.73) -- (394.2,74.53) -- (481,74.53) -- (481,184.48) -- (443.8,221.68) -- (357,221.68) -- cycle ; \draw  [draw opacity=0] (481,74.53) -- (443.8,111.73) -- (357,111.73) ; \draw  [draw opacity=0] (443.8,111.73) -- (443.8,221.68) ;
%Shape: Cube [id:dp9299613453638617] 
\draw  [draw opacity=0][fill={rgb, 255:red, 208; green, 2; blue, 27 }  ,fill opacity=0.2 ] (533.2,113.24) -- (571.54,74.9) -- (661,74.9) -- (661,184.01) -- (622.66,222.35) -- (533.2,222.35) -- cycle ; \draw  [draw opacity=0] (661,74.9) -- (622.66,113.24) -- (533.2,113.24) ; \draw  [draw opacity=0] (622.66,113.24) -- (622.66,222.35) ;
%Shape: Parallelogram [id:dp8025674901261665] 
\draw   (661,74.9) -- (661,185.82) -- (623.16,222.63) -- (623.16,111.71) -- cycle ;
%Shape: Parallelogram [id:dp9245445710837306] 
\draw   (395.04,74.9) -- (395.04,185.82) -- (357.2,222.63) -- (357.2,111.71) -- cycle ;
%Straight Lines [id:da055751000555853025] 
\draw    (274.9,161.3) -- (339.7,161.3) ;
\draw [shift={(341.7,161.3)}, rotate = 180] [color={rgb, 255:red, 0; green, 0; blue, 0 }  ][line width=0.75]    (10.93,-3.29) .. controls (6.95,-1.4) and (3.31,-0.3) .. (0,0) .. controls (3.31,0.3) and (6.95,1.4) .. (10.93,3.29)   ;

% Text Node
\draw (145.8,64.4) node [anchor=north west][inner sep=0.75pt]  [xscale=0.5,yscale=0.5,font=\Huge]  {$\mathcal{D}$};
% Text Node
\draw (244.47,130.73) node [anchor=north west][inner sep=0.75pt]  [xscale=0.5,yscale=0.5,font=\Huge]  {$\phi $};
% Text Node
\draw (131.62,98.33) node [anchor=north west][inner sep=0.75pt]  [xscale=0.5,yscale=0.5,font=\Huge]  {$\sim m^{-1}_\text{rad}$};
% Text Node
\draw (514.87,49.4) node [anchor=north west][inner sep=0.75pt]  [xscale=0.5,yscale=0.5,font=\Huge]  {$S$};
% Text Node
\draw (470.53,49.4) node [anchor=north west][inner sep=0.75pt]  [xscale=0.5,yscale=0.5,font=\Huge]  {$\partial _{e}$};
% Text Node
\draw (560.5,49.4) node [anchor=north west][inner sep=0.75pt]  [xscale=0.5,yscale=0.5,font=\Huge]  {$\partial _{e}$};

\end{tikzpicture}}
\caption{The continuum UV mechanism that leads to a SymTFT sandwich in the IR. The defect enforces $\phi=0$ on the surface, and, for $\mu^2 \ll 0$, the vev falls off to zero towards the defect. The RG flow gives the right-hand side, with a sandwich of width $\sim 1/m_{\rm rad}$ surrounding the IR surface, $\CS_e$.}
\label{fig:massiveslab}
\end{figure}
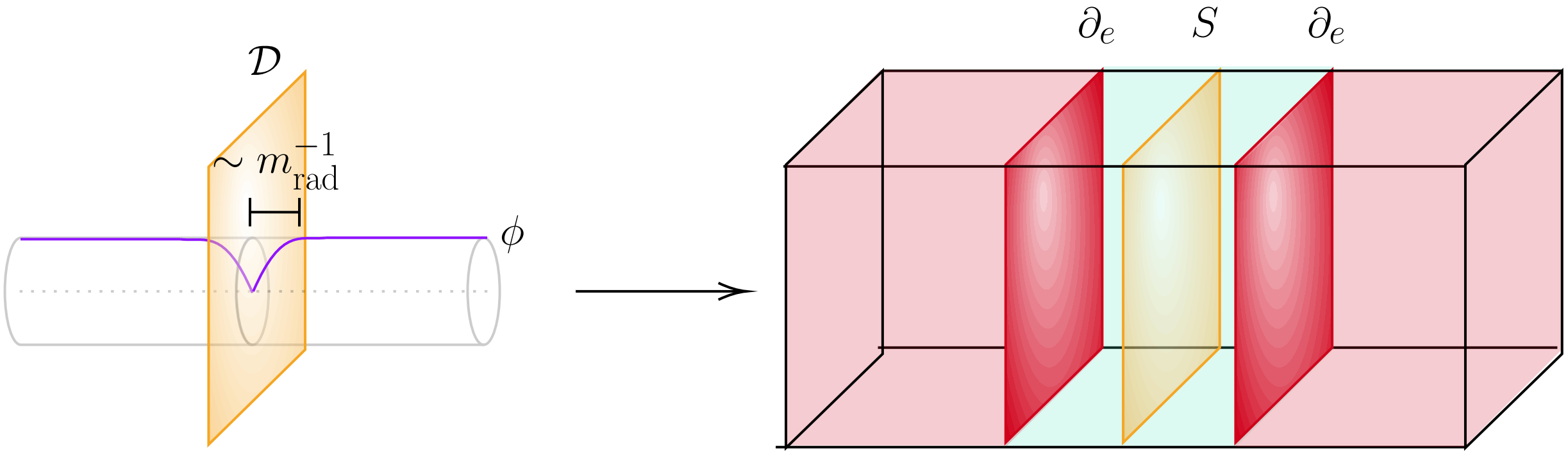

Let us describe the above slab in terms of the fields present. To that end, note that $|\phi|$ rises from zero at the defect to $F$ over a distance of order $1/m_{\rm rad}$ (see Fig.~\ref{fig:massiveslab}). At tree level, the profile is $|\phi|^*(z)=F\tanh\big(m_{\rm rad}|z|/2\big)$. Moreover, since $\phi|_\Sigma=0$, flipping $\phi\to-\phi$ on one side of the defect maps a given saddle to another saddle of equal action. Therefore, the signs of the condensate on the two sides of the defect are independent, and the defect flows to the SymTFT sandwich, $\bra{\p_e}\CS_e\ket{\p_e}=\CZ_{\CS_e}$, with all four vacua.

As a final point, note that only the first row of Table~\ref{tab:QBC} is generic. Indeed, the boundary fields in \eqref{eq:QSSigma} are the most relevant couplings on the defect, and they are forbidden only by the $\bZ_2^\ell\times\bZ_2^r$ symmetry of the defect. However, this is not a symmetry of the bulk (its diagonal subgroup is the constant gauge transformation, which acts trivially in the absence of the defect). Therefore, a generic UV ancestor of $\CS_e$ flows to a single primitive idempotent in the Higgs phase, and the images with more than one vacuum require tuning. Under gauging, the situation is precisely the opposite: the diagonal subgroup is the action on the defect of the dual $\bZ_2^{(0)}$ symmetry of the bulk, so the invariant images, $\Delta_\pm$ and $\hat\Gamma$, are the natural ones (see \eqref{latticeidem}). On the other hand, the remaining images require breaking the $\bZ_2^{(0)}$ on the defect. We conclude that the Higgs phase reproduces a given image of $\CS_e$ under gauging only when the UV defect is tuned to preserve a symmetry organizing the corresponding idempotents into a single orbit (for generic couplings, this is just the subgroup of $\bZ_2^\ell\times\bZ_2^r$ that preserves the image; note that the $T_{pq}$ are not single orbits and are not governed by this rule). This is the continuum column of Table~\ref{Dictionary}.

\subsection{The condensation defect in the UV and IR}\label{subsec:Qcond}
We can also consider defects built via higher gauging the Wilson lines \cite{Roumpedakis:2022aik} in the non-topological UV
\begin{align}\label{eq:QScond}
    \CS_e^{\rm cond}(\Sigma):=\frac{1}{\sqrt{|H_1(\Sigma;\bZ_2)|}} \sum_{\gamma \in H_1(\Sigma;\bZ_2)} W_e(\gamma)~.
\end{align}
Indeed, because the Wilson lines are topological even microscopically, $\CS_e^{\rm cond}$ is a topological (non-invertible) surface for all values of the bulk couplings, and its images in the two phases follow from \eqref{eq:QWflow}. In the $\mu^2>0$ phase, each Wilson line flows to the electric line, and \eqref{eq:QScond} becomes \eqref{eq:Sehighergauging}. In the Higgs phase, each Wilson line flows to the identity, and every term in the sum equals one. Therefore,
\begin{align}\label{eq:QScondflow}
      \CS_e^{\rm cond}(\Sigma) \xrightarrow{\ \text{RG}\ } \begin{cases}
    \CS_e(\Sigma)~,& \mu^2 \gg 0~,
    \\
    \sqrt{|H_1(\Sigma;\bZ_2)|}=\CZ_{\mathbb{C}[\bZ_2]}(\Sigma)~,&\mu^2 \ll0~.
      \end{cases}
\end{align}
In the Higgs phase, we find the trivial surface dressed by the $1+1$d TQFT with two vacua (as expected for the condensation surface of a 1-form symmetry that acts trivially \cite{Bhardwaj:2023ayw}). It coincides with \eqref{eq:Seimage} at $\hat A=0$ (i.e., with the image of $\CS_e$ under gauging with the junction $\Delta_+$).

In the language of Sec.~\ref{subsec:Qsurfaces}, $\CS_e^{\rm cond}$ imposes $\delta([a|_\Sigma])$ and leaves the matter untouched, so the proliferating $e$ strings in \eqref{eq:Qhop} pass through $\Sigma$ without ending on it. It is therefore the UV ancestor of $\CS_e$ with $\phi_\ell=\phi_r$ and $\p_z \phi_\ell=\p_z \phi_r$ (the corresponding entry is in the third row of Table~\ref{tab:QBC}). The lattice counterpart is the point $(h',\kappa)=(0,h)$ of the family \eqref{HTChdefk}, where the identity \eqref{ScondClaim} holds for every $h$ (in case {\bf(A)}, when we restrict to the subspace \eqref{gdSector} that includes the ground states, the Wilson line across the slab multiplies the coupling between the two faces by $w_S={\rm sign}(\lambda)$, and so the image is $\Delta_{{\rm sign}(\lambda)}$ as described in Sec.~\ref{sec:prolifVgauging}). The difference with respect to the other defects on this row is that $\CS_e^{\rm cond}$ is built using the exact bulk $\bZ_2^{(1)}$ symmetry lines, rather than by tuning $S_{\rm def}$. It is not more stable, however. As with $h'\ne0$ on the lattice, a deformation that allows the Wilson lines in \eqref{eq:QScond} to end on $\phi$ on $\Sigma$ generically selects a single vacuum.

To summarize, as in Sec.~\ref{sec:proliferation}, the two phases of $\CQ$ flow to TQFTs that are related by gauging, but the UV ancestors of $\CS_e$ generically flow to images that differ from those selected by gauging. Agreement requires a defect that is tuned to preserve a suitable symmetry (as in Table~\ref{tab:QBC} and footnote~\ref{fn:Qreflection}), or else a defect built from the exact $\bZ_2^{(1)}$ symmetry (and the choice, when gauging, of a junction at which the mesh crosses the surface).

\newsec{Conclusions}
We conclude by highlighting various questions we have studied in this paper and some of the open problems they suggest:

\begin{itemize}
\item As discussed recently in \cite{Cheng:2026qax,Cheng:2026dxn}, for cases like the transition we have studied in this paper, proliferation and 1-form gauging lead to the same bulk IR TQFT. However, as theories with invertible symmetry, gauging and proliferating do not lead to the same theory (in our case for example, the 1-form gauging of the $\mu^2>0$ phase has a dual $\bZ_2^{(0)}$ symmetry, while the Higgs phase does not) \cite{Cheng:2026qax,Cheng:2026dxn}. In the preceding sections, we have explored this difference at the level of the non-invertible $\CS_e$ surface. Both on the lattice and in the continuum, the ground states in the proliferated phase on a UV ancestor of a single $\CS_e$ (or, for $2\CS_e$, in a fixed $w_S$ sector) form a single orbit of the symmetry preserved by the defect couplings, $G_D$ (this symmetry includes a reflection that exchanges the two faces when such a reflection symmetry exists), except at first-order transitions on the defect, where different orbits coexist.\footnote{At such a first-order transition, the image of $\CS_e$ is the direct sum of the images on either side of the defect transition. Indeed, this is how the $T_{pq}$ junctions arise (see footnote~\ref{fn:reflection}).}

As a result, away from such transitions, for gauging and proliferation to yield the same surface of the trivial TQFT (by which we mean the same idempotents), the idempotents characterizing the image of the surface under 1-form gauging must form a single orbit of $G_D$ (the signs of the remaining couplings determine which orbit is selected). In the proliferated phase, nothing generally enforces such a symmetry, because the symmetry of the defect is not a symmetry of the bulk, and, moreover, the most relevant couplings on the defect generically break this symmetry completely.

Therefore, proliferation in the presence of a UV ancestor of $\CS_e$ typically does not yield a surface that coincides with any of the $\bZ_2^{(0)}$-symmetric ancestors of $\CS_e$ under 1-form gauging. Instead, proliferation generically yields a single primitive idempotent. An exception is a condensation defect of the exact $\bZ_2^{(1)}$, such as $\CS_e^{\rm cond}$. Since it is built only from the $W_e$ lines, local operators pass through it, the diagonal symmetry is preserved, and the faces are locked. In accordance with the rule above, its proliferated image then coincides with the image under 1-form gauging for a junction at which the mesh crosses the surface (however, as discussed in Secs.~\ref{sec:prolifVgauging} and \ref{subsec:Qcond}, generic defect deformations spoil this agreement). This is the kind of junction used in the gauging of \eqref{eq:Seimage}, and it is realized on the lattice in case {\bf(A)}. The resulting image is $\Delta_+$, or $\Delta_-$ if the Wilson line across the defect is non-trivial (as in case {\bf(A)} with $\lambda<0$). By contrast, for the junction at which the mesh ends on each face separately (i.e., $\hat\Gamma$ of Table~\ref{tab:Sejunctions}, which is realized on the lattice in case {\bf(B)}), the image under gauging has four vacua and differs from the proliferated image.

It would be useful to extend this analysis to more complicated surfaces and more complicated theories (much of our construction, including many of the statements in Sec.~\ref{sec:OrbIdempotent}, applies more generally). It would also be interesting to understand if one can engineer UV ancestors whose proliferated images are $T_{pq}$ junctions away from first-order transitions on the defect (see \cite{Bhardwaj:2023idu,Pace:2026kgh} for some potentially helpful tools).

\item In our RG flows to $D(\bZ_2)$ with the $\CS_e$ defect, we encountered some UV ancestors of $\CS_e$ that were condensation defects at short distances\footnote{See the lattice discussion around \eqref{Hp}, where this statement holds on the subspace in \eqref{gdSector}. See Sec.~\ref{subsec:Qcond} for the continuum analysis.} and some that were not (for example, the lattice defects of Sec.~\ref{sec:proliferation} at $h>0$ with generic $(h',\kappa)$, and most of the continuum defects of Sec.~\ref{sec:transitionfieldtheory}). All these ancestors flow to the $\CS_e$ condensation defect in the deep IR of the $D(\bZ_2)$ phase. Since condensation defects are built from a mesh of lines, they are \lq\lq porous" to local operators, in the sense that they do not act on them. This property of a surface is distinct from being topological (since topological surfaces can, in general, act on local operators too).

These observations suggest thinking of an RG quantity called \lq\lq porosity." It would be interesting to characterize this concept quantitatively and to understand if it is monotonic along RG flows. Our analysis already gives a hint about how to think about porosity in the UV: on the lattice, the defect around \eqref{Hp} is a condensation defect, and hence porous, only on the subspace \eqref{gdSector}, where the gauge field is flat. In sectors with flux (which can be reached, for example, by creating a pair of $m$ particles via $X_\ell$), $W_e$ is not topological, and the identification with $\CS_e^{\rm cond}$ fails. In the continuum, the gauge field of Sec.~\ref{sec:transitionfieldtheory} is exactly flat, and so $\CS_e^{\rm cond}$ is a condensation defect that is porous to all local operators. However, we can obtain a continuum model with dynamical magnetic flux by considering a $U(1)$ gauge field Higgsed to $\bZ_2$ by a charge-2 scalar (the corresponding vortices carry $\bZ_2$ flux). Then, the analog of $\CS_e^{\rm cond}$ is porous at energies below the vortex mass but not to local operators that create vortex pairs. This discussion suggests that it could be useful to think about ways to understand \lq\lq fractions" of the local operator content of a QFT.

\item In Secs.~\ref{subsec:Z2acrossgauging} and \ref{sec:OrbIdempotent}, we argued (and proved, in Theorem~\ref{thm:s3-main}) that, in untwisted Abelian discrete gauge theories, the images of simple surfaces under gauging of the electric 1-form symmetry are classified by allowed junctions (i.e., idempotents). More physically, these junctions correspond to a 1-form symmetry gauging in the $1+1$d defect theory or to a direct sum of such gaugings. It would be interesting to extend this analysis beyond the case of untwisted Abelian discrete gauge theories and beyond the case of Lagrangian gaugings\footnote{Suppose we wish to study the 1-form symmetry gauging $D(G) \to D(H)$ with $G$ Abelian and $H \leq G$ via the 1-form group $\{(0,\pi) : \pi|_H = 1 \}$. If $H$ is non-trivial, the transformed surfaces, $\CS_{\text{orb},\psi}$, become operators (instead of numbers). In any such case, there is a natural basis to use for $D(H)$. Indeed, these are the vectors $ \ket{\gamma}:=\eta_m(\gamma) \ket{\p_e}$ for $\gamma \in H_1(\Sigma_g;H)$, where $\ket{\p_e}$ is the electric boundary state of $D(H)$, normalized as in \eqref{eq:Sehighergauging} so that $\braket{\gamma'|\gamma}=|H|^g\,\delta_{\gamma,\gamma'}$. Then we can resolve the transformed surface (ignoring twisted sectors of the dual $G/H$ symmetry for now) as $\CS_{\text{orb},\psi}(\Sigma_g) = |H|^{-2g}\sum_{\gamma,\gamma'} \bra{\gamma'}\CS_{\text{orb},\psi}\ket{\gamma} \ket{\gamma'}\bra{\gamma}$. The coefficients are SymTFT sandwiches in $D(H)$, with magnetic lines inserted, and they can be related to sandwiches in $D(G)$ via the orbifold completion construction and computed as gauged $1+1\text{d}$ TQFTs. In the twisted sectors of the dual $G/H$ symmetry, one has further line insertions in the $1+1\text{d}$ TQFT.} (the Lagrangian property allowed us to reduce the problem to $1+1$d, but the proofs of parts (ii) and (iii) of Theorem~\ref{thm:s3-main} do not use it), and understand to what extent these more general scenarios result in a \lq\lq computable" orbifold completion \cite{Carqueville:2023aak}. It would also be interesting to understand if there are cases involving condensation that can be described by gauging a 2-group or another generalized higher structure in the $1+1$d defect theory.\footnote{In all cases we considered, Abelian lines that cannot end at points on the surface we are mapping instead form a 0-form mesh on the surface, given by the $\CS_\CB$ sheets in \eqref{eq:s3-W}. These symmetries can be gauged independently of the 1-form symmetry (see \eqref{eq:s3-factor}).} If such situations exist, it would be interesting to link them to RG phenomena.
\end{itemize}

\ack{We thank T.~Anous, M.~Balasubramanian, O.~Benton, N.~Carqueville, C.~Delcamp, P.~Huston, L.~Kong, S.~Pace, J.~Pachos, R.~Radhakrishnan, Z.~Wang, and C.~Zhang for helpful discussions. We are especially grateful to S.~Pace for many patient explanations regarding lattice models. We also thank the Isaac Newton Institute for Mathematical Sciences at the University of Cambridge for support and hospitality during the programme \lq\lq Quantum Field Theory With Boundaries, Impurities, and Defects," where we worked on this project in a stimulating environment and benefitted from many lectures, including \cite{ZhangPace:2025bidw}. We were partly supported by EPSRC grant {no.}~EP/Z000580/1. {M.B.}'s work was partly supported by STFC under the grant “Amplitudes, Strings and Duality” and by a Simons Fellowship. O.U.'s work was partly supported by a Queen Mary University of London PhD Fellowship. We benefitted from interactions with Claude and Gemini, but we take full responsibility for the content and claims in this paper. No new data were generated or analysed in this study.}

\newpage

\appendix
\section{The inverse procedure: gauging the $\mathbb{Z}_2$ 0-form symmetry}\label{sec:gauge0form}
In the main text we described the ancestors of the $\CS_e$ toric code defect that appear when gauging the electric 1-form symmetry. In this appendix, we describe the inverse procedure: we take as input different defects in the paramagnet and gauge a $\bZ_2^{(0)}$ symmetry to end up with an $\CS_e$ surface in toric code. 

Our starting point is the $\mathbb{Z}_2$ 0-form symmetry generated by
\begin{equation}
U=\prod_rX_r~, \ \ \ U^2=\mathds{1}~.
\end{equation}
Note that $H_\lambda$ is invariant under $U$, since every term in \eqref{Hl} is of the form $X_r$ or $Z_rZ_{r'}$.\footnote{The $\mathbb{Z}_2$-symmetric operator algebra is
\begin{equation}
{\rm Symm}_{\mathbb{Z}_2}:=\langle X_r, Z_{r}Z_{r'}\rangle~,
\end{equation}
where $r'$ runs over the four nearest neighbors of $r$.} We can gauge this symmetry as follows:
\begin{enumerate}
\item Add gauge qubits on links $\ell=\langle rr'\rangle$, where $r$ and $r'$ are nearest neighbors linked by $\ell$. There are various special links arising in the presence of the above defect: those that end on $r=(0,y)$ or $r=(1,y)$. We will consider two subcases (mirroring those in Sec.~\ref{sec:TCSe}):
\begin{enumerate}
\item[{\bf(A)}] Add gauge qubits on all links.
\item[{\bf(B)}] For $\lambda=0$, add gauge qubits on all links except the \lq\lq rung'' links, $\ell_y=\langle(0,y)(1,y)\rangle$. As in Sec.~\ref{sec:TCSe}, this choice does not make sense for $\lambda\ne0$, because the $\sum_yZ_{(0,y)}Z_{(1,y)}$ term is not gauge invariant and cannot be made so locally in the absence of rung qubits.\footnote{Strictly speaking, we can drop the rung qubits and gauge. However, in the toric code (after conjugating by our $V$ operator below), this maneuver results in the non-local Hamiltonian of footnote \ref{fn:WeB}. In this setting, the $W_{e,B}$ Wilson line appears as a term that gives rise to the constraint $W_{e,B}={\rm sign}(\lambda)$ and removes the ground state degeneracy.} The reason we have this second possibility is that, as we have seen, when we go to the toric code, this column is hidden behind two columns of $e$ condensate (and hence exists outside the toric code phase).
\end{enumerate}
\item Couple the $X_r$ matter to the divergence of the electric field / star operator, $A_r=\prod_{\ell\in\langle rr'\rangle,r'}X_\ell$. We should separate the discussion into the two cases above (recall that for $\lambda\ne0$, we only have case {\bf(A)})
\begin{enumerate}
\item[{\bf(A)}] The product runs over all four links incident on $r$, and we impose Gauss' law
\begin{equation}\label{Gauss}
G_r:=X_rA_r=X_r\prod_{\ell\in\langle rr'\rangle,r'}X_\ell=X_r\cdot\left(X_{r\hat x}X_{r\hat y}X_{r(-\hat x)}X_{r(-\hat y)}\right)=1~,
\end{equation}
where $X_{r(\pm\hat x)}$ and $X_{r(\pm\hat y)}$ are the Pauli $X$ operators on the links between $r$ and $r\pm(1,0)$ and between $r$ and $r\pm(0,1)$ respectively.
\item[{\bf(B)}] Away from $x=0,1$, we impose the Gauss' law as in \eqref{Gauss}. For $r=(0,y)$, we impose instead
\begin{equation}\label{Gauss0}
G_r^{(0)}:=X_rA_r^{(0)}=X_r\cdot\left(X_{r\hat y}X_{r(-\hat x)}X_{r(-\hat y)}\right)=1~,
\end{equation}
and, for $r=(1,y)$, we impose
\begin{equation}\label{Gauss1}
G_r^{(1)}:=X_rA_r^{(1)}=X_r\cdot\left(X_{r\hat x}X_{r\hat y}X_{r(-\hat y)}\right)=1~.
\end{equation}
\end{enumerate}
In either case, we can think of the $G_r$ operators as generating a $\mathbb{Z}_2^{|\Lambda|}:=\langle G_r|r\in\Lambda\rangle$ gauge group, where $|\Lambda|=N_xN_y$. Imposing the Gauss' laws trivializes our $\mathbb{Z}_2$ symmetry generator $U\to \prod_rA_r=1$, which is consistent with the fact that we gauge the symmetry generated by $U$.
\item Add plaquette terms to the Hamiltonian that impose flatness of the gauge field.  These are $B_p=\prod_{\ell\in p}Z_\ell$. Again such terms are sensitive to our case {\bf(A)} / case {\bf(B)} dichotomy:
\begin{enumerate}
\item[{\bf(A)}] We add $B_p$ terms for all plaquettes on the torus.
\item[{\bf(B)}] We add $B_p$ terms for all plaquettes except those in the strip (i.e., with left bounds on $x=0$ and right bounds on $x=1$).
\end{enumerate}
\end{enumerate}

Let us proceed to implement the above recipe. We add qubits to each link and impose the Gauss' laws \eqref{Gauss}. The first issue we face is that the terms quadratic in $Z$ are not gauge invariant (they do not commute with the Gauss' laws). To realize gauge invariance, we modify $H_\lambda$ via a so-called \lq\lq minimal'' coupling, and adding the plaquette terms we obtain precisely the Hamiltonian $\widetilde H_\lambda$ in \eqref{Hgauge}.

To convert \eqref{Hgauge} into a physically transparent form, let us consider conjugating our Hamiltonian by the same operator $V$ we described in \eqref{Vdef}. Indeed, conjugating by $V$ leaves the link variables unaffected, $VX_\ell V^\dagger=X_\ell$ while $VX_rV^\dagger=X_rA_r$.\footnote{The transformation of $X_\ell$ is obvious. We can explain the transformation of $X_r$ as follows. Consider the action of $X_r$ conjugated by ${\rm CNOT}_{r\to\ell}$ on the state $|a,r\rangle\otimes|b,\ell\rangle$
\begin{equation}
{\rm CNOT}_{r\to\ell}X_r{\rm CNOT}_{r\to\ell}^\dagger|a,r\rangle\otimes|b,\ell\rangle=|a+1,r\rangle\otimes|2a+1+b,\ell\rangle=|a+1,r\rangle\otimes|b+1,\ell\rangle=X_rX_\ell|a,r\rangle\otimes|b,\ell\rangle~.
\end{equation}
Since $V$ contains CNOTs on each link ending on $r$, we see that $VX_rV^\dagger=X_rA_r$.} Therefore, we find
\begin{equation}\label{UnitaryGauge}
1=VG_rV^\dagger=X_rA_r^2=X_r~,
\end{equation}
and imposing the Gauss' law forces every vertex spin to equal $|+,r\rangle^V$ in the basis given by acting with $V$. In other words, we have effectively transformed to unitary gauge (see also the discussion in \cite{Verresen:2022mcr}) and absorbed all fluctuating vertex degrees of freedom in the gauge field.

Another consequence of \eqref{UnitaryGauge} is that the $Z_r$ and $Z_{r'}$ dependence must drop from the trilinear terms in $Z$. Indeed, by \eqref{VZV} and footnote \ref{ZellTrans},
\begin{equation}
V Z_rZ_\ell Z_{r'}V^\dagger=Z_rZ_rZ_\ell Z_{r'}Z_{r'}=Z_\ell~, \ \ \ \ell\in\langle rr'\rangle~.
\end{equation}
It is also easy to check that the plaquette terms are unaffected (see the transformation in footnote \ref{ZellTrans}), $VB_pV^\dagger=B_p$, while $X_r$ operators become star operators, $VX_rV^\dagger=X_rA_r\to A_r$, after imposing the Gauss' laws.

Therefore, after imposing the Gauss' laws, the Hamiltonian becomes $\widehat H_\lambda$ (see \eqref{VHV}) in case {\bf(A)} (before imposing the Gauss' laws, $V\widetilde H_\lambda V^\dagger=\widehat H^{\rm mc}_\lambda$ of \eqref{Hgauge1form}), and $\widehat H_{0,s}$ (see \eqref{Hstrip}) in case {\bf(B)}. Since $V^2=\mathds 1$, this is \eqref{UnitaryGauge1form}--\eqref{Hgauge} running in the opposite directions. In particular, the dictionaries of the two gaugings are inverse to each other:
\begin{eqnarray}\label{dict}
\mathbb{Z}_2^{(0)}&:&\ \ X_r\to A_r~,\ \ Z_rZ_{r'}\to Z_\ell~,\ \ U\to\mathds 1~,\cr
\mathbb{Z}_2^{(1)}&:&\ \ A_r\to X_r~,\ \ Z_\ell\to Z_rZ_{r'}~,\ \ B_p\to 1~,\ \ W_e(\gamma)\to\mathds 1~.
\end{eqnarray}
It then follows that each gauging adds what the other removes. Indeed, the plaquette terms that are added by hand in this section become redundant in the gauging of Sec.~\ref{sec:condense}. Similarly, the transverse fields of Sec.~\ref{sec:condense} become the star operators in this section and vice versa. This is the lattice statement that $D(\bZ_2)=\mathfrak{spt}^0_{\bZ_2}/\bZ_2^{(0)}$ and $\mathfrak{spt}^0_{\bZ_2}=D(\bZ_2)/\bZ_2^{(1)}$ are related to each other by an invertible gauging. In particular, the ground-state analysis of Sec.~\ref{sec:condense} and Table~\ref{outcomes}, read from right to left, describe the 0-form gauging: in terms of the paramagnet, the precursors of the electric operators are $Z_0Z_1\to W_{e,S},\,W_{e,B}$ in the untwisted sector, as in \eqref{eMap}, and the $\mathbb{Z}_2$ 0-form twist operators become $W_{m,B}$ and $W_{m,S}$. Note that case {\bf(B)} with $\lambda=0$ and case {\bf(A)} with $\lambda=0$ start from the same paramagnet defect. Indeed, the two toric-code surfaces, $\CS_e$ and $2\CS_e$, differ by whether the rungs carry gauge qubits, and this data is a property of the gauging procedure rather than of the paramagnet itself.

\section{The gapped defect equivalence of the one and two column defect Hamiltonians}\label{sec:GappedEquiv}
In this appendix (see also \cite{Tantivasadakarn:2023cheshire}), we argue for the \lq\lq gapped defect equivalence'' of the Hamiltonian we use to describe the toric code's $\CS_e$ surface in \eqref{VHV} for $\lambda\ne0$
\begin{eqnarray}\label{VHV_app}
\widehat H_\lambda&=&-\sum_{r\ne(0,y),(1,y)}A_r-\sum_p B_p-\sum_yZ_{(0,y)\hat y}-\sum_yZ_{(1,y)\hat y}-\lambda\sum_yZ_{(0,y)\hat x}~, \ \ \ \lambda\ne0~, \ \ \ 
\end{eqnarray}
and the Hamiltonian in \eqref{Hcolgauged} (see \cite{Tantivasadakarn:2023cheshire,Zhao:2024fusion,ZhangPace:2025bidw} for details)
\begin{equation}\label{Hcolgauged_app}
\widehat H^{\rm col}=-\sum_{r\neq(0,y)}A_r-\sum_pB_p-\sum_yZ_{(0,y)\hat y}~.
\end{equation}
Because of the modifications on a single column and on two columns respectively, we will sometimes colloquially refer to \eqref{Hcolgauged_app} as the \lq\lq one column'' defect Hamiltonian and to \eqref{VHV_app} as a \lq\lq two column'' defect Hamiltonian.

The case of $\lambda=0$ without rung qubits (i.e., case {\bf(B)}) is slightly more subtle but also easily handled. Indeed, we would like to show that, for $\lambda=0$, \eqref{Hstrip}
\begin{eqnarray}\label{Hstrip_app}
\widehat H_{0,s}&=&-\sum_{r\ne(0,y),(1,y)}A_r-\sum_{p\not\in{\rm strip}} B_p-\sum_yZ_{(0,y)\hat y}-\sum_yZ_{(1,y)\hat y}~,
\end{eqnarray}
gives equivalent long-distance physics to \eqref{Hcolgauged_app} as well. To make this comparison, we need both Hamiltonians to act on the same Hilbert space, but we have removed the rung qubits in \eqref{Hstrip_app}. Therefore, we tensor the $N_y$ rung qubits back in (treating them as ancillas from the perspective of our reduced Hilbert space) and fix them to be in the product state, $Z_{(0,y)\hat x}=+1$, via
\begin{eqnarray}\label{Hstrip_mod}
\widehat H^{\rm anc}_{0,s}&:=&\widehat H_{0,s}\otimes\mathds 1-\sum_yZ_{(0,y)\hat x}\nonumber\\
&=&-\sum_{r\ne(0,y),(1,y)}A_r-\sum_{p\not\in{\rm strip}}B_p-\sum_yZ_{(0,y)\hat y}-\sum_yZ_{(1,y)\hat y}
-\sum_yZ_{(0,y)\hat x}~.
\end{eqnarray}
Since the ancillas are decoupled, $\widehat H^{\rm anc}_{0,s}$ has the same ground-state degeneracy and gap as $\widehat H_{0,s}$. Note that \eqref{Hstrip_mod} corresponds to $\widehat H_\lambda$ with $\lambda=1$ and the strip plaquettes absent. We will argue below that the absence of these terms does not change the ground-state degeneracy or the gap. In particular, we will argue that $\widehat H_{0,s}^{\rm anc}$ is gapped defect equivalent to \eqref{Hcolgauged_app}.

Before describing what we mean by a gapped defect equivalence, let us define a \lq\lq gapped equivalence'' between two Hamiltonians, $H_0$ and $H_1$, acting on the same Hilbert space. Clearly, they should have the same ground state degeneracy.\footnote{As discussed around \eqref{Hcolgauged}, the Hamiltonians above all have ground state degeneracy two. As a result, the Hamiltonian \eqref{VHV} with $\lambda=0$ (i.e., ground-state degeneracy four) cannot be equivalent to \eqref{Hcolgauged_app}. This inequivalence is expected since, as discussed in the main text, \eqref{VHV} with $\lambda=0$ describes the fusion $\CS_e\times \CS_e=\CS_e\oplus \CS_e$.} However, this equality is a necessary but not sufficient condition for gapped equivalence. To show gapped equivalence, we follow the discussion in \cite[Sec.~1, Assumptions~4.2--4.3, and Sec. 5]{Bachmann:2011xxt}. In particular, two Hamiltonians are gapped equivalent if they are in the same \lq\lq gapped phase.'' To be in the same gapped phase means that $H_0$ and $H_1$ are connected by a \lq\lq gapped path.'' For our purposes, a gapped path between $H_0$ and $H_1$ corresponds to a family of local Hamiltonians, $H_t$, with $t\in[0,1]$ connecting $H_{t=0}=H_0$ with $H_{t=1}=H_1$.\footnote{Here a local Hamiltonian consists of a sum of terms that are supported on regions of bounded diameter with bounded coefficients. Along a path, we also require that the $t$-derivatives of the coefficients in the Hamiltonian are uniformly bounded \cite[Assumption~4.2]{Bachmann:2011xxt} (this property holds for the paths we consider).} We require that this family is piecewise differentiable in $t$ and that the gap (i.e., the energy difference between the ground states and the first excited states) is bounded below by a positive constant that is independent of $t$ and the lattice dimensions, $N_x$ and $N_y$.\footnote{We are on an $N_x\times N_y$ toroidal lattice with $N_x\ge3$ and $N_y\ge2$.}

Now we are ready to describe a gapped defect equivalence between $H_0$ and $H_1$. Here we require that $H_0$ and $H_1$ are gapped equivalent and coincide with a fixed bulk Hamiltonian, $H_B$, for any distance greater than some fixed distance, $w>0$, away from the insertion of a defect. For gapped defect equivalence we require that every member, $H_t$, of the gapped path between $H_0$ and $H_1$ coincide with $H_B$ at a distance greater than some fixed distance, $w'>0$, that is independent of $t$ and the dimensions of the lattice. Any tensored in ancillas should exist in the strip of width $w'$.\footnote{Our definition is consistent with \cite[Theorems 3.4 and 4.8]{Bachmann:2011xxt}.  Moreover, it is a natural restriction of the gapped equivalence discussed in \cite{Chen:2010gda} and described above to defects in a fixed bulk. This notion is also implicit in Kitaev and Kong's classification of gapped boundaries and domain walls \cite{Kitaev:2011dxc}. Analogous notions for boundaries of spin chains have been studied rigorously by the authors of \cite{Bachmann:2012mnb}.} 

Let us apply the above abstract discussion to our case at hand. To that end, we take $H_0=\widehat H_\lambda$ or $H_0=\widehat H_{0,s}^{\rm anc}$ (for $\lambda=0$) and $H_1=\widehat H^{\rm col}$. In our case, $H_B$ is the toric code Hamiltonian \eqref{TCH}
\begin{eqnarray}\label{TCH_app}
H_B=H_{TC}&=&-\sum_{r}A_r-\sum_p B_p~.
\end{eqnarray}
Comparing \eqref{Hcolgauged_app} with \eqref{VHV_app} and \eqref{Hstrip_app}, we see $w=1$ if we choose $x=0$ as the reference defect insertion. In our discussion below, we will see that $w'=1$ as well.

The rough idea underpinning our argument below is the following. We can think of the $x=1$ column sites as hosting a chain of $N_y$ Ising spins, with $\sigma^z_y=Z_{(0,y)\hat x}$ and $\sigma^x_y=A_{(1,y)}$ (see below). The $Z_{(1,y)\hat y}$ terms in \eqref{VHV_app} and \eqref{Hstrip_mod} are the Ising couplings, and the rung couplings, $\lambda Z_{(0,y)\hat x}$, are a magnetic field in the $z$ direction pointing in the direction of ${\rm sign}(\lambda)$. On the other hand, the $A_{(1,y)}$ terms in \eqref{Hcolgauged_app} correspond to a magnetic field in the $x$ direction. Since the field in \eqref{VHV_app} and \eqref{Hstrip_mod} already aligns the spins in the $z$ direction, the Ising couplings are redundant and can be turned off without closing the gap. Our gapped path then rotates this magnetic field from the $z$ direction to the $x$ direction.

To understand this idea in more detail, let us first discuss some useful general facts. In that spirit, note that all the defect Hamiltonians discussed above except $\widehat H_{0,s}^{\rm anc}$ share the following common terms
\begin{equation}\label{Hprime}
H'=-\sum_{r=(x,y),\;x\neq0,1}A_r-\sum_{p}B_p-\sum_yZ_{(0,y)\hat y}~.
\end{equation}
Indeed, only $\widehat H_{0,s}^{\rm anc}$ lacks the strip plaquettes, $B_{{\rm strip},y}$. However, 
\begin{equation}\label{Bstrip}
B_{{\rm strip},y}=Z_{(0,y)\hat x}\,Z_{(1,y)\hat y}\,Z_{(0,y+1)\hat x}\,Z_{(0,y)\hat y}~,
\end{equation}
is a product of terms appearing in $\widehat H_{0,s}^{\rm anc}$ that are all fixed to be $+1$ in a ground state. As a result, in the system described by $\widehat H_{0,s}^{\rm anc}$, $B_{{\rm strip},y}=+1$ on ground states as well.

The main differences between the defect Hamiltonians involve the $A_r$ star operators on the second column, the plaquette operators in the strip we have just discussed, and the $Z$ operators on the links of the column $x=1$ and on the rungs
\begin{equation}\label{A1}
A_{(1,y)}=X_{(0,y)\hat x}\,X_{(1,y)\hat x}\,X_{(1,y)\hat y}\,X_{(1,y-1)\hat y}~,\ B_{{\rm strip},y}~, \  Z_{(1,y)\hat y}~,\ Z_{(0,y)\hat x}~.
\end{equation}
We will need to pay particular attention to operators in \eqref{Hprime} and \eqref{A1} that anticommute. To that end, we have the following set of anticommuting pairs (all other operators in \eqref{Hprime} and \eqref{A1} commute)
\begin{equation}\label{F1}
\big(Z_{(0,y)\hat x},\,A_{(1,y)}\big)~,\ \ \ \big(Z_{(1,y)\hat y},\,A_{(1,y)}\big)~,\ \ \ \big(Z_{(1,y)\hat y},\,A_{(1,y+1)}\big)~.
\end{equation}
Note that from the definition of $B_{{\rm strip},y}$, $Z_{(1,y)\hat y}$ can be expressed in terms of $B_{{\rm strip},y}$, other terms appearing in $H'$, and $Z_{(0,y)\hat x}$
\begin{equation}\label{F2}
Z_{(1,y)\hat y}=B_{{\rm strip},y}\,Z_{(0,y)\hat y}\,Z_{(0,y)\hat x}\,Z_{(0,y+1)\hat x}~.
\end{equation}
Finally, consider a Hamiltonian built from commuting Pauli operators, $S_i$, with positive coefficients, 
\begin{equation}\label{F3}
H=-\sum_ic_iS_i~.
\end{equation}
Then all ground states of the system satisfy $S_i=+1$ (assuming such a state exists), and the energy gap, $\Delta$, satisfies $\Delta\ge2{\rm min}(c_i)$. Clearly the space of ground states does not depend on the particular values of the $c_i>0$. Indeed, this space depends only on the group generated by the $S_i$. Part of the gapped path we will consider below is described by Hamiltonians of this form with a ground state $|\Omega\rangle=\prod_{x\neq0,1}(1+A_r)|0\rangle\ne0$ (here $|0\rangle$ is a state with all $Z_\ell=+1$). In this case, by construction, $A_r=+1$ for every star with $x\ne0,1$. Moreover, since all $Z$-type operators in \eqref{Hprime} and \eqref{A1} commute with these $A_r$, they also equal $+1$ on $|\Omega\rangle$.

We are now ready to make our previous comments on the appearance of the Ising chain in our defect Hamiltonians more concrete. To that end, let $V'$ be the ground space of $H'$ in \eqref{Hprime}. Let us also define
\begin{equation}
\sigma^z_y:=Z_{(0,y)\hat x}~,\ \ \ \sigma^x_y:=A_{(1,y)}~.
\end{equation}
Now observe that \eqref{F1} implies $\sigma^{x,z}_y$ commute with $H'$ and with all $\sigma^{x,z}_{y'}$ satisfying $y\ne y'$ (moreover, by \eqref{F1}, $\sigma^x_y$ and $\sigma^z_y$ anticommute). As a result, $\sigma^{x,z}_y$ map $V'$ to itself and act as local Pauli matrices on our $N_y$ Ising spins in the $x=1$ column.\footnote{A value of $\sigma^x_y=-1$ means that an $e$ anyon is located at $(1,y)$. Then $\sigma^z_y$ describes a Wilson line operator that moves the $e$ anyon topologically across the strip to $(0,y)$ (there is no energy required for this process, because the $A_{(0,y)}$ operators are absent).} Note that $H'$ does not constrain our spins: all $2^{N_y}$ possible values of the various $\sigma^z_y$ occur in the ground state space. Let us define
\begin{equation}
G:=\left\{|v\rangle\in V':\  \sigma^z_y|v\rangle=|v\rangle~, \ \ \ 0\le y\le N_y-1\right\}~.
\end{equation}
As a result, we see that $V'\cong(\mathbb{C}^2)^{\otimes N_y}\otimes G$. Below we will see that $G$ corresponds to the ground state subspace of the two-column Hamiltonians and, after a magnetic field rotation, to the ground state subspace of the one-column Hamiltonian.\footnote{Note that $V'$ is $2^{N_y+1}$ dimensional, and therefore ${\rm dim}(G)=2$. This result agrees with the degeneracies of the Hamiltonians we interpolate between. To see why ${\rm dim}(V')=2^{N_y+1}$, note that the $(N_x-2)N_y$ distinct $A_r$ operators with $x\ne0,1$ combined with the $N_xN_y-1$ independent $B_p$ operators (the product over all $B_p$ is identically equal to $+1$) and the $N_y$ different $Z_{(0,y)\hat y}$ give rise to $2N_xN_y-N_y-1$ constraints and so
\begin{equation}
\dim(V')=2^{2N_xN_y-(2N_xN_y-N_y-1)}=2^{N_y+1}~.
\end{equation}
\label{dimG}}

Note that each of our one and two column Hamiltonians differs from \eqref{Hprime} by terms that commute with $H'$. Therefore, each Hamiltonian maps $V'$ to itself. Now, on $V'$, we have that $B_p=+1$ and $Z_{(0,y)\hat y}=+1$. Therefore, $Z_{(1,y)\hat y}=\sigma^z_y\sigma^z_{y+1}$ on $V'$. As a result,
\begin{equation}\label{2colH1}
\widehat H_\lambda|_{V'}=H'|_{V'}-\sum_y\left(\sigma_y^z\sigma_{y+1}^z+\lambda\sigma^z_y\right)~.
\end{equation}
On this space we also see that
\begin{equation}\label{2colH2}
\widehat H_{0,s}^{\rm anc}|_{V'}=H'|_{V'}-\sum_y\left(\sigma_y^z\sigma_{y+1}^z+\sigma^z_y\right)+N_y~,
\end{equation}
and
\begin{equation}\label{1colH}
\widehat H^{\rm col}|_{V'}=H'|_{V'}-\sum_y\sigma^x_y~.
\end{equation}

As described below \eqref{TCH_app}, our strategy will be to \lq\lq turn off'' the Ising coupling in \eqref{2colH1} and \eqref{2colH2} and then rotate the magnetic field $\sigma_y^z\to\sigma_y^x$.

The unitary operator implementing this rotation is built from $K_y:=\sigma^z_y\sigma^x_y=:i\sigma^y_y$ as follows (where $\varphi$ is an arbitrary rotation angle)
\begin{equation}\label{Wy}
W_y(\varphi)=e^{-\frac\varphi2K_y}=\cos\tfrac\varphi2-\sin\tfrac\varphi2\;\sigma^z_y\sigma^x_y~,\ \ \ W_y:=W_y(\tfrac\pi2)=\frac{1-\sigma^z_y\sigma^x_y}{\sqrt2}~.
\end{equation}
In lattice variables, $\sigma^z_y\sigma^x_y=Z_{(0,y)\hat x}A_{(1,y)}$ and so $W_y(\varphi)$ acts only on the four links with endpoint $(1,y)$. Since $K_y$ anti-commutes with $\sigma^z_y$, we have  $e^{-\frac\varphi2K_y}\sigma^z_y=\sigma^z_ye^{\frac\varphi2K_y}$ and
\begin{equation}\label{rotation}
W_y(\varphi)\,\sigma^z_y\,W_y(\varphi)^\dagger=\sigma^z_y\,e^{\varphi K_y}=\cos\varphi\;\sigma^z_y+\sin\varphi\;\sigma^x_y\ \Rightarrow\ W_y\,\sigma_y^z\, W_y^\dagger=\sigma^x_y~.
\end{equation}
Therefore, we see that, as claimed, $W_y(\pi/2)$ rotates the magnetic field from the $z$ direction to the $x$ direction. Since $K_y$ and $K_{y'}$ commute for $y\ne y'$, we can define the lattice rotation operators
\begin{equation}\label{W}
W(\varphi)=\prod_yW_y(\varphi)~,\qquad W:=W(\tfrac\pi2)~.
\end{equation}
Note that each $K_y$ commutes with $H'$ and so $W(\varphi)H'W(\varphi)^\dagger=H'$.

Before exhibiting the gapped path relating our one and two column Hamiltonians, let us analyze their ground state subspaces. We claim that, for $\lambda>0$, the following ground state subspace relations hold
\begin{equation}\label{GSrel}
{\rm GS}\big(\widehat H_\lambda\big)={\rm GS}\big(\widehat H^{\rm anc}_{0,s}\big)=G~, \ \ \ {\rm GS}\big(\widehat H^{\rm col}\big)=W\,G~.
\end{equation}
To understand this claim, it is useful to first define an auxiliary Hamiltonian
\begin{equation}\label{HZ}
H_Z=H'-\sum_y\sigma^z_y~.
\end{equation}
This Hamiltonian is of the form discussed in \eqref{F3}, and, applying the discussion below that equation, we conclude that ${\rm GS}(H_Z)=G$. Now, the terms in the two-column Hamiltonians, \eqref{VHV_app} and \eqref{Hstrip_mod}, are the same as those in \eqref{HZ} up to the fact that $\widehat H_{0,s}^{\rm anc}$ lacks the plaquette terms in the strip, $B_{{\rm strip},y}$, and \eqref{HZ} lacks $Z_{(1,y)\hat y}$. However, as discussed below \eqref{Bstrip}, $B_{\rm strip,y}$ is a product of terms appearing in $\widehat H_{0,s}^{\rm anc}$ and so $B_{\rm strip,y}=+1$ on ground states as well. Moreover, by \eqref{F2}, $Z_{(1,y)\hat y}$ is a product of terms appearing in \eqref{HZ}. Therefore, $Z_{(1,y)\hat y}=+1$ on $G$. As a result, by the discussion below \eqref{F3}, ${\rm GS}\big(\widehat H_\lambda\big)={\rm GS}\big(\widehat H^{\rm anc}_{0,s}\big)={\rm GS}(H_Z)=G$ as desired.\footnote{Note that the coefficients of the $Z_{(0,y)\hat x}$ terms in \eqref{VHV_app} and \eqref{Hstrip_mod} generally differ (as long as $\lambda\ne1$). However, by the discussion below \eqref{F3}, this distinction is immaterial. We also see that ${\rm dim}(G)=2$ as promised in footnote \ref{dimG} since $\dim({\rm GS}\big(\widehat H_\lambda\big))=\dim({\rm GS}\big(\widehat H^{\rm anc}_{0,s}\big))=2$ by the results in the main text.} Finally, let us argue that ${\rm GS}\big(\widehat H^{\rm col}\big)=W\,G$. To that end, by \eqref{rotation} and the fact that $W(\varphi)H'W(\varphi)^\dagger=H'$, we see that
\begin{equation}
WH_ZW^\dagger=H'-\sum_y\sigma^x_y=\widehat H^{\rm col}~.
\end{equation}
Therefore ${\rm GS}(\widehat H^{\rm col})=W{\rm GS}(H_Z)=WG$ as desired.

Now we are ready to explicitly state and prove our main result of this appendix:

\bigskip
\noindent
{\bf Claim:} The Hamiltonians we have considered, $\widehat H_\lambda$, $\widehat H^{\rm anc}_{0,s}$, and $\widehat H^{\rm col}$, are gapped defect
equivalent for $\lambda\ne0$. This equivalence runs via the following gapped paths:\footnote{The paths below hold on the full Hilbert space and so we do not make the replacement $Z_{(1,y)\hat y}\to\sigma^z_y\sigma^z_{y+1}$. Indeed, this latter expression holds only on $V'$.}
\begin{align}
&H'-J\sum_yZ_{(1,y)\hat y}-\lambda\sum_y\sigma^z_y~,&&J:1\to0~,\label{pathJ}\\
&H'-\lambda'\sum_y\sigma^z_y~,&&\lambda':\lambda\to{\rm sign}(\lambda)~,\label{pathlampr}\\
&\widehat H^{\rm anc}_{0,s}-\gamma\sum_yB_{{\rm strip},y}~,&&\gamma:0\to1~,\label{pathP}\\
&W(\varphi)\,H_Z\,W(\varphi)^\dagger
=H'-\sum_y\big(\cos\varphi\;\sigma^z_y+\sin\varphi\;\sigma^x_y\big)~,&&\varphi:\varphi_i\to\varphi_f~.\label{pathphi}
\end{align}
Note that in \eqref{pathlampr} we do not cross $\lambda'=0$. Then, each of these gapped paths has energy gap $\Delta\ge\min(2,2|\lambda|)$, ground space $W(\varphi)G$ throughout (for $\lambda>0$, $\varphi=0$ along \eqref{pathJ}, \eqref{pathlampr}, and \eqref{pathP}, and, for $\lambda<0$, $\varphi=\pi$ along \eqref{pathJ} and \eqref{pathlampr}), and each coincides with $H_{\rm TC}$ outside of $x=0,1$ (therefore $w'=1$). The path $\widehat H_{\lambda>0}\to \widehat H^{\rm col}$ proceeds first via \eqref{pathJ}, then along \eqref{pathlampr}, and finally via \eqref{pathphi} with $\varphi_i=0$ and $\varphi_f=\pi/2$. The path $\widehat H_{\lambda<0}\to\widehat H^{\rm col}$ proceeds in the same way, except that \eqref{pathlampr} ends at $\lambda'=-1$, and we follow \eqref{pathphi} with $\varphi_i=\pi$ and $\varphi_f=\pi/2$. The path $\widehat H^{\rm anc}_{0,s}\to\widehat H^{\rm col}$ proceeds first along \eqref{pathP}, then via \eqref{pathJ}, and finally along \eqref{pathphi} with $\varphi_i=0$ and $\varphi_f=\pi/2$.

\bigskip
\noindent
{\bf Proof:} First, it is a straightforward exercise to check that the paths described above are well-defined (i.e., each end point of one segment equals the starting point of the next segment, and the paths are piecewise differentiable in the path coordinates).

Next, let us explicitly show that the ground space is $W(\varphi)G$ throughout, with $\varphi$ as described in the statement of the claim. To that end, first take $\lambda>0$ (note that by the ancilla terms, this includes $\widehat H^{\rm anc}_{0,s}$). Then, along \eqref{pathJ}, \eqref{pathlampr}, and \eqref{pathP}, each Hamiltonian is a sum of commuting Pauli terms as described in \eqref{F3}.  Moreover, we have seen in the argument below \eqref{HZ} that the corresponding group generated by these terms is equivalent to that of $H_Z$ and that the ground space is not empty since $|\Omega\rangle$ is a ground state (this is a hypothesis in the discussion around \eqref{F3}). As a result, by the discussion around \eqref{F3}, we conclude that the ground space along these paths is indeed the two-dimensional space, $W(0)G=G$. Along \eqref{pathphi} the ground space is $W(\varphi)G$ because each Hamiltonian on the path is unitarily equivalent to $H_Z$, and we know that the ground state subspace of $H_Z$ is $G$.

Let us now consider $\lambda<0$. The same arguments work in this case, but we should describe the Pauli terms as $-\sigma^z_y$ in \eqref{pathJ} and \eqref{pathlampr} so that we have positive coefficients. We also must make the replacement $|\Omega\rangle\to\prod_yX_{(0,y)\hat x}|\Omega\rangle$ in order to flip the rung spins, and leave all other spins untouched. The group generated by the stabilizers is that of $W(\pi)H_ZW(\pi)^\dagger$. Therefore, the ground state space along \eqref{pathJ} and \eqref{pathlampr} is $W(\pi)G$. Finally, the ground state subspace along \eqref{pathphi} is again $W(\varphi)G$ (but with $\varphi_i=\pi$ instead of $\varphi_i=0$).

Next let us analyze the gap, $\Delta$, along these paths. Let us again take $\lambda>0$. Then, by the discussion around \eqref{F3}, the gap is obtained by flipping one of the values of the Pauli operators appearing in \eqref{pathJ}. The only potentially dangerous one is $Z_{(1,y)\hat y}$ since its coefficient is taken to zero. However, by \eqref{F2}, we must have at least one flip of the operators on the RHS of that equation. As a result, along \eqref{pathJ}, $\Delta\ge\min(2,2\lambda)$. Along \eqref{pathlampr} there is no issue because no coefficients are taken arbitrarily small and so again $\Delta\ge\min(2,2\lambda)$. Along \eqref{pathP} we must again be careful because the $B_{{\rm strip},y}$ coefficient is taken to zero. However, looking again at \eqref{F2} we see that at least one other Pauli present in \eqref{pathP} with fixed coefficient must be flipped. Therefore again $\Delta\ge\min(2,2\lambda)$. Finally, along \eqref{pathphi}, we note that the spectrum is simply that of $H_Z$ and therefore $\Delta=2\ge\min(2,2\lambda)$.

For $\lambda<0$ the same logic applies with $\sigma^z_y\to-\sigma^z_y$. We should also be careful then to take $\lambda\to|\lambda|$ in the bounds so that $\Delta\ge\min(2,2|\lambda|)$.

Clearly all paths are piecewise smooth, and each of the parts of the path have $H=H_{\rm TC}$ outside of the $x=0,1$ strip. Therefore, $w'=1$ as promised. Finally, note that our bounds are independent of the lattice dimensions or the path parameters. As a result, our Hamiltonians are gapped defect equivalent. $\square$

\bigskip
Let us conclude with a few remarks:
\begin{itemize}
\item We have learned that the $\lambda\ne0$ two-column walls in toric code are defect equivalent to the single column wall of \cite{Tantivasadakarn:2023cheshire,Zhao:2024fusion,ZhangPace:2025bidw}. Moreover, we have seen that the $\lambda=0$ wall without qubit rungs is also defect equivalent to these other constructions. Therefore, these Hamiltonians all furnish equivalent lattice descriptions of $\CS_e$.
\item We can make contact with quantum information theory ideas in  \cite{Chen:2010gda,Tantivasadakarn:2023cheshire} by noting our discussion implies that the ground state subspaces of our Hamiltonians are related by a finite-depth local circuit. Indeed, we have seen that ${\rm GS}(\widehat H^{\rm col})=W\,{\rm GS}(\widehat H_\lambda)=W\,{\rm GS}(\widehat H^{\rm anc}_{0,s})$ for $\lambda>0$, where the unitary $W=\prod_yW_y$ is a product of commuting unitaries, each acting on the four links attached to the site $(1,y)$.\footnote{As we saw in our proof of the main claim, for $\lambda<0$ the ground state space of $\widehat H_\lambda$ is $W(\pi)G$. Therefore, ${\rm GS}(\widehat H^{\rm col})=W(\pi/2)W(\pi)^\dagger\,{\rm GS}(\widehat H_\lambda)=W(-\pi/2)\,{\rm GS}(\widehat H_\lambda)$. In other words, we should replace $W\to W(-\pi/2)=\prod_yW_y(-\pi/2)=\prod_y\tfrac{1+\sigma^z_y\sigma^x_y}{\sqrt2}$, which is again a product of commuting unitaries with the same supports as the $W_y$. This operator implements a rotation of the magnetic field from $-\hat z$ to $+\hat x$.} Since $W_y$ and $W_{y'}$ have overlapping support only for $|y-y'|=1$, $W$ is a local quantum circuit of depth at most three supported on the column $x=1$, the rungs, and the $(1,y)\hat x$ links. 

Recall from \cite[Sec.~III]{Chen:2010gda}  that ground state spaces related by a finite-depth local circuit are in the same gapped phase. Here we should restrict to the region of the defect as in our definition of gapped defect equivalence. The circuit exists here because the Pauli operators of each spin, $\sigma_y^{x,z}$, are local. On the other hand, states in the topological space, $G$, are only distinguished by non-contractible loops, $\prod_xZ_{(x,y)\hat x}$ and $\prod_yX_{(1,y)\hat x}$, and therefore no local perturbation can split this degeneracy. In other words, it is topologically protected, whereas the degeneracy of the $x=1$ column qubits is lifted by the local field $\lambda\sigma^z_y$ (indeed, setting $\lambda=0$ in \eqref{VHV} changes it).
\item Although we will not give the explicit details here, similar arguments in the paramagnet phase show that the one-column ancestor in \eqref{Hcol} is gapped defect equivalent via $\mathbb{Z}_2$-symmetric paths to the $\lambda\ne0$ two-column ancestor in \eqref{Hl}, which also has ground-state degeneracy two (see \cite{stephen2024fusion} for a discussion in terms of finite-depth circuits). As we have discussed in the main text, the one-column defect Hamiltonian does not give us the two-column paramagnet ancestor with $\lambda=0$ and ground-state degeneracy four.
\end{itemize}

\newpage
\makeatletter
\let\section\orig@section
\makeatother
\bibliography{references}

\end{document}